\documentclass[12pt,a4paper]{article}

\usepackage[square,numbers]{natbib} 
\usepackage{amssymb,amsmath,amsthm,mathtools}

\usepackage{bm}
\usepackage{bbm}
\usepackage{csvsimple}
\usepackage{verbatim}
\usepackage{subcaption}
\usepackage{graphicx}
\usepackage[final]{pdfpages}
\usepackage{listings}
\usepackage{caption}
\usepackage{multirow}
\usepackage{authblk}
\usepackage{mhchem}
\usepackage{pdflscape}
\usepackage{algorithm}
\usepackage{algpseudocode}
\usepackage[english]{babel}
\usepackage{booktabs}

\graphicspath{
	{Figures/}
	{Supplementary Figures/}
}

\usepackage{xr-hyper}
\usepackage{setspace}
\usepackage[a4paper, margin=1in]{geometry}
\AtBeginDocument{\doublespacing}
\usepackage{etoolbox}
\makeatletter
\newcommand\footnoteref[1]{\protected@xdef\@thefnmark{\ref{#1}}\@footnotemark}
 
\patchcmd{\@footnotetext}{\normalfont}{\normalfont\singlespacing}{}{}
\makeatother

\AtBeginEnvironment{abstract}{\doublespacing}

\usepackage{hyperref}
\hypersetup{
	colorlinks=true,
	urlcolor=blue,
	citecolor=blue,
	linktoc=all,
	linkcolor=blue}

\usepackage{newfloat}
\DeclareFloatingEnvironment[name={Table}, fileext=lot]{supp-table}
\DeclareFloatingEnvironment[name={Figure}, fileext=lof]{supp-figure}

\newcommand{\Var}{\mathrm{Var}}
\newcommand{\Cov}{\mathrm{Cov}}
\newcommand{\E}{\mathrm{E}}

\title{Posterior inference after multiple imputation:\\ when are Rubin’s rules appropriate?}
\author[1,2,3]{Daniel J.\ Phillips}
\author[1]{Maria D.\ Christodoulou}
\author[1]{David Steinsaltz}
\affil[1]{Department of Statistics, University of Oxford, Oxford, UK}
\affil[2]{Oxford Vaccine Group, Department of Paediatrics, University of Oxford, Oxford, UK}
\affil[3]{NIHR Oxford Biomedical Research Centre, Oxford, UK}

\begin{document}
	
	\maketitle
	
	\begin{abstract}
		Multiple imputation (MI) is a popular method to deal with missing data. Statistical inference after MI is typically combined by Rubin’s pooling rules, which use a symmetric $t$-approximation to the posterior distribution. Little attention has been given to when a $t$-approximation is reasonable or how it can be assessed. We characterize the sources of posterior variance, skewness and kurtosis after multiple imputation, providing insight into when Rubin's rules may be inappropriate. We present a graphical diagnostic to check the fit of Rubin's $t$-approximation for a given analysis. We also propose approximate Bayesian pooling (ABpool), an alternative pooling method that uses the same completed-data estimates as Rubin's rules and provides the basis for our diagnostic. ABpool can be less computationally demanding than Bayesian inference after MI, but may require more imputations than Rubin's rules. The R package \texttt{abpool} implements the diagnostic workflow and pooling method. Under certain assumptions, ABpool and Rubin's rules are asymptotically equivalent. In a simulation study, both methods generally achieved nominal two-sided coverage, although one-sided intervals sometimes undercovered. In a cancer application, ABpool closely reproduces the results from Bayesian inference after MI, whereas Rubin’s rules fails to capture posterior skewness.
	\end{abstract}
	\section{Introduction}
	Multiple imputation (MI) is a popular method to fit statistical models in the presence of missing data \cite{rubin1987multiple,van2012flexible}. Missing values are filled in $m$ times with samples from their posterior predictive distribution, to generate $m$ completed datasets. Each imputed dataset is then analysed separately using methods for complete datasets. The results are pooled together, most commonly using a method known as Rubin's rules \cite{barnard1999small,rubin1987multiple}.\\
	Rubin's rules for combining MI estimates \cite{rubin1987multiple, barnard1999small} approximate the observed-data posterior distribution with a symmetric $t$-distribution. This approximation is justified asymptotically, but may poorly capture the shape of the posterior for some analyses. In particular, posterior skewness may be introduced by marginalizing over the missing data, leading Rubin's rules to give biased uncertainty intervals. When the $t$ assumption appears inappropriate, a transformation may improve the approximation in some cases \cite{marshall2009combining, white2011multiple}. Little attention has been given to understanding and identifying the cases where Rubin's symmetric $t$-approximation is reasonable.\\
	Some existing methods relax the assumption of a $t$-distributed observed-data posterior. Zhou and Reiter \cite{zhou2010note} outline how to perform Bayesian inference after multiple imputation, to sample from the observed-data posterior directly. This usually requires a method such as Markov Chain Monte Carlo (MCMC), which may be less accessible to applied researchers, and demand additional computational resources. Alternatively, multiple imputation can be combined with a bootstrap \cite{schomaker2018bootstrap, brand2019combining, bartlett2020bootstrap}. A third approach is to approximate the mixture of completed-data posterior distributions using a mixture of Gaussian or $t$-distributions \cite{steele2010inference, rashid2015using}. A $t$-approximation may be more reasonable for the completed-data posterior than the observed-data posterior in practice, as no marginalization over the missing data occurs. This approach was shown to give confidence intervals which under-cover for small $m$, with coverage rates tending towards the nominal coverage given by Rubin's rules as $m$ increases \cite{rashid2015using}.\\
	Little theoretical guidance is available on when Rubin's $t$-approximation may fit poorly, so it is not clear when alternative pooling methods should be preferred. Moreover, we are not aware of an established diagnostic to assess the fit of Rubin's rules for a given analysis.\\
	This paper makes three main contributions. First, we characterise the sources of variance, skewness and excess kurtosis for a general class of MI posterior distributions, providing insight into when Rubin's posterior $t$-approximation may be inappropriate. Second, we propose a diagnostic workflow to assess the fit of Rubin's $t$-approximation for a given analysis, which is implemented in the R package \texttt{abpool} \citep{phillips2026abpool}. Third, we present approximate Bayesian pooling (ABpool), which uses the same completed-data estimates and variances as Rubin's rules, sampling from a $t$-approximation for each imputation. ABpool underlies our diagnostic for Rubin's rules, and provides an alternative pooling method when Rubin's approximation fits poorly, provided the completed-data posterior approximation is reasonable. ABpool may require a larger number of imputations than Rubin's rules, but can be less computationally demanding than Bayesian inference after MI.\\
	The rest of the paper is structured as follows. Section \ref{sec:multiple_imputation} introduces multiple imputation, pooling via Rubin's rules and Bayesian inference after MI. Section \ref{sec:approximate_bayesian_mi} outlines our approximate Bayesian pooling scheme. In Section \ref{sec:theory} we present theoretical results investigating when and why Rubin's rules may poorly approximate the posterior distribution, and establish the large-sample equivalence of ABpool and Rubin's rules under certain regularity conditions. In Section \ref{sec:diagnostics} we introduce a diagnostic workflow to assess the appropriateness of Rubin's rules for a given analysis. Results from a simulation study comparing Rubin's rules with ABpool are presented in Section \ref{sec:simulations}. In Section \ref{sec:real_data} we demonstrate the diagnostic workflow using real data examples, including an analysis of the correlation between HPV prevalence and cervical cancer incidence, for which we compare Rubin's rules and ABpool to Bayesian inference after MI. Finally, we provide a discussion in Section \ref{sec:discussion}.

	\section{Multiple imputation}\label{sec:multiple_imputation}
	Let $\theta$ be the quantity of interest, which is usually a (scalar- or vector-valued) parameter in a statistical model for data $D$. Multiple imputation is motivated by the following equation, which is given as result 3.1 in Rubin (1987) \cite{rubin1987multiple},
	\begin{align}
		P\left(\theta \,|\, D_{\mathrm{obs}}\right) = \int P(\theta \,|\, D_{\mathrm{obs}}, D_{\mathrm{mis}}) \, P(D_{\mathrm{mis}} \mid D_{\mathrm{obs}}) \, dD_{\mathrm{mis}} \label{eq:motivation_posterior}
	\end{align}
	That is, the posterior distribution for $\theta$ given the observed data $D_{\mathrm{obs}}$, is the average of the completed-data posterior distributions for $\theta$ given the completed data $D = (D_{\mathrm{obs}}, D_{\mathrm{mis}})$, over imputations of the missing data $D_{\mathrm{mis}}$. The imputations should be drawn from the posterior predictive distribution of $D_{\mathrm{mis}}$ given $D_{\mathrm{obs}}$. This paper focuses on methods for pooling the results after the imputations have been made, so we will not discuss methods for imputing the data in detail.
	\subsection{Rubin's rules}
	Let $\hat{\theta}$ be an estimate of $\theta$ such as the maximum likelihood estimate (MLE), $U$ its associated variance estimate (or variance-covariance matrix), with complete-data degrees of freedom $\nu_{\mathrm{com}}$. Following Barnard and Rubin \cite{barnard1999small}, assume that, with complete data, inference for $\theta$ would be performed based on the statement
	\begin{align}
		\theta - \hat{\theta} \sim t_{\nu_{\mathrm{com}}}(0, U) \label{eq:t_analysis}
	\end{align}
	where $t_\nu(\mu, \tau^2)$ denotes the $t$-distribution with location $\mu$, scale $\tau$ and $\nu$ degrees of freedom. If $\nu_{\mathrm{com}} = \infty$, this is equivalent to a Gaussian assumption \cite{rubin1987multiple}.\\
	Assume the analyst has $m$ imputations for $D_\mathrm{mis}$, giving completed datasets $D^{(l)} = (D_\mathrm{obs},D_\mathrm{mis}^{(l)})$ for $l = 1, \dots, m$. Let $\hat{\theta}^{*(l)}$ and $U^{*(l)}$ be the estimate of $\hat{\theta}$ and $U$ calculated on the $l$th imputed dataset, for $l = 1, \dots, m$. The pooled estimate of $\theta$ given by Rubin's rules is then given by $\bar{\theta}_m = \frac{1}{m} \sum_{l=1}^{m} \hat{\theta}^{*(l)}$. The estimate of the associated variance is given by $V_m = \bar{U}_m + \left(\frac{m+1}{m}\right)B_m$ where the within-imputation variance is estimated by $\bar{U}_m = \frac{1}{m} \sum_{l=1}^{m} U^{*(l)}$ and the between-imputation variance by $B_m = \frac{1}{m-1} \sum_{l=1}^{m} \big(\hat{\theta}^{*(l)} - \bar{\theta}_m\big)\big(\hat{\theta}^{*(l)} - \bar{\theta}_m\big)^T$.
	Uncertainty intervals and hypothesis testing are then based on a $t$-approximation $\theta - \bar{\theta}_m \sim t_{\tilde{\nu}_m} \left(0, V_m \right)$, where the degrees of freedom $\tilde{\nu}_m$ are derived by Barnard and Rubin \cite{barnard1999small}.\\
	Rubin's rules rely on the assumption that the observed-data posterior of $\theta$ is $t$-distributed \cite{rubin1987multiple,barnard1999small}. However, this may not closely reproduce the posterior shape, for example if skewness is present due to marginalizing over the missing data.
	\subsection{Bayesian inference after multiple imputation} \label{subsec:Bayesian_MI}
	Bayesian inference may instead be performed after multiple imputation; doing so does not require a Gaussian or $t$ assumption on the observed- or completed-data posterior distribution.
	To perform Bayesian inference after MI, we see from Equation (\ref{eq:motivation_posterior}) that we can sample from the posterior $P\left(\theta \,|\, D_{\mathrm{obs}}\right)$ by first imputing the missing data $D_{\mathrm{mis}}^{*(l)} \sim P(D_{\mathrm{mis}} \mid D_{\mathrm{obs}})$, then sampling from the posterior distribution for $\theta$ given the completed data $\theta_j^{*(l)} \sim P(\theta \,|\, D_{\mathrm{obs}}, D_{\mathrm{mis}}^{*(l)})$, for $j = 1, \dots, J$. The resulting samples $\theta_j^{*(l)}$, $l = 1, \dots, m$, $j = 1, \dots, J$ are simply pooled across imputations to form a sample from the posterior distribution \cite{zhou2010note}. Posterior quantities such as means, medians, quantiles and credible intervals (CrIs) can be calculated from these samples.
	
	\section{Approximate Bayesian pooling for multiple imputation}\label{sec:approximate_bayesian_mi}
	Performing Bayesian inference after MI can be computationally expensive, requires a choice of prior distribution, and may require additional training for some applied researchers to fit models via sampling methods such as MCMC. We therefore introduce an approximate Bayesian pooling scheme, which can be less computationally demanding than Bayesian inference after MI, while using the same completed-data estimates and variances as Rubin's rules.\\
	Making a similar assumption to \eqref{eq:t_analysis}, we may approximate the $l$th completed-data posterior with a $t$-distribution
	\begin{align}
		P(\theta \,|\, D_{\mathrm{obs}}, D_{\mathrm{mis}}^{*(l)}) \approx t_{\nu_{\mathrm{com}}}(\hat{\theta}^{*(l)}, U^{*(l)}) \label{eq:t_post_approximation}
	\end{align}
	with location given by the estimate on the $l$th completed dataset, $\hat{\theta}^{*(l)}$, squared scale given by the associated variance $U^{*(l)}$, and known complete-data degrees of freedom $\nu_{\mathrm{com}}$ as in \eqref{eq:t_analysis}. Note that the special case $\nu_{\mathrm{com}} = \infty$ gives a Gaussian completed-data approximation. We then adapt the approach of Zhou and Reiter \cite{zhou2010note} to perform approximate Bayesian inference after MI.\\
	Given imputations $D^{*(l)} = (D_{\mathrm{obs}}, D_{\mathrm{mis}}^{*(l)})$, calculate the complete-data estimates $\hat{\theta}^{*(l)}$ and associated variances $U^{*(l)}$ for $l = 1, \dots, m$. Then for $l = 1, \dots, m$ and $j = 1, \dots, J$ draw $\theta_j^{*(l)}  \sim t_{\nu_{\mathrm{com}}}(\hat{\theta}^{*(l)}, U^{*(l)})$ from the completed-data posterior approximation. The samples $\theta_j^{*(l)}$, $l = 1, \dots, m$, $j = 1, \dots, J$ can then be pooled together, being approximate draws from the posterior distribution of $\theta$ given the observed data $P\left(\theta \,|\, D_{\mathrm{obs}}\right)$. Posterior quantities such as means, medians, quantiles and uncertainty intervals can be calculated from these samples. Note that using $\bar{\theta}_m = \frac{1}{m}\sum_{l=1}^m \hat{\theta}^{*(l)}$ to estimate the posterior mean will reduce the Monte Carlo error. We refer to this procedure as approximate Bayesian pooling (ABpool). The method is implemented in the R package \texttt{abpool} \cite{phillips2026abpool}.\\
	In this paper, we primarily focus on the scenario where $m$ is large and $J = 1$ draw is taken per imputation. This can be viewed as taking a finite sample $m$ from an infinite mixture of complete-data posteriors, defined by Eq.\ \eqref{eq:motivation_posterior}, where the complete-data posterior is approximated by \eqref{eq:t_post_approximation}.\\
	As with Rubin's rules, the choice of the complete-data degrees of freedom $\nu_{\mathrm{com}}$ depends on the analysis model. A finite value may be appropriate when an unknown dispersion parameter is estimated from the data, as in linear regression, where $\nu_{\mathrm{com}} = n - p$ for sample size $n$, and $p$ estimated regression coefficients. A Gaussian approximation ($\nu_{\mathrm{com}} = \infty$) may be more appropriate where complete-data inference is based on a Gaussian statement, such as Poisson, logistic or Cox regression.\\
	ABpool is closely related to the Gaussian mixture of Steele et al.\ \cite{steele2010inference} and the $t$ mixture of Rashid et al.\ \cite{rashid2015using}, but differs from the latter in its choice of the complete-data degrees of freedom, which Rashid et al.\ choose so that the mixture variance matches the variance obtained using Rubin's rules. When $\nu_{\mathrm{com}} = \infty$, ABpool coincides with the approximation given by Steele et al. Whereas we primarily consider sampling from the mixture of complete-data posteriors, Steele et al.\ and Rashid et al.\ calculate the quantiles directly from the mixture distribution. This approach can be used with ABpool for scalar parameters to reduce Monte Carlo error (Section \ref{supp-subsec:m_J_sims-sec:simulations}, Supplementary Material).

	\begin{algorithm}
		\caption{Approximate Bayesian pooling with one posterior draw per imputation}\label{alg:abpool}
		\begin{algorithmic}
			\Require $m$ large, $\nu_{\mathrm{com}}>0$, estimates $\hat{\theta}^{*(l)}$ and variances $U^{*(l)}$ for $l = 1, \dots, m$ calculated from imputed datasets $D^{(l)} = (D_{\mathrm{obs}}, D_{\mathrm{mis}}^{(l)})$
			\For{$l$ in $1, \dots, m$} \State {Sample $\theta^{*(l)}  \sim t_{\nu_{\mathrm{com}}}(\hat{\theta}^{*(l)}, U^{*(l)})$ independently}
			\EndFor
		\end{algorithmic}
	\end{algorithm}
	\noindent In Section \ref{sec:diagnostics}, we use ABpool to develop a diagnostic to assess the fit of Rubin's $t$-approximation for a given analysis.
	
	\section{Understanding the posterior approximation given by Rubin's rules}\label{sec:theory} 
	In this section we investigate when and why Rubin's rules may poorly capture the shape of the posterior distribution, by examining differences in posterior skewness, kurtosis and variance. We also establish the asymptotic equivalence of ABpool and Rubin's rules under certain regularity conditions, helping to explain why the methods tend to give similar inference in large samples.
	
	\subsection{Asymptotic equivalence of approximate Bayesian pooling and Rubin's rules}\label{subsec:ABpool_Rubin_asymptotics-sec:theory}
	Rubin (1987) makes two additional assumptions to justify the posterior approximation: (3.3.2) that the sampling distribution of the post-imputation estimate $\hat{\theta}^{*(l)}$ tends toward a Gaussian, and (3.3.3) that the sampling distribution of the variance $U^{*(l)}$ has substantially lower-order variability than that of the estimate $\hat{\theta}^{*(l)}$ \cite{rubin1987multiple}. We formalize these assumptions in Section \ref{supp-subsec:ABpool_Rubin_equiv-sec:theory} (Supplementary Material), and establish the asymptotic equivalence of ABpool and Rubin's rules for $m=\infty$, under these assumptions and additional regularity conditions. Consequently, under conditions for which Rubin's rules provide asymptotically valid frequentist inference \cite{wang1998large}, approximate Bayesian pooling does so as well. While the two methods agree asymptotically under these assumptions, they may give different inference in finite samples, motivating the investigation of posterior moments in the following section.
	
	\subsection{Understanding posterior shape after multiple imputation}\label{subsec:moments-sec:theory}
	We now characterise the posterior moments given by a general class of mixtures of completed-data posterior distributions, which includes both ABpool, and the true observed-data posterior under certain assumptions. Comparing these moments to those of Rubin's $t$-approximation provides insight into when Rubin's rules may poorly capture the shape of the posterior distribution.\\
	Let $\theta^*$ be a random variable generated as follows: first impute the missing data \\$D_\mathrm{mis}^* \sim p(D_\mathrm{mis} \mid D_\mathrm{obs})$ to generate completed data $D^* = (D_\mathrm{obs}, D_\mathrm{mis}^*)$, then sample $\theta^* \mid D^* \sim \pi^*(\theta \mid D^*)$, where $\pi^*$ denotes the completed-data posterior distribution used for inference. $\pi^*$ may be equal to the true completed-data posterior, or an approximation to it. Assume that the completed-data posterior mean is equal to the completed-data estimate $\E\left[\theta^* \mid D^* \right] = \hat{\theta}^*$ and let $W^* = \Var\left(\theta^* \mid D^*\right)$. Let $\bar{\theta}_\infty = E\big[\hat{\theta}^* \mid D_{\mathrm{obs}} \big]$, $B_\infty = \Var\big[\hat{\theta}^* \mid D_{\mathrm{obs}} \big]$, and $\bar{W}_\infty = E\big[W^* \mid D_\mathrm{obs}\big]$. Let $\gamma_1(X)$ denote the skewness of a random variable $X$. Let $\lambda = \frac{B_\infty}{B_\infty + \bar{W}_\infty}$ be the proportion of variance attributable to the missing data. Then we show in Section \ref{supp-subsubsec:general_moments-subsec:approximating-sec:theory} (Supplementary Material) that the posterior skewness of $\theta^*$ is given by
	\begin{align}
		\gamma_1(\theta^* \mid D_\mathrm{obs}) = {}& \gamma_1(\hat{\theta}^* \mid D_\mathrm{obs}) \, \lambda^{3/2} + 3 \, \frac{\Cov\left[W^*, \hat{\theta}^*   \mid D_\mathrm{obs} \right]}{\left(B_\infty + \bar{W}_\infty\right)^{3/2}} \nonumber\\
		& + \E\left[ \gamma_1\left(\theta^* \mid D^*\right) \left(\frac{W^*}{\bar{W}_\infty}\right)^{3/2} \mid D_\mathrm{obs} \right] (1-\lambda)^{3/2} \label{eq:general_skewness}
	\end{align}
	Hence skewness in the observed-data posterior $\pi(\theta^* \mid D_\mathrm{obs})$ comes from three sources: (i) skewness in the completed-data estimates $\hat{\theta}^*$, (ii) covariance between the completed-data estimates $\hat{\theta}^*$ and the variances $W^*$, and (iii) skewness in the completed-data posterior distributions $\gamma_1(\theta^* \mid D^*)$. An alternative expression (Supplementary Material, Section \ref{supp-subsubsec:general_moments-subsec:approximating-sec:theory}) shows the first two terms are attenuated when $\lambda$ is small, while the final term is attenuated when $\lambda$ is large.\\
	Rubin's approximation does not account for any of these three contributions to posterior skewness, but rather assumes the observed-data posterior skewness is 0. Approximate Bayesian pooling arises as a special case of the mixture posterior, with $W^* = \frac{\nu_\mathrm{com}}{\nu_\mathrm{com}-2} \, U^*$ and $\gamma_1\left(\theta^* \mid D^*\right) = 0$. Therefore, ABpool accounts for the first two contributions to posterior skewness, but assumes the completed-data posteriors are symmetric, hence sets the third term to 0. Bayesian inference after MI \cite{zhou2010note} accounts for all three terms.\\
	Hence Rubin's rules may fail to capture posterior skewness when the estimates $\hat{\theta}^*$ are skewed or the completed-data estimates $\hat{\theta}^*$ and variances $U^*$ have substantial covariance. These contributions will be downweighted when $\lambda$ is small. Covariance between $\hat{\theta}^*$ and $U^*$ occurs naturally in certain generalized linear models, such as Poisson and logistic regression, where the estimated variance is a function of the fitted parameter (Section \ref{supp-subsubsec:Poisson_logistic-subsec:approximating-sec:theory}, Supplementary Material). ABpool may give a poor approximation when the completed-data posterior $t$-approximation fits poorly (e.g.\ due to skewness). When $\lambda$ is large, the error in the ABpool posterior skewness will be attenuated, meaning ABpool may be especially useful as an alternative to Rubin's rules in such scenarios.\\
	In Section \ref{supp-subsec:approximating-sec:theory} we show that for finite $\nu_{\mathrm{com}}$ Rubin's rules overestimates the true posterior variance, provided that the variances exist, $\E\left[\theta^* \mid D^* \right] = \hat{\theta}^*$ and $\bar{W}_\infty \leq \frac{\nu_\mathrm{com}}{\nu_\mathrm{com}-2}\bar{U}_\infty$. It follows that Rubin's approximation has a larger posterior variance than ABpool. Our theory further suggests that when finite-sample assumptions analogous to Rubin's (3.3.2) and (3.3.3) hold, ABpool and Rubin's rules will give approximately symmetric posteriors, whereas Rubin's approximation may have larger kurtosis than the ABpool posterior (Section \ref{supp-subsubsec:comparison-subsec:approximating-sec:theory}, Supplementary Material). Thus when $\nu_{\mathrm{com}}$ is finite, Rubin's rules may give overly wide uncertainty intervals compared to the true posterior and to ABpool.\\
	Using a Cornish-Fisher expansion, we present a formula to estimate the impact of discrepancies in posterior moments on uncertainty intervals (Section \ref{supp-subsubsec:Cornish_Fisher-subsec:approximating-sec:theory}, Supplementary Material). This demonstrates that posterior skewness primarily shifts the uncertainty interval, whereas excess kurtosis primarily changes its width. Hence when applying Rubin's rules, posterior skewness may have a greater impact on coverage for one-sided intervals than for two-sided intervals. The formula also suggests that skewness may have a larger impact on interval bounds, hence we focus on skewness in the main text. These results motivate a diagnostic to assess whether Rubin's rules reasonably approximate the posterior distribution for a given analysis, which we consider in the following section.
	
	\section{Diagnostic workflow for Rubin's rules}\label{sec:diagnostics}
	An ideal diagnostic would compare Rubin's rules to the true observed-data posterior, which could be sampled from via Bayesian inference after MI under certain assumptions. We propose a diagnostic based on ABpool, which is a less computationally demanding alternative. Our diagnostic is useful when the completed-data posterior $t$-approximation is expected to be reasonable. \\
	Our diagnostic is as follows: first generate sufficiently many imputations (e.g.\ 200 or more), fit Rubin's rules, and draw one ABpool sample per imputation. Then compare the ABpool samples to quantiles of Rubin's $t$-approximation in a quantile--quantile (Q--Q) plot.\\
	If the plot shows a systematic departure from the identity line, then Rubin's $t$-approximation differs in distribution to the ABpool posterior. Small irregular departures can be expected due to Monte Carlo variation. Where it is unclear if a departure is substantial or due to noise, the observed Q--Q plot may be compared with reference Q--Q plots constructed using samples of the same size drawn from Rubin's $t$-distribution \cite{buja2009statistical}. In our examples, 200 imputations were sufficient to suggest a difference in distributions; differences were clearer with 500 imputations. \\
	Where the ABpool posterior approximation is believed to be reasonable, observing a difference in distributions suggests that Rubin's rules poorly approximates the shape of the observed-data posterior. In this case we suggest an alternative method should be considered, such as ABpool, Bayesian inference after MI, or combining the bootstrap with MI. Where no difference in distribution is observed, then Rubin's rules may be appropriate. If the diagnostic is inconclusive, it can be repeated with a larger number of imputations. We stress that the diagnostic relies on the ABpool approximation being reasonable, which requires the completed-data posterior distributions to be approximately $t_{\nu_{\mathrm{com}}}(\hat{\theta}^*,U^*)$. Where this is not expected to hold, the samples could instead be drawn from Bayesian inference after MI. We present the diagnostic workflow in Algorithm~\ref{alg:diagnostic}, and give a worked example in Section \ref{sec:real_data}.
	
	\begin{algorithm}[H]
		\caption{Diagnostic workflow for Rubin's rules}\label{alg:diagnostic}
		\begin{algorithmic}[1]
			\Require The completed-data posterior is approximately $t_{\nu_{\mathrm{com}}}(\hat{\theta}^*,U^*)$.
			\State Generate around $m = 200$ or more imputations
			\State Fit Rubin's rules and ABpool, drawing one ABpool sample per imputation
			\State Compare the ABpool samples with quantiles of Rubin's $t$-approximation in a Q--Q plot.
			\Statex No systematic difference: perform inference using Rubin's rules.
			\Statex Systematic difference: perform inference using an alternative method such as ABpool, increasing $m$ if necessary.
		\end{algorithmic}
	\end{algorithm}
	\noindent The above diagnostic workflow is implemented in the R package \texttt{abpool} \citep{phillips2026abpool}. Compared with applying Rubin's rules alone, this workflow may incur modest additional computational costs, primarily from the need to generate an increased number of imputations. \\
	Where Rubin's $t$-approximation appears to be poor, we suggest two exploratory diagnostics which may help to indicate the cause of the discrepancy. First, the completed-data estimates $\hat{\theta}^*$ can be compared to a Gaussian distribution in a Q--Q plot, to assess the appropriateness of the Gaussian approximation underlying Rubin's assumption (3.3.2) \cite{rubin1987multiple}. Second, the contributions to posterior moments of the ABpool approximation, such as skewness, can be estimated from the completed-data estimates and variances (Eq.\ \ref{supp-eq:ABpool_skewness}, Supplementary Material). However, hundreds or even thousands of imputations may be required to accurately estimate the posterior moments.
	
	\section{Simulations}\label{sec:simulations}
	We conducted a simulation study to investigate the performance of Rubin's rules and ABpool across regression settings where the posterior shape may vary. We simulated data from linear, logistic and Cox regression models. We included a binary covariate $Z$ and the key covariate $X$, which was either simulated from a Gaussian distribution, or from a lognormal distribution such that it had a skewness of 2. We set values of $X$ to be missing completely at random. We varied the number of fully observed datapoints $n_\mathrm{obs} = 10, 20, 50, 100, 200$. For each value of $n_\mathrm{obs}$, we varied the total sample size $n$ to give proportions of missing $X$ of $9\%, 29\%, 50\%, 71\%$ and $90\%$. We imputed the missing data from a Bayesian posterior chosen to mirror the data generating process. We simulated 5000 datasets for each scenario, and compared the pooling methods in terms of power and coverage for $\beta_X$, the effect of $X$ on the outcome $Y$. We also compared uncertainty interval midpoints and widths from ABpool and Rubin's rules to those from Bayesian inference (Bayes), and the performance of one-sided intervals. For the primary comparison, we used $\nu_{\mathrm{com}} = n - p$ for linear regression and $\nu_{\mathrm{com}} = \infty$ for logistic and Cox regression. In the Supplementary Material we also investigated the sensitivity of the results to the choice of $\nu_{\mathrm{com}}$. Detailed information about the simulation study setup, and complete results, are given in Section \ref{supp-sec:simulations} (Supplementary Material).\\
	For two-sided uncertainty intervals, Rubin's rules and ABpool generally achieved nominal coverage across the simulation scenarios, using the appropriate choice of $\nu_{\mathrm{com}}$ for each model (Fig.\ \ref{supp-fig:Sims_coverage}). Differences between the methods decreased for larger sample sizes, consistent with our large-sample equivalence result. Results were broadly similar whether the covariate $X$ was normally distributed or skewed.\\
	For one-sided uncertainty intervals, undercoverage was observed in some settings (Fig.\ \ref{supp-fig:Sims_coverage_lower}, \ref{supp-fig:Sims_coverage_upper}), more commonly for Rubin's rules than for ABpool. These differences largely corresponded to the midpoint of Rubin's uncertainty intervals being displaced relative to Bayes (Fig.\ \ref{supp-fig:Sims_midpoint}), consistent with the effect of posterior skewness predicted by our theoretical results. ABpool had a smaller midpoint discrepancy from Bayes than Rubin's rules on average, although not universally. In small sample settings with a small proportion of missingness, ABpool and Rubin's rules showed a similar discrepancy from Bayes. This suggests both methods may have exhibited error arising from completed-data posterior skewness.\\
	In small samples, Rubin's rules generally gave wider uncertainty intervals than ABpool when $\nu_\text{com}$ was finite. With infinite $\nu_\text{com}$ both methods gave intervals of a similar width, narrower than those with finite $\nu_\text{com}$ (Fig.\ \ref{supp-fig:Sims_interval_width}). Differences in power were due to both differences in interval width and shifts in the bounds of the uncertainty intervals (Fig.\ \ref{supp-fig:Sims_power}, Table \ref{tab:sim_results}). For linear regression, ABpool gave higher power than Rubin's rules with small samples and low missingness, whereas Rubin's rules gave higher power under high missingness for linear and Cox regression. The largest difference in power was observed for logistic regression, where ABpool gave higher power than Rubin's rules, most notably with small $n_\mathrm{obs}$, high missingness, and a skewed covariate (Supplementary Material, Section \ref{supp-subsec:results-sec:simulations}).\\
	The number of imputations also affected the performance of the methods. Results suggested that in our simulation settings, roughly $m = 100$ imputations gave near maximum power for Rubin's rules. For ABpool and Bayes when taking $J=1$ sample per imputation, the average coverage across scenarios was 95\% using $1000$ imputations, compared to 94\% when using $100$ imputations (Table \ref{supp-tab:sim_results_average}). To investigate the number of imputations required for accurate interval estimation, we conducted an additional small simulation study, testing the Monte Carlo accuracy of the quantiles when varying the number of imputations $m$ and the number of draws per imputation $J$ for 5 fixed datasets. Calculating the quantiles of the finite mixture directly substantially reduced the number of imputations $m$ required for ABpool when $\lambda$ was small, bringing $m$ close to that required for Rubin's rules. When $\lambda$ was large, directly pooling had a minimal impact, and ABpool required 2-3 times as many imputations as Rubin's rules (Section \ref{supp-subsec:m_J_sims-sec:simulations}, Supplementary Material).
	
	\begin{table}
		\captionof{table}{\textbf{Selected simulation results}}
		\centering
		\begin{tabular}{rrrrrr}
			\toprule
			\multicolumn{2}{c}{ } & \multicolumn{2}{c}{Coverage} & \multicolumn{2}{c}{Power} \\
			\cmidrule(l{3pt}r{3pt}){3-4} \cmidrule(l{3pt}r{3pt}){5-6}
			$n$ & Missing $X$ (\%) & Rubin & ABpool & Rubin & ABpool\\
			\midrule
			\addlinespace[0.3em]
			\multicolumn{6}{c}{\textbf{Linear regression ($n_{\mathrm{obs}}=10$)}}\\
			\hspace{1em}11 & 9\% & 0.96 & 0.95 & 0.78 & 0.81\\
			\hspace{1em}20 & 50\% & 0.97 & 0.95 & 0.86 & 0.85\\
			\hspace{1em}100 & 90\% & 0.98 & 0.96 & 0.93 & 0.89\\
			\addlinespace[0.3em]
			\multicolumn{6}{c}{\textbf{Logistic regression ($n_{\mathrm{obs}}=50$)}}\\
			\hspace{1em}55 & 9\% & 0.96 & 0.96 & 0.75 & 0.76\\
			\hspace{1em}100 & 50\% & 0.97 & 0.96 & 0.76 & 0.79\\
			\hspace{1em}500 & 90\% & 0.97 & 0.95 & 0.78 & 0.81\\
			\bottomrule
		\end{tabular}\\
		\vspace{5pt}
		\raggedright Results for the smallest number of fully-observed data $n_{\mathrm{obs}}$ included in our study for linear regression and logistic regression, with a partially missing Gaussian covariate $X$. Results are presented assuming $\nu_\mathrm{com} = n - p$ with $p=3$ for linear regression, and assuming $\nu_\mathrm{com} = \infty$ for logistic regression.
		\label{tab:sim_results}
	\end{table}
	
	\section[Real data examples]{Real data examples}\label{sec:real_data}
	We demonstrate the diagnostic workflow using an analysis of the association between HPV prevalence and cervical cancer incidence, and compare the results from Rubin's rules and ABpool with Bayesian inference after MI. We also consider two further medical examples.
	\subsection{HPV and cervical cancer correlation}
\begin{figure}
		\centering
		\includegraphics[width=\textwidth]{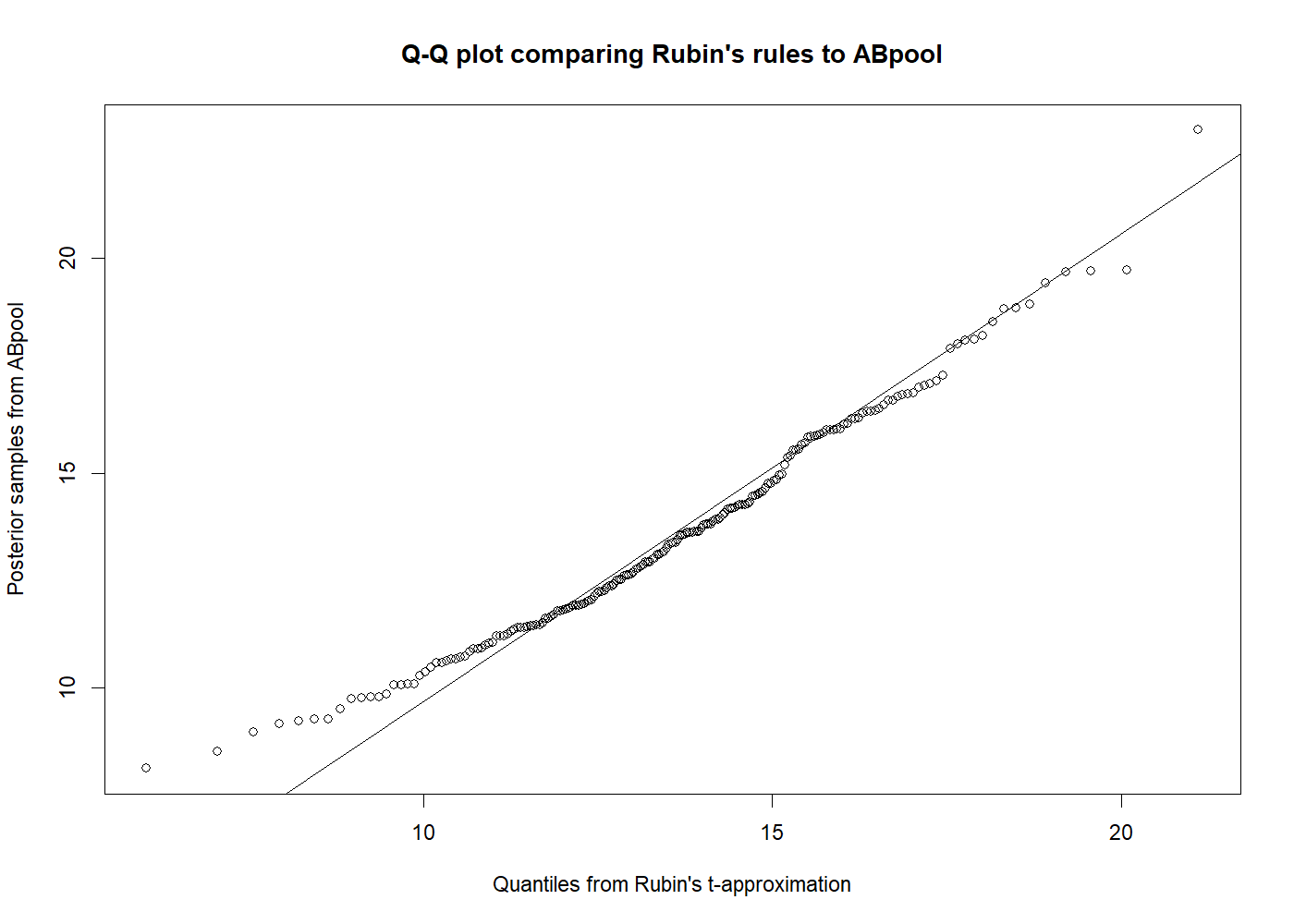}
		\caption{\textbf{A Q--Q plot comparing the distribution of $\theta_2$ estimated by Rubin's rules to approximate Bayesian pooling.\\} A quantile--quantile plot comparing 200 samples from approximate Bayesian pooling to the quantiles given by Rubin's rules, where both methods assume a Gaussian complete-data posterior distribution. Systematic deviation from the straight line indicates the two distributions differ.}\label{fig:Plummer_QQ_diagnostic}
	\end{figure}

\begin{figure}
		\centering
		\includegraphics[width=\textwidth]{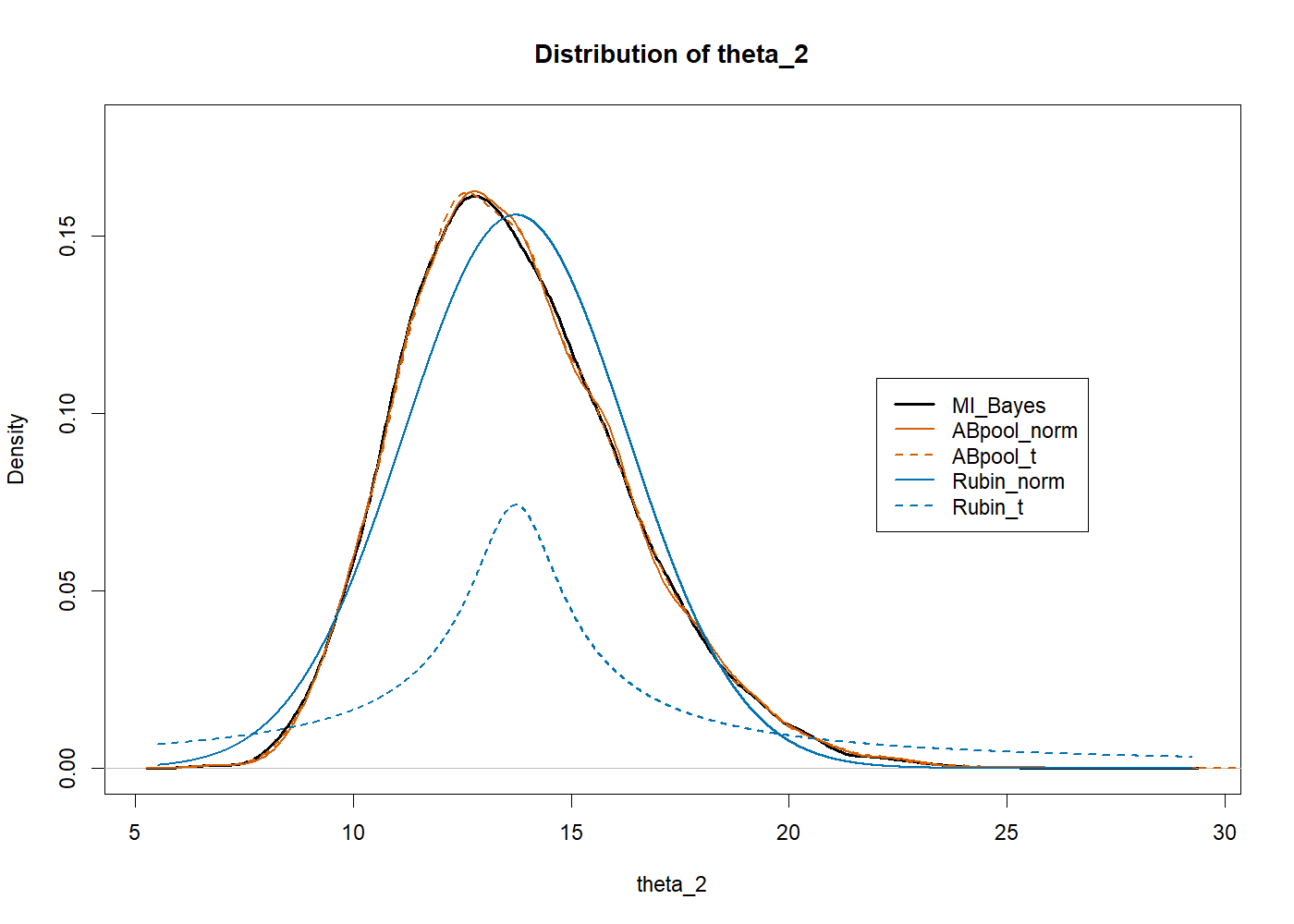}
		\caption{\textbf{The distribution of $\theta_2$ estimated by Rubin's rules, approximate Bayesian pooling and Bayesian inference after multiple imputation.\\} The posterior distribution for the slope $\theta_2$. The black, orange and blue lines denote the posterior distribution estimated by Bayesian inference after multiple imputation (MI\_Bayes), approximate Bayesian pooling (ABpool) and Rubin's rules (Rubin) respectively. For approximate Bayesian pooling and Rubin's rules, the solid line denotes the method assuming a Gaussian distribution given complete data, and the dashed line denotes the method assuming a $t$-distribution given complete data ($\nu_\mathrm{com} = 11$).}\label{fig:Plummer_theta_2}
	\end{figure}

	We reproduce an analysis of Plummer (2015), investigating the correlation between human papillomavirus (HPV) prevalence and cervical cancer incidence in women across 13 different countries \cite{plummer2015cuts, maucort2008international}. \\
	In country $i = 1, \dots, 13$, let the outcome $Y_i$ be the number of cervical cancer cases arising from $T_i$ woman-years of follow up, and $Z_i$ the number of women infected with ``high-risk" HPV in a sample size of $N_i$ from the same country. Assume
	\begin{align}
		Z_i & \sim \mathrm{Binomial}(N_i,\varphi_i), \label{eq:Plummer_binom} \\
		Y_i & \sim \mathrm{Poisson}(\mu_i), \label{eq:Plummer_Poisson_outcome} \\
		\mu_i & = \lambda_i T_i \, . \label{eq:Plummer_Poisson_mean}
	\end{align}
	Further assume that the cervical cancer incidence $\lambda_i$ relates to the underlying high-risk HPV prevalence $\varphi_i$ by
	\begin{align}
		\log(\lambda_i) = \theta_1 + \theta_2 \varphi_i \, . \label{eq:Plummer_Poisson_rate}
	\end{align}
	We then focus on the slope parameter $\theta_2$, which denotes the strength of association between HPV prevalence and cervical cancer incidence. We drew multiple imputations for the latent HPV prevalence $\varphi_i$, which we treated as missing data. Because the dose-response relationship is speculative, Plummer used a cut model, which prevents feedback from the cancer incidence data $Y_i$ from biasing estimates for $\varphi_i$ \cite{plummer2015cuts}. We followed this approach, using the HPV data alone in the model to impute the prevalence estimates $\varphi_i$, which we then included in the model for cancer incidence $Y_i$ (Section \ref{supp-sec:real_data}, Supplementary Material). The most appropriate choice for the degrees of freedom is $\nu_\mathrm{com} = \infty$ for the Poisson model, corresponding to a Gaussian complete-data approximation.\\
	We apply the diagnostic workflow presented in Section \ref{sec:diagnostics}. We generated 200 imputations, and compare the resulting ABpool samples to the quantiles from Rubin's $t$ approximation in a Q--Q plot. The Q--Q plot suggests posterior skewness may be present, which Rubin's rules cannot capture (Figure \ref{fig:Plummer_QQ_diagnostic}). Therefore we perform subsequent inference using ABpool.\\
	To assess how well Rubin's rules and ABpool approximate the observed-data posterior, we compare their results with Bayesian inference after MI. To allow the density of the posterior distribution to be compared, we increased the number of imputations to 10,000. Figure \ref{fig:Plummer_theta_2} shows the results for the slope $\theta_2$ under each pooling method. We also include results from Rubin's rules and ABpool using $\nu_{\mathrm{com}} = n - p = 11$, which is the default in the R package \texttt{mice} \cite{van2011mice}, to illustrate the impact of the choice of $\nu_{\mathrm{com}}$. Both ABpool approximations closely reproduce the posterior distribution given by Bayesian inference after MI (Fig.\ \ref{fig:Plummer_theta_2}), producing very similar uncertainty intervals (Table \ref{supp-tab:Plummer_theta_2}). Rubin's rules does not match the posterior distribution given by MI\_Bayes (Fig.\ \ref{fig:Plummer_theta_2}), as the posterior has positive skew (0.55), whereas Rubin's rules assumes the posterior is symmetric. Hence Rubin's rules gives confidence intervals which are shifted towards smaller values of $\theta_2$ (Table \ref{supp-tab:Plummer_theta_2}). Applying Rubin's rules with finite $\nu_{\mathrm{com}} = 11$ produces extremely heavy tails and an extremely wide confidence interval.\\
	Including the time to generate 10,000 imputations, ABpool was over 2 times faster to run than MI\_Bayes, and over 17 times faster ignoring the imputation time.
	
	\noindent
	
	\noindent
	
	\subsection{Joint model for COVID-19 antibody decay, vaccine efficacy and correlates of protection}
\begin{figure}
		\centering
		\includegraphics[width=\textwidth]{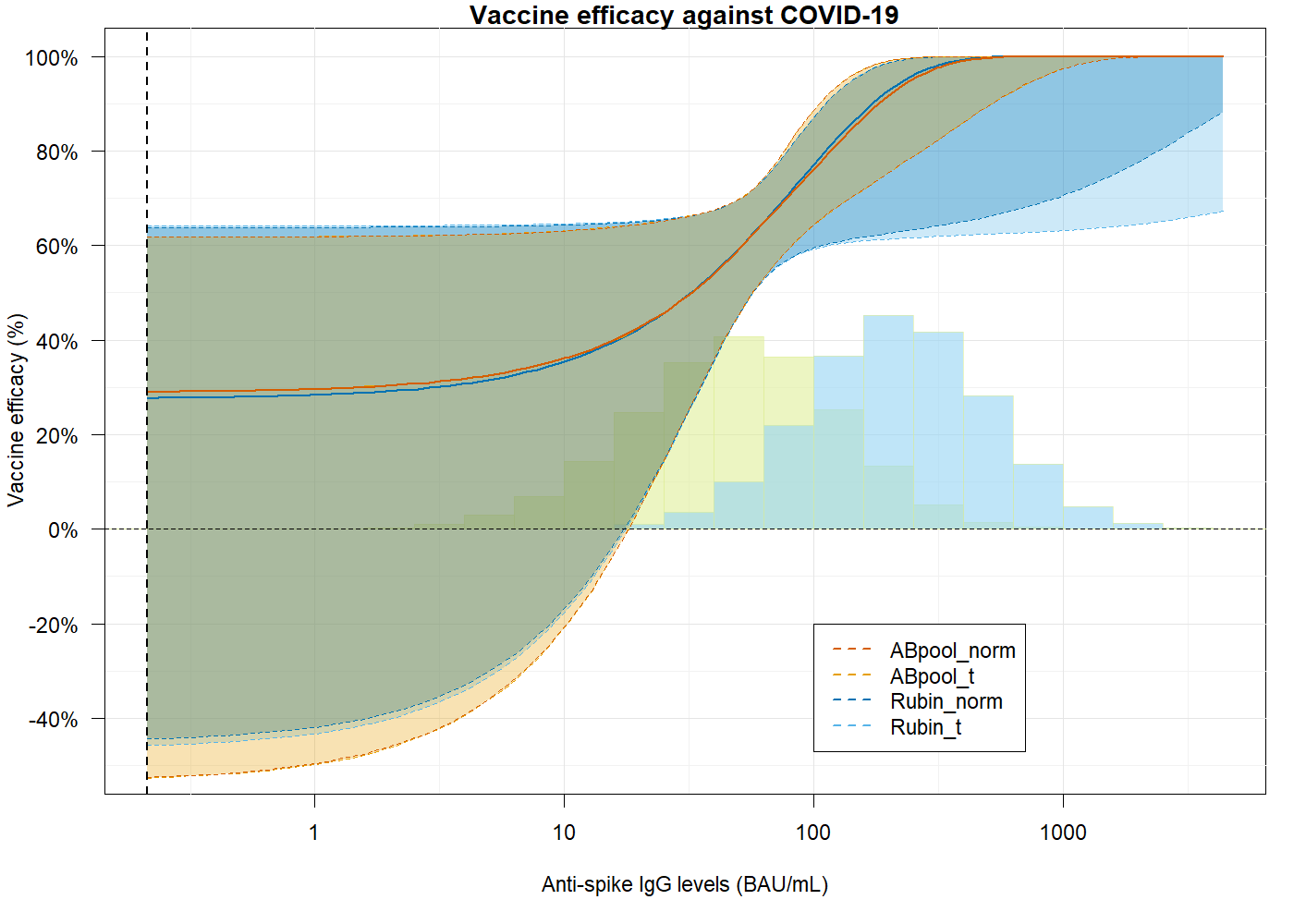}
		\caption{\textbf{Vaccine efficacy against primary symptomatic COVID-19 infection, plotted against antibody level at time of exposure\\} Vaccine efficacy (VE) (\%) plotted against anti-spike IgG antibody levels (BAU/mL) at time of exposure on a log scale. Solid curves denote posterior medians, dotted lines and shaded regions denote 95\% uncertainty intervals. The orange and red curves show the results given by Approximate Bayesian pooling assuming a $t$ and Gaussian (norm) complete-data posterior respectively. These two methods give indistinguishable results. The light and dark blue curves show results given by Rubin's rules assuming a $t$ and Gaussian (norm) complete-data posterior respectively. The Gaussian completed-data approximation is the primary comparison for this Cox regression analysis; the t approximations are also shown to illustrate sensitivity to the choice of complete-data degrees of freedom. For vaccine efficacy at large antibody levels, Rubin's rules shows far greater uncertainty as to the lower bound of the 95\% uncertainty interval.\\
		The vertical dotted line shows the lower limit of quantification (LLOQ), 0.21 BAU/mL. The blue histogram shows the distribution of the predicted antibody levels at 28 days since the second dose, and the green histogram at 182 days post second dose.}\label{fig:COVID_VE_antibody_MI}
	\end{figure}

	Our second example, which originally motivated the development of Approximate Bayesian pooling, comes from an analysis of a COVID-19 vaccine trial, the COV002 trial \cite{voysey2021safety, phillips2024improved}. The analysis and study design was presented in detail in Phillips et al.\ (2024), using ABpool with $\nu_{\mathrm{com}} = \infty$ to run the analysis \cite{phillips2024improved}. We aimed to evaluate how COVID-19 vaccine efficacy relates to the vaccine-induced antibody level present at the time of exposure to the disease.\\
	We modelled decaying antibody levels and time-to-infection for the 4605 individuals in the vaccine arm, assuming no antibody response for the control individuals. A fully Bayesian joint model for longitudinal and time-to-event data failed to converge, potentially due to the large number of random effects, the presence of non-linear transformations in the model, and the small number of antibody measurements per individual. Therefore, we employed a two-stage multiple imputation approach to overcome this. We treated the true antibody trajectories as missing data, and imputed them from a Bayesian hierarchical model. We then included the antibody trajectories in a time-varying Cox proportional hazards model for the time-to-infection \cite{cox1972regression}. The estimated vaccine efficacy at antibody level $A$ was given by
	\begin{align}
		\mathrm{VE}(A) = 1 - \exp(\gamma A + \zeta) \label{eq:VE_A}
	\end{align}
	for slope $\gamma$ and intercept $\zeta$ of the effect due to vaccine-induced antibodies. We derived estimates and uncertainty intervals for $\gamma A + \zeta$ at each value of $A$, as the parameters are likely to be better approximated by a Gaussian on this scale \cite{white2011multiple, marshall2009combining}. These were then transformed into estimates and intervals for $\mathrm{VE}(A)$.\\
	When fitting the Cox model after multiple imputation, we observed skewness in the distribution of the completed-data estimates for both $\gamma$ and $\zeta$ (Figure \ref{supp-fig:COVID_QQ}). This raised concerns about the appropriateness of Rubin's $t$-approximation for this analysis, and motivated the development of ABpool. The imputation and analysis methods are explained in greater detail by Phillips et al.\ \cite{phillips2024improved}.\\
	A Q--Q plot comparing ABpool samples to the quantiles given by Rubin's rules using $\nu_{\mathrm{com}} = \infty$ shows a systematic departure from the identity line, suggesting the presence of posterior skewness unaccounted for by Rubin's rules (Figure \ref{supp-fig:COVID_QQ}). Hence, an alternative method such as ABpool may be more appropriate.\\
	We now examine how the differences between Rubin's rules and ABpool affect uncertainty intervals for the estimated vaccine efficacy. Bayesian inference after MI was not attempted due to computational constraints. Justification for the application of approximate Bayesian pooling to Cox's partial likelihood is given in Section \ref{supp-subsec:Cox-sec:theory} (Supplementary Material).\\
	Figure \ref{fig:COVID_VE_antibody_MI} shows the relationship between the estimated vaccine efficacy and the predicted antibody level at the time of exposure. At antibody levels of 100 BAU/mL or greater, the pooling methods give noticeably different uncertainty intervals. The approximate Bayesian pooling methods give a tighter uncertainty interval, concentrating on higher estimates of vaccine efficacy. Rubin's rules gives a much wider uncertainty interval, including the possibility of vaccine efficacy being much lower. This example demonstrates that the choice of pooling method can meaningfully affect uncertainty intervals in medical research.
	\noindent
	
	\subsection{SUPPORT}
	A final example, which is from the SUPPORT study \cite{connors1995support,knaus1995support}, is given in Section \ref{supp-subsec:SUPPORT-sec:real_data} (Supplementary Material). We impute skewed missing covariates in a Cox regression with 1000 individuals via predictive mean matching \cite{little1988missing}. Although the completed-data estimates are noticeably skewed, the Q--Q diagnostic suggests no systematic difference between the approximations given by Rubin's rules and ABpool. Rubin's rules and ABpool give very similar results; ABpool only exhibits slight posterior skewness. This illustrates that even where MLEs are highly skewed, ABpool and Rubin's rules may still give similar results when $\lambda$ is small, i.e.\ the missing data has only a small contribution to the posterior variance.
	
	\section{Discussion}\label{sec:discussion}
	In this paper, we investigated how well Rubin's rules approximate the observed-data posterior after multiple imputation. We developed theory showing when and why the posterior shape may differ from Rubin's approximation. We proposed a graphical diagnostic to assess the fit of Rubin's rules for a given analysis. Finally, we presented an approximate Bayesian pooling method (ABpool), which forms the basis of the diagnostic and provides an alternative when Rubin's approximation fits poorly. \\
	Our theoretical results provide insight into when the observed-data posterior shape may differ from Rubin's $t$-approximation. These differences may be substantial when the completed-data estimates are meaningfully non-Gaussian, when the variability in the completed-data posterior variances is large relative to the variability in the completed-data estimates, or when the completed-data posterior is poorly approximated by the large-sample $t$-distribution used for complete-data inference. Where all other quantities are held constant, the first two contributions have a smaller impact when the proportion of the variance attributable to missing data $\lambda$ is small, and the last contribution has a smaller impact when $\lambda$ is large. Differences in posterior skewness primarily shift uncertainty intervals, and differences in variance or excess kurtosis primarily affect their width.\\
	Differences between Rubin's rules and the observed-data posterior may be more pronounced in small samples, with skewed or heavy tailed data, and in non-linear models, including certain generalised linear models. In some cases, performing the analysis on a transformed scale may cause Rubin's approximation to be more reasonable \cite{marshall2009combining}.\\
	We proposed a graphical diagnostic workflow to assess the fit of Rubin's posterior approximation for a given analysis. Samples from approximate Bayesian pooling are compared to quantiles from Rubin's $t$-approximation in a Q--Q plot. A substantial difference in distribution indicates that Rubin's rules may not properly account for the shape of the posterior distribution, so an alternative pooling method should be considered. Where no systematic difference is observed, Rubin's rules may be appropriate, providing the completed-data approximation is reasonable. The diagnostic may require around 200 imputations to notice a systematic difference in distributions; generating these may increase computation time compared to existing practice. The diagnostic is only appropriate where the completed-data posterior distribution is reasonably approximated by the large-sample approximation $t_{\nu_{\mathrm{com}}}(\hat{\theta}^*,U^*)$. Where this does not hold, samples from Bayesian inference after MI could be used in the diagnostic instead.\\
	When the diagnostic indicates that Rubin's rules poorly approximate the observed-data posterior, another pooling method should be considered. Bayesian inference after MI targets the observed-data posterior directly \cite{zhou2010note}, but requires eliciting prior distributions and may increase computation time. Approximate Bayesian pooling may be less computationally demanding, but requires the completed-data posterior $t$ approximation to be reasonable. Another alternative is to combine the bootstrap with multiple imputation \cite{schomaker2018bootstrap, brand2019combining, bartlett2020bootstrap}.\\
	In our simulations, Rubin's rules often performed well in terms of frequentist coverage and power, even in settings where its uncertainty intervals differed from those given by Bayesian inference after MI. For two-sided confidence intervals, Rubin's rules and ABpool generally achieved nominal coverage, although for one-sided confidence intervals both methods sometimes undercovered. Our theory also suggests that Rubin's $t$-approximation can overestimate posterior variance and kurtosis when $\nu_{\mathrm{com}}$ is finite. This may lead to overcoverage, which we observed for Rubin's rules in small-sample linear regression. ABpool gave higher power in logistic regression, and linear regression with low missingness and small samples, whereas Rubin's rules gave higher power in linear and Cox regression with high missingness. Differences between the two methods decreased with sample size, consistent with our result that ABpool and Rubin's rules are asymptotically equivalent under suitable regularity conditions. Interval midpoints for ABpool were closer to those for Bayesian inference after MI on average, but not universally. In the HPV example, ABpool closely reproduced the observed-data posterior distribution, whereas Rubin's $t$-approximation did not account for posterior skewness, giving a notably worse approximation. The COVID-19 vaccine example demonstrates that the choice of approximation may materially affect the reported uncertainty intervals in medical research.\\
	Congeniality and correct specification are two standard assumptions underlying inference using Rubin's rules. Congeniality requires the imputation and analysis procedures to be compatible with a common Bayesian model \cite{meng1994multiple}. Violation of these assumptions may lead to biased estimates and invalid variance estimates \cite{robins2000inference}. ABpool and Bayesian inference after MI should not be expected to address these problems, since they rely on the same imputation and analysis models. Where these assumptions are not expected to hold, combining a bootstrap with MI may be a more appropriate method, giving valid variance estimates \cite{bartlett2020bootstrap}.\\
	Approximate Bayesian pooling may be especially useful for models involving latent variables, where fitting a joint Bayesian model may be computationally demanding or lead to convergence issues. The latent variables can be imputed multiple times, before fitting the completed-data analysis model and pooling the results, as demonstrated in our HPV and COVID-19 examples.\\
	A practical consideration when applying ABpool is the number of imputations required. Although a large number of imputations may be needed when sampling once per imputation, calculating the quantiles of the ABpool mixture directly may reduce this number. In our simulations, this reduced the required number of imputations substantially in scenarios where $\lambda$ was small, but made little impact in the HPV scenario where $\lambda$ was close to 1.\\
	We encourage analysts to assess the fit of Rubin's $t$-approximation before applying the method. This can be checked visually by comparing its quantiles with ABpool samples in a Q--Q plot. Where the diagnostic indicates a poor fit, another method should be considered to pool the completed-data inference, such as ABpool. The diagnostic workflow for Rubin's rules, and the ABpool method are implemented in the R package \texttt{abpool} \cite{phillips2026abpool}.
	
	\section*{Acknowledgements}
	We thank Jonathan Bartlett, Ben Lambert and Ian White for helpful comments on this project. ChatGPT (OpenAI) was used to assist with specific R programming problems, discuss the design of the second simulation study and refine its code, and suggest improvements to manuscript language and structure. ChatGPT also suggested the use of the Cornish-Fisher expansion, as well as changes to the proofs and statements of results in Section S1.1. The manuscript and mathematical proofs were written by the authors, who reviewed and evaluated all AI-generated suggestions before any were considered to incorporate into the manuscript or code.
	
	\section*{Funding}
	DJP discloses support for the research of this work from the Engineering and Physical Sciences Research Council (EP/W523781/1).
	
	\section*{Conflict of interest}
	The authors report no conflicts of interest.
	
	\section*{Data Availability}
	The data from the HPV and cervical cancer correlation example is available in the Supplementary Material of Plummer (2015) \cite{plummer2015cuts}. Data from the COV002 COVID-19 vaccine trial is available via request on the Vivli platform \url{https://doi.org/10.25934/PR00010299}, however this is unlikely to exactly match the dataset used in this analysis. The data from the SUPPORT example is available in the R package Hmisc, via command \verb|getHdata(support)| \cite{r, hmisc}. The ABpool method and diagnostic workflow for Rubin's rules are implemented in the R package \texttt{abpool} \cite{phillips2026abpool}. Code to generate the results in this paper, are available in the GitHub repository \url{https://github.com/danphillipsstats/ABpool_paper}.
	
	\section*{Materials \& Correspondence}
	Correspondence to Daniel J. Phillips, email: \href{mailto:daniel.phillips@paediatrics.ox.ac.uk}{daniel.phillips@paediatrics.ox.ac.uk}.

\bibliography{bibliography}

@Book{		  abramowitz1965handbook,
	title		= {Handbook of Mathematical Functions: with Formulas, Graphs,
	and Mathematical Tables},
	author	= {Abramowitz, Milton and Stegun, Irene A},
	volume	= {55},
	year		= {1965},
	publisher	= {Courier Corporation}
}

@Article{	  barnard1999small,
	title		= {Small-sample degrees of freedom with multiple imputation},
	author	= {Barnard, John and Rubin, Donald B},
	journal	= {Biometrika},
	volume	= {86},
	number	= {4},
	pages		= {948--955},
	year		= {1999},
	publisher	= {Oxford University Press}
}

@article{bartlett2020bootstrap,
	title={Bootstrap inference for multiple imputation under uncongeniality and misspecification},
	author={Bartlett, Jonathan W and Hughes, Rachael A},
	journal={Statistical Methods in Medical Research},
	volume={29},
	number={12},
	pages={3533--3546},
	year={2020},
	publisher={SAGE Publications Sage UK: London, England}
}

@book{billingsley1999convergence,
	title={Convergence of Probability Measures},
	author={Billingsley, Patrick},
	volume={2},
	year={1999},
	publisher={Wiley, New York}
}

@article{brand2019combining,
	title={Combining multiple imputation and bootstrap in the analysis of cost-effectiveness trial data},
	author={Brand, Jaap and van Buuren, Stef and le Cessie, Saskia and van den Hout, Wilbert},
	journal={Statistics in Medicine},
	volume={38},
	number={2},
	pages={210--220},
	year={2019},
	publisher={Wiley Online Library}
}

@article{buja2009statistical,
	title={Statistical inference for exploratory data analysis and model diagnostics},
	author={Buja, Andreas and Cook, Dianne and Hofmann, Heike and Lawrence, Michael and Lee, Eun-Kyung and Swayne, Deborah F and Wlckham, Hadley},
	journal={Philosophical Transactions: Mathematical, Physical and Engineering Sciences},
	pages={4361--4383},
	year={2009},
	publisher={JSTOR}
}

@Article{	  connors1995support,
	title		= {A controlled trial to improve care for seriously ill
	hospitalized patients: The study to understand prognoses
	and preferences for outcomes and risks of treatments
	{(SUPPORT)}},
	author	= {Connors, Alfred F and Dawson, Neal V and Desbiens, Norman
	A and Fulkerson, William J and Goldman, Lee and Knaus,
	William A and Lynn, Joanne and Oye, Robert K and Bergner,
	Marilyn and Damiano, Anne and others},
	journal	= {{JAMA}},
	volume	= {274},
	number	= {20},
	pages		= {1591--1598},
	year		= {1995},
	publisher	= {American Medical Association}
}

@Article{	  cornish1938moments,
	title		= {Moments and cumulants in the specification of
	distributions},
	author	= {Cornish, Edmund A and Fisher, Ronald A},
	journal	= {Revue de l'Institut international de Statistique},
	pages		= {307--320},
	year		= {1938},
	publisher	= {JSTOR}
}

@Article{	  cox1972regression,
	title		= {Regression models and life-tables},
	author	= {Cox, David R},
	journal	= {Journal of the Royal Statistical Society: Series B
	(Methodological)},
	volume	= {34},
	number	= {2},
	pages		= {187--202},
	year		= {1972},
	publisher	= {Wiley Online Library}
}

@article{ghosh2018on,
	author = {Joyee Ghosh and Yingbo Li and Robin Mitra},
	title = {{On the Use of Cauchy Prior Distributions for Bayesian Logistic Regression}},
	volume = {13},
	journal = {Bayesian Analysis},
	number = {2},
	publisher = {International Society for Bayesian Analysis},
	pages = {359 -- 383},
	year = {2018},
	doi = {10.1214/17-BA1051},
	URL = {https://doi.org/10.1214/17-BA1051}
}

@Manual{	  hmisc,
	title		= {Hmisc: Harrell Miscellaneous},
	author	= {Harrell, Jr, Frank E.},
	year		= {2025},
	note		= {R package version 5.2-0},
	url		= {https://hbiostat.org/R/Hmisc/}
}

@Article{	  knaus1995support,
	title		= {The {SUPPORT} prognostic model: Objective estimates of
	survival for seriously ill hospitalized adults},
	author	= {Knaus, William A and Harrell, Frank E and Lynn, Joanne and
	Goldman, Lee and Phillips, Russell S and Connors, Alfred F
	and Dawson, Neal V and Fulkerson, William J and Califf,
	Robert M and Desbiens, Norman and others},
	journal	= {Annals of Internal Medicine},
	volume	= {122},
	number	= {3},
	pages		= {191--203},
	year		= {1995},
	publisher	= {American College of Physicians}
}

@Article{	  kolassa2020validity,
	author	= {John E. Kolassa and Todd A. Kuffner},
	title		= {{On the validity of the formal Edgeworth expansion for
	posterior densities}},
	volume	= {48},
	journal	= {The Annals of Statistics},
	number	= {4},
	publisher	= {Institute of Mathematical Statistics},
	pages		= {1940 -- 1958},
	year		= {2020},
	doi		= {10.1214/19-AOS1871}
}

@Article{	  little1988missing,
	title		= {Missing-data adjustments in large surveys},
	author	= {Little, Roderick JA},
	journal	= {Journal of Business \& Economic Statistics},
	volume	= {6},
	number	= {3},
	pages		= {287--296},
	year		= {1988},
	publisher	= {Taylor \& Francis}
}

@Article{	  marshall2009combining,
	author	= {Marshall, Andrea and Altman, Douglas G. and Holder, Roger
	L. and Royston, Patrick},
	title		= {Combining estimates of interest in prognostic modelling
	studies after multiple imputation: current practice and
	guidelines},
	journal	= {BMC Medical Research Methodology},
	year		= {2009},
	month		= {Jul},
	day		= {28},
	volume	= {9},
	number	= {1},
	pages		= {57},
	doi		= {10.1186/1471-2288-9-57}
}

@Article{	  maucort2008international,
	title		= {{International Correlation between Human Papillomavirus
	Prevalence and Cervical Cancer Incidence}},
	author	= {Maucort-Boulch, Delphine and Franceschi, Silvia and
	Plummer, Martyn and the IARC HPV Prevalence Surveys Study Group},
	journal	= {{Cancer Epidemiology Biomarkers \& Prevention}},
	volume	= {17},
	number	= {3},
	pages		= {717--720},
	year		= {2008},
	publisher	= {American Association for Cancer Research}
}

@article{meng1994multiple,
	title={Multiple-imputation inferences with uncongenial sources of input},
	author={Meng, Xiao-Li},
	journal={Statistical Science},
	pages={538--558},
	year={1994},
	publisher={JSTOR}
}

@article{	  phillips2024improved,
	author	= {Phillips, Daniel J. and Christodoulou, Maria D. and Feng,
	Shuo and Pollard, Andrew J. and Voysey, Merryn and
	Steinsaltz, David},
	title		= {{Improved estimates of COVID-19 correlates of protection,
	antibody decay and vaccine efficacy waning: a joint
	modelling approach}},
	elocation-id	= {2024.07.02.24309776},
	year		= {2024},
	url           = {https://doi.org/10.1101/2024.07.02.24309776},
	doi		= {10.1101/2024.07.02.24309776},
	publisher	= {Cold Spring Harbor Laboratory Press},
	journal	= {medRxiv preprint}
}

@Manual{phillips2026abpool,
	author    = {Phillips, Daniel J.},
	title     = {{abpool: Approximate Bayesian Pooling for Multiple Imputation}},
	year      = {2026},
	version   = {0.1.0},
	publisher = {GitHub},
	url       = {https://github.com/danphillipsstats/abpool}
}

@Article{	  plummer2015cuts,
	title		= {Cuts in {B}ayesian graphical models},
	author	= {Plummer, Martyn},
	journal	= {Statistics and Computing},
	volume	= {25},
	pages		= {37--43},
	year		= {2015},
	publisher	= {Springer}
}

@Manual{	  r,
	title		= {{R: A Language and Environment for Statistical Computing}},
	author	= {{R Core Team}},
	organization	= {R Foundation for Statistical Computing},
	address	= {Vienna, Austria},
	year		= {2023},
	url		= {https://www.R-project.org/}
}

@Article{	  rashid2015using,
	title		= {Using mixtures of t densities to make inferences in the
	presence of missing data with a small number of multiply
	imputed data sets},
	author	= {Rashid, Sana and Mitra, Robin and Steele, Russell J},
	journal	= {Computational Statistics \& Data Analysis},
	volume	= {92},
	pages		= {84--96},
	year		= {2015},
	publisher	= {Elsevier}
}

@Misc{		  rstan,
	title		= {{RStan}: the {R} interface to {Stan}},
	author	= {{Stan Development Team}},
	note		= {R package version 2.32.6},
	year		= {2024},
	url		= {https://mc-stan.org/}
}

@Misc{		  stan_priors,
	title		= {{stan: Prior Choice Recommendations}},
	howpublished	= {\url{https://github.com/stan-dev/stan/wiki/prior-choice-recommendations}},
	note		= {Accessed: 2026-05-25}
}

@article{robins2000inference,
	title={Inference for imputation estimators},
	author={Robins, James M and Wang, Naisyin},
	journal={Biometrika},
	volume={87},
	number={1},
	pages={113--124},
	year={2000},
	publisher={Oxford University Press}
}

@Book{		  rubin1987multiple,
	author	= {Rubin, D. B.},
	pages		= 258,
	publisher	= {Wiley},
	title		= {Multiple Imputation for Nonresponse in Surveys},
	year		= 1987
}

@article{schomaker2018bootstrap,
	title={Bootstrap inference when using multiple imputation},
	author={Schomaker, Michael and Heumann, Christian},
	journal={Statistics in Medicine},
	volume={37},
	number={14},
	pages={2252--2266},
	year={2018},
	publisher={Wiley Online Library}
}

@Article{	  sinha2003bayesian,
	title		= {A {B}ayesian justification of {C}ox's partial likelihood},
	author	= {Sinha, Debajyoti and Ibrahim, Joseph G and Chen,
	Ming-Hui},
	journal	= {Biometrika},
	volume	= {90},
	number	= {3},
	pages		= {629--641},
	year		= {2003},
	publisher	= {Oxford University Press}
}

@Manual{	  stan,
	title		= {{S}tan Modeling Language Users Guide and Reference
	Manual},
	author	= {{{S}tan Development Team}},
	year		= {2022},
	version	= {2.30},
	url		= {https://mc-stan.org}
}

@Article{	  steele2010inference,
	title		= {Inference from multiple imputation for missing data using
	mixtures of normals},
	author	= {Steele, Russell J and Wang, Naisyin and Raftery, Adrian
	E},
	journal	= {Statistical Methodology},
	volume	= {7},
	number	= {3},
	pages		= {351--365},
	year		= {2010},
	publisher	= {Elsevier}
}

@Misc{		  supportdesc,
	author = {Harrell, Jr, Frank E.},
	title		= {SUPPORT Datasets Description (supportdesc)},
	year		= {2025},
	howpublished	= {\url{https://hbiostat.org/data/repo/supportdesc}},
	note		= {Accessed: 2025-09-26}
}

@Article{	  van2011mice,
	title		= {{mice: Multivariate Imputation by Chained Equations in R}},
	volume	= {45},
	doi		= {10.18637/jss.v045.i03},
	number	= {3},
	journal	= {Journal of Statistical Software},
	author	= {van Buuren, Stef and Groothuis-Oudshoorn, Karin},
	year		= {2011},
	pages		= {1–67}
}

@Book{		  van2012flexible,
	title		= {Flexible Imputation of Missing Data},
	author	= {Van Buuren, Stef},
	volume	= {10},
	year		= {2012},
	publisher	= {CRC press Boca Raton, FL}
}

@Article{	  voysey2021safety,
	title		= {Safety and efficacy of the {ChAdOx1 nCoV-19} vaccine
	({AZD1222}) against {SARS}-{CoV}-2: an interim analysis of
	four randomised controlled trials in {B}razil, {S}outh
	{A}frica, and the {UK}},
	author	= {Voysey, Merryn and Clemens, Sue Ann Costa and Madhi,
	Shabir A and Weckx, Lily Y and Folegatti, Pedro M and Aley,
	Parvinder K and Angus, Brian and Baillie, Vicky L and
	Barnabas, Shaun L and Bhorat, Qasim E and others},
	journal	= {The Lancet},
	volume	= {397},
	number	= {10269},
	pages		= {99--111},
	year		= {2021},
	publisher	= {Elsevier}
}

@article{wang1998large,
	title={Large-sample theory for parametric multiple imputation procedures},
	author={Wang, Naisyin and Robins, James M},
	journal={Biometrika},
	volume={85},
	number={4},
	pages={935--948},
	year={1998},
	publisher={Oxford University Press}
}

@Article{	  white2009imputing,
	title		= {Imputing missing covariate values for the {C}ox model},
	author	= {White, Ian R and Royston, Patrick},
	journal	= {Statistics in Medicine},
	volume	= {28},
	number	= {15},
	pages		= {1982--1998},
	year		= {2009},
	publisher	= {Wiley Online Library}
}

@Article{	  white2011multiple,
	title		= {Multiple imputation using chained equations: issues and
	guidance for practice},
	author	= {White, Ian R and Royston, Patrick and Wood, Angela M},
	journal	= {Statistics in Medicine},
	volume	= {30},
	number	= {4},
	pages		= {377--399},
	year		= {2011},
	publisher	= {Wiley Online Library}
}

@Article{	  zhou2010note,
	title		= {{A note on Bayesian inference after multiple imputation}},
	author	= {Zhou, Xiang and Reiter, Jerome P},
	journal	= {The American Statistician},
	volume	= {64},
	number	= {2},
	pages		= {159--163},
	year		= {2010},
	publisher	= {Taylor \& Francis}
}

\end{document}


\maketitle

\tableofcontents

\newpage

\section{Theoretical results}\label{sec:theory}
\subsection{Large-sample equivalence of approximate Bayesian pooling and Rubin's rules}\label{subsec:ABpool_Rubin_equiv-sec:theory}
Consider a sequence of fixed observed datasets $D_{\text{obs},n}$, with complete-data sample size $n$. Conditional on each $D_{\text{obs},n}$, let the $l$th post-imputation estimates be $\hat{\theta}^{*(l)}_n$ and variance estimates be $U^{*(l)}_n$. Let $\bar{\theta}_{\infty,n} = \E[\hat{\theta}^{*(l)}_n \mid D_{\text{obs},n} ]$, $B_{\infty,n} = \Var\left(\hat{\theta}^{*(l)}_n \mid D_{\text{obs},n}\right)$ and $\bar{U}_{\infty,n} = \E[U^{*(l)}_n \mid D_{\text{obs},n}]$. Then a more formal version of Rubin's assumptions (3.3.2) and (3.3.3) \cite{rubin1987multiple} are as follows:
\begin{align}
	\left( \frac{\hat{\theta}^{*(l)}_n - \bar{\theta}_{\infty,n}}{\sqrt{B_{\infty,n}}} | D_{\text{obs},n}\right) & \overset{d}{\to} N(0,1) \label{eq:3.3.2}\\
	\left(\frac{U^{*(l)}_n - \bar{U}_{\infty,n}}{B_{\infty,n}} | D_{\text{obs},n}\right) & \overset{p}{\to} 0 \label{eq:3.3.3}
\end{align}
We now demonstrate that under these assumptions, the asymptotic distribution defined by approximate Bayesian pooling is equal to the asymptotic distribution of Rubin's rules under the same standardization, where the number of imputations $m = \infty$. Further, under certain regularity conditions, approximate Bayesian pooling gives asymptotically valid frequentist inference.\\
\begin{theorem}\label{theorem:asymptotic}
	Assume \eqref{eq:3.3.2} and \eqref{eq:3.3.3}, and that the number of complete-data degrees of freedom diverges with the sample size, $\lim_{n \to \infty} \nu_{\mathrm{com},n} = \infty$. Then in the limit as $n \to \infty$, the samples $\theta^*_n$ from approximate Bayesian pooling are asymptotically normal after standardization,
	\begin{equation*}
		\frac{\theta^*_n - \bar{\theta}_{\infty,n}}{\sqrt{B_{\infty,n} + \bar{U}_{\infty,n}}} \overset{d}{\longrightarrow} N(0,1) \, .
	\end{equation*}
\end{theorem}
\begin{proof}
	Consider a sequence of fixed observed datasets $D_{\text{obs},n}$, with complete data of sample size $n$, imputation models $p(D_{\text{mis},n} \mid D_{\text{obs},n})$ and a given maximum likelihood procedure.\\
	Let $\hat{\theta}^*_n$ and $U^*_n$ be generated by imputing the missing data $D_{\text{mis},n}^*~\sim~p(D_{\text{mis},n} \mid D_{\text{obs},n})$ and then calculating the estimate $\hat{\theta}^*_n$ and associated variance $U^*_n$ from the completed data $D^*_n = (D_{\text{mis},n}^*, D_{\text{obs},n})$. For observed data $D_{\text{obs},n}$ with sample size $n$, let $\theta^*_n$ be a sample from the approximate Bayesian pooling method given the observed data, with location-scale $t$-distribution $\theta^*_n \sim t_{\nu_{\mathrm{com},n}}(\hat{\theta}^*_n, U^*_n)$, where $t_\nu(\mu,\tau^2)$ denotes a $t$-distribution with location $\mu$, scale $\tau$ and $\nu$ degrees of freedom. It follows that we can write 
	\begin{equation*}
		\theta^*_n = \hat{\theta}^*_n + \psi_n \sqrt{U^*_n}
	\end{equation*}
	for $\psi_n \sim t_{\nu_{\mathrm{com},n}}(0,1)$ independent of $\hat{\theta}^*_n$ and of $U^*_n$.\\
	Now note that $\psi_n \overset{d}{\to} N(0,1)$ since $\lim_{n \to \infty} \nu_{\mathrm{com},n} = \infty$. Let $\lambda_n = \frac{B_{\infty,n}}{B_{\infty,n} + \bar{U}_{\infty,n}}$. Then we have,
	\begin{align*}
		\frac{\theta^*_n - \bar{\theta}_{\infty,n}}{\sqrt{B_{\infty,n} + \bar{U}_{\infty,n}}} & = \frac{\hat{\theta}^*_n + \psi_n \sqrt{U^*_n} - \bar{\theta}_{\infty,n}}{\sqrt{B_{\infty,n} + \bar{U}_{\infty,n}}}\\
		& = \frac{\hat{\theta}^*_n - \bar{\theta}_{\infty,n}}{\sqrt{B_{\infty,n} + \bar{U}_{\infty,n}}} + \psi_n \sqrt{\frac{ U^*_n}{B_{\infty,n} + \bar{U}_{\infty,n}}}\\
		& = \sqrt{\lambda_n} \left( \frac{\hat{\theta}^*_n - \bar{\theta}_{\infty,n}}{\sqrt{B_{\infty,n}}} \right) + \psi_n  \sqrt{\lambda_n\left( \frac{ U^*_n - \bar{U}_{\infty,n}}{B_{\infty,n}}\right) + \left(1 - \lambda_n\right)}
	\end{align*}
	Now let 
	\begin{equation*}
		X_n = \frac{\hat{\theta}^*_n - \bar{\theta}_{\infty,n}}{\sqrt{B_{\infty,n}}}, \qquad 
		\Delta_n = \frac{ U^*_n - \bar{U}_{\infty,n}}{B_{\infty,n}}
	\end{equation*}
	So 
	\begin{equation*}
		\frac{\theta^*_n - \bar{\theta}_{\infty,n}}{\sqrt{B_{\infty,n} + \bar{U}_{\infty,n}}} = \sqrt{\lambda_n} X_n + \psi_n \sqrt{\lambda_n \Delta_n + (1-\lambda_n)}
	\end{equation*}
	Then by \eqref{eq:3.3.2}, \eqref{eq:3.3.3}, and $\nu_{\mathrm{com},n} \to \infty$, we have $X_n \overset{d}{\to} N(0,1)$, $\Delta_n \overset{p}{\to} 0$, and $\psi_n \overset{d}{\to} N(0,1)$. Moreover, $\psi_n$ is independent of $X_n$ and $\Delta_n$.\\
	Since $0 \leq \lambda_n \leq 1$, and using $\left|\sqrt{x} - \sqrt{y}\right| \leq \sqrt{\left|x - y\right|}$ for $x,y \geq 0$, we have that
	\begin{equation*}
		\left|\sqrt{\lambda_n \Delta_n + 1-\lambda_n} - \sqrt{ 1 - \lambda_n}\right| \leq \sqrt{\left|\lambda_n\Delta_n\right|} \leq \sqrt{\left|\Delta_n\right|} = o_p(1)
	\end{equation*}
	Since $\psi_n \overset{d}{\to} N(0,1)$, we have $\psi_n = O_p(1)$, and it then follows that
	\begin{equation*}
		\psi_n \sqrt{1-\lambda_n + \lambda_n \Delta_n} = \psi_n \sqrt{ 1 - \lambda_n} + o_p(1) \, ,
	\end{equation*}
	using $O_p(1) o_p(1) = o_p(1)$. Hence,
	\begin{equation*}
		\frac{\theta^*_n - \bar{\theta}_{\infty,n}}{\sqrt{B_{\infty,n} + \bar{U}_{\infty,n}}} = \lambda_n^{1/2} X_n + \psi_n (1-\lambda_n)^{1/2} + o_p(1)
	\end{equation*}
	Since $X_n$ and $\psi_n$ are independent for each $n$, their joint distribution converges to $Z_1, Z_2 \overset{\mathrm{iid}}{\sim} N(0,1)$. Now consider any subsequence of $\{\lambda_n\}$. Since $\{\lambda_n\} \in [0,1]$ is bounded, this subsequence has a further subsequence converging to some $\lambda \in [0,1]$. Along this further subsequence, it follows from Slutsky's theorem that
	\begin{equation*}
		\lambda_n^{1/2} X_n + (1-\lambda_n)^{1/2} \psi_n \overset{d}{\longrightarrow} \lambda^{1/2} Z_1 + (1-\lambda)^{1/2} Z_2 \sim N(0,1)
	\end{equation*}
	where $Z_1, Z_2 \overset{\mathrm{iid}}{\sim} N(0,1)$, which follows from the joint convergence of $X_n, \psi_n$. Since this limiting random variable is distributed $N(0,1)$ for every possible $\lambda \in [0,1]$, it follows by the subsequence principle \citep[Theorem~2.6]{billingsley1999convergence} that,
	\begin{equation*}
		\frac{\theta^*_n - \bar{\theta}_{\infty,n}}{\sqrt{B_{\infty,n} + \bar{U}_{\infty,n}}} \overset{d}{\longrightarrow} N(0,1) \, .
	\end{equation*}
	
\end{proof}
Let $\nu_{\infty,n} = \nu_{\mathrm{com},n}\frac{\nu_{\mathrm{com},n} + 1}{\nu_{\mathrm{com},n} + 3}(1-\lambda_n)$ be the limiting degrees of freedom used in Rubin's $t$-approximation as the number of imputations $m \to \infty$.
\begin{corollary}
	Under the conditions of Theorem \ref{theorem:asymptotic}, if $\lim_{n \to \infty} \nu_{\infty,n} = \infty$, then the approximate Bayesian pooling distribution and the $m=\infty$ inferential distribution obtained from Rubin's rules converge to the same standard normal distribution under the standardization in Theorem \ref{theorem:asymptotic}.
\end{corollary}
In this sense, approximate Bayesian pooling and Rubin's rules give asymptotically equivalent inference in large samples under the above regularity conditions. The additional condition on $\nu_{\infty,n}$ holds automatically if $\lambda_n$ is bounded away from 1, but may not hold as $\lambda_n$ approaches 1.\\
We now consider the frequentist properties of approximate Bayesian pooling, where the observed datasets are now random. Let the observed datasets $D_{\text{obs},n}$ be drawn randomly from sampling law $P_0$ with true parameter $\theta_0$.
\begin{corollary}
	Assume the conditions of Theorem \ref{theorem:asymptotic} hold along $P_0$-almost every realised sequence of observed datasets. Suppose also that under $P_0$,
	\begin{align}
		\frac{\bar{\theta}_{\infty,n} - \theta_0}{\sqrt{B_{\infty,n} + \bar{U}_{\infty,n}}} \overset{d}{\longrightarrow} N(0,1) \, . \label{eq:Rubin_valid_assumption}
	\end{align}
	Then, for any $\alpha \in (0,1)$, the equal-tailed $100(1-\alpha)\%$ approximate Bayesian pooling interval with $m = \infty$, has asymptotically valid frequentist coverage.
\end{corollary}
\begin{proof}
	Let $\Phi(\cdot)$ be the cumulative distribution function of a standard normal random variable. Let $q_{n,p}$ be the $p$-quantile of the distribution of $S_n = \left(\theta^*_n - \bar{\theta}_{\infty,n}\right)/\sqrt{\bar{U}_{\infty,n} + B_{\infty,n}}$ given $D_{\text{obs},n}$. Then by Theorem \ref{theorem:asymptotic}, $S_n \mid D_{\text{obs},n} \rightarrow N(0,1)$ for $P_0$-almost all sequences of observed datasets. Hence for any $p \in (0,1)$, by the continuity and strict monotonicity of $\Phi(\cdot)$
	\begin{align}
		q_{n,p} \xrightarrow{P_0} \Phi^{-1}(p) \label{eq:quantile_converge_N}
	\end{align}
	Now let $Z_n = \left(\theta_0 - \bar{\theta}_{\infty,n}\right)/\sqrt{\bar{U}_{\infty,n} + B_{\infty,n}}$. The frequentist coverage of the equal-tailed $100(1-\alpha)\%$ ABpool interval is given by
	\begin{align*}
		P_0\left(q_{n,\alpha/2} \leq Z_n \leq q_{n, 1-\alpha/2} \right) = P_0\left(Z_n \leq q_{n, 1-\alpha/2} \right) - P_0\left(Z_n < q_{n, \alpha/2} \right)
	\end{align*}
	Now for $Z \sim N(0,1)$, it follows from Slutsky's theorem, \eqref{eq:Rubin_valid_assumption} and \eqref{eq:quantile_converge_N} and the continuity of $\Phi(\cdot)$ that $P_0\left(Z_n \leq q_{n,p}\right) \rightarrow P\left(Z \leq \Phi^{-1}(p)\right)$. Similarly for a strict inequality.\\
	Hence  
	\begin{align*}
		P_0\left(q_{n,\alpha/2} \leq Z_n \leq q_{n, 1-\alpha/2} \right) \rightarrow \Phi\left(\Phi^{-1}(1-\alpha/2)\right) - \Phi\left(\Phi^{-1}(\alpha/2)\right) = 1 - \alpha
	\end{align*}

\end{proof}
Given $\nu_{\infty,n} \to \infty$ as $n \to \infty$, assumption \eqref{eq:Rubin_valid_assumption} implies that Rubin's rules with $m = \infty$ gives asymptotically valid frequentist inference. Wang and Robins (1998) provide sufficient conditions for \eqref{eq:Rubin_valid_assumption} to hold \cite{wang1998large}.
\subsection{Finite-sample posterior moments under multiple imputation}\label{subsec:approximating-sec:theory}
\subsubsection{General posterior skewness and kurtosis}\label{subsubsec:general_moments-subsec:approximating-sec:theory}
Let $\theta^*$ be a random variable defined by the following inference procedure. First impute $D_\mathrm{mis}^* \sim p(D_\mathrm{mis} \mid D_\mathrm{obs})$ to generate completed data $D^* = (D_\mathrm{obs}, D_\mathrm{mis}^*)$. Then draw $\;$ $\theta^* \mid D^* \sim \pi^*(\theta \mid D^*)$, where $\pi^*$ denotes the completed-data posterior distribution used for inference. This may be equal to the true completed-data posterior, or an approximation to it.\\
Assume that 
\begin{equation}
	\E[\theta^* \mid D^*] = \hat{\theta}^*
\end{equation}
where $\hat{\theta}^*$ is an estimator calculated from the completed data, usually the MLE. Let $W^* =\Var(\theta^* \mid D^*)$ denote the completed-data posterior variance. Let $\bar{\theta}_\infty = E\big[\hat{\theta}^* \mid D_\mathrm{obs} \big]$, $B_\infty = \Var\big[\hat{\theta}^* \mid D_\mathrm{obs} \big]$, and $\bar{W}_\infty = E\big[W^* \mid D_\mathrm{obs}\big]$. Let $V_\infty := \Var\left( \theta^* \mid D_\mathrm{obs} \right)$, and let $\lambda = \frac{B_\infty}{B_\infty + \bar{W}_\infty}$ be the proportion of variance attributable to the missing data. Let $\gamma_1(X)$ denote the skewness of a random variable $X$, and $\gamma_2(X)$ the excess kurtosis.
\begin{theorem}[Posterior skewness of $\theta^*$ under a general multiple imputation posterior]\label{theorem:general_skewness}
	Assume that $\E[\theta^* \mid D^*] = \hat{\theta}^*$, $B_\infty > 0$, $W^* > 0$ almost surely, and that the third absolute moment of $\theta^*$ is finite.\\
	Then the skewness of $\theta^*$ given $D_\mathrm{obs}$ is given by
	\begin{align}
		\gamma_1(\theta^* \mid D_\mathrm{obs}) = {}& \gamma_1(\hat{\theta}^* \mid D_\mathrm{obs}) \, \lambda^{3/2} + 3 \, \frac{\Cov\left[W^*, \hat{\theta}^*   \mid D_\mathrm{obs} \right]}{\left(V_\infty\right)^{3/2}} \nonumber\\
		& + \E\left[ \gamma_1\left(\theta^* \mid D^*\right) \left(\frac{W^*}{\bar{W}_\infty}\right)^{3/2} \mid D_\mathrm{obs} \right] (1-\lambda)^{3/2} \label{eq:general_skewness}
	\end{align}
\end{theorem}
\begin{proof}
	For a random variable $X$ with mean $\mu$ and variance $\sigma^2$, the skewness of $X$ is defined by $\gamma_1(X) = \E\left[\left(\frac{X - \mu}{\sigma}\right)^3 \right]$.\\
	Now note that $\E[\theta^* \mid D_\mathrm{obs}] = \E\big[\E\{\theta^* \mid D^*\} \mid D_\mathrm{obs} \big] = \E\big[\hat{\theta}^* \mid D_\mathrm{obs} \big] = \bar{\theta}_\infty$.\\
	By the law of total variance, we have that
	\begin{align*}
		V_\infty = \Var\left(\theta^* \mid D_\mathrm{obs} \right) & = \E\left[\Var\left(\theta^* \mid D^* \right) \mid D_\mathrm{obs} \right] + \Var\left[ \E\left(\theta^* \mid D^* \right) \mid D_\mathrm{obs} \right]\\
		& = \E\left[ W^* \mid D_\mathrm{obs} \right] + \Var\left[ \hat{\theta}^* \mid D_\mathrm{obs} \right]\\
		& = \bar{W}_\infty + B_\infty
	\end{align*}
	Now consider the third central moment of $\theta^*$ given $D_\mathrm{obs}$.
	\begin{align}
		\E[(\theta^* - \bar{\theta}_\infty)^3 \mid D_\mathrm{obs}] = {}& \E\left[ \E\left\{(\theta^* - \bar{\theta}_\infty)^3  \mid D^*\right\} \mid D_\mathrm{obs}\right] \notag\\
		= {}& \E\left[ \E\left\{(\theta^* - \hat{\theta}^* + \hat{\theta}^* - \bar{\theta}_\infty)^3  \mid D^*\right\} \mid D_\mathrm{obs}\right] \notag\\
		= {}& \E\left[ \E\left\{(\theta^* - \hat{\theta}^*)^3  \mid D^*\right\} \mid D_\mathrm{obs} \right] \notag\\
		& + 3 \, \E\left[\E\left\{(\theta^* - \hat{\theta}^*)^2 \mid D^*\right\} (\hat{\theta}^* - \bar{\theta}_\infty)  \mid D_\mathrm{obs} \right]  \notag\\
		& + 3 \, \E\left[\E\left\{(\theta^* - \hat{\theta}^*) \mid D^*\right\} (\hat{\theta}^* - \bar{\theta}_\infty)^2  \mid D_\mathrm{obs} \right] \notag\\
		& + \E\left[ (\hat{\theta}^* - \bar{\theta}_\infty)^3 \mid D_\mathrm{obs} \right] \label{eq:third_moment_expansion}
	\end{align}
	We return to the first term later. The second term in the \eqref{eq:third_moment_expansion} simplifies to
	\begin{align*}
		3 \, \E\left[\E\left\{(\theta^* - \hat{\theta}^*)^2 \mid D^*\right\} (\hat{\theta}^* - \bar{\theta}_\infty)  \mid D_\mathrm{obs} \right] & = 3 \, \E\left[W^* (\hat{\theta}^* - \bar{\theta}_\infty)  \mid D_\mathrm{obs} \right]\\
		& = 3 \, \Cov\left[W^*, \hat{\theta}^*   \mid D_\mathrm{obs} \right]
	\end{align*}
	The third term in \eqref{eq:third_moment_expansion} is equal to 0, since $\E\left\{(\theta^* - \hat{\theta}^*) \mid D^*\right\} = 0$. We return to the final term later.\\
	Hence, dividing by $V_\infty^{3/2}$, it follows that
	\begin{align*}
		\gamma_1(\theta^* \mid D_\mathrm{obs}) = {}& \E\left[\left(\frac{\theta^* - \bar{\theta}_\infty}{\sqrt{V_\infty}}\right)^3 \mid D_\mathrm{obs}\right]\\
		= {}& \E\left[ \E\left\{\left(\frac{\theta^* - \hat{\theta}^*}{\sqrt{V_\infty}}\right)^3  \mid D^*\right\} \mid D_\mathrm{obs} \right] \\
		& + 3 \, \frac{\Cov\left[W^*, \hat{\theta}^*   \mid D_\mathrm{obs} \right]}{V_\infty^{3/2}}  \\
		& + \E\left[ \left(\frac{\hat{\theta}^* - \bar{\theta}_\infty}{\sqrt{V_\infty}}\right)^3 \mid D_\mathrm{obs} \right]
	\end{align*}
	The first term can be expressed as
	\begin{align*}
		\E\Bigg[ \E\Bigg\{ {}& \left(\frac{\theta^* - \hat{\theta}^*}{\sqrt{V_\infty}}\right)^3  \mid D^*\Bigg\} \mid D_\mathrm{obs} \Bigg] \\
		& = \E\left[ \E\left\{\left(\frac{\theta^* - \hat{\theta}^*}{\sqrt{W^*}}\right)^3 \left(\frac{W^*}{\bar{W}_\infty}\right)^{3/2} \left(\frac{\bar{W}_\infty}{V_\infty}\right)^{3/2}  \mid D^*\right\} \mid D_\mathrm{obs} \right]\\
		& = \E\left[ \E\left\{\left(\frac{\theta^* - \hat{\theta}^*}{\sqrt{W^*}}\right)^3 \mid D^*\right\} \left(\frac{W^*}{\bar{W}_\infty}\right)^{3/2} \mid D_\mathrm{obs} \right] \left(\frac{\bar{W}_\infty}{V_\infty}\right)^{3/2} \\
		& = \E\left[ \gamma_1\left(\theta^* \mid D^*\right) \left(\frac{W^*}{\bar{W}_\infty}\right)^{3/2} \mid D_\mathrm{obs} \right] (1-\lambda)^{3/2}
	\end{align*}
	The second term is already simplified. The third term can be expressed as
	\begin{align*}
		\E\left[ \left(\frac{\hat{\theta}^* - \bar{\theta}_\infty}{\sqrt{V_\infty}}\right)^3 \mid D_\mathrm{obs} \right] & = \E\left[ \left(\frac{\hat{\theta}^* - \bar{\theta}_\infty}{\sqrt{B_\infty}}\right)^3 \mid D_\mathrm{obs} \right] \left(\frac{B_\infty}{V_\infty}\right)^{3/2} = \gamma_1(\hat{\theta}^* \mid D_\mathrm{obs}) \, \lambda^{3/2} 
	\end{align*}
	Reordering the terms, the equation follows.
\end{proof}
To make explicit the dependence on the proportion of variance due to missingness $\lambda$ and the relative variability of the completed-data posterior variances, we present an alternative formulation of the result. Define $s_W = \sqrt{\Var(W^* \mid D_\mathrm{obs})}/B_\infty$. Then the skewness of $\theta^*$ given $D_\mathrm{obs}$ can be expressed as
\begin{align}
	\gamma_1(\theta^* \mid D_\mathrm{obs}) = {}& \left( \gamma_1(\hat{\theta}^* \mid D_\mathrm{obs}) + 3 \, s_W \, \Cor\left[W^*, \hat{\theta}^*   \mid D_\mathrm{obs} \right] \right) \, \lambda^{3/2} \nonumber\\
	& + \E\left[ \gamma_1\left(\theta^* \mid D^*\right) \left(\frac{W^*}{\bar{W}_\infty}\right)^{3/2} \mid D_\mathrm{obs} \right] (1-\lambda)^{3/2} \label{eq:general_skewness_v2}
\end{align}
This shows that the first two terms depend on $\lambda^{3/2}$. Consequently, when the skewness of the completed-data estimates $\gamma_1(\hat{\theta}^* \mid D_\mathrm{obs})$ is small, the standard deviation of the completed-data posterior variances is small relative to the variance of the completed-data estimates ($s_W$), and the completed-data posterior skewness $\gamma_1\left(\theta^* \mid D^*\right)$ is sufficiently small, the posterior skewness will be small.
\begin{theorem}[Posterior excess kurtosis of $\theta^*$ under a general multiple imputation posterior]\label{theorem:general_kurtosis}
	Assume that $\E[\theta^* \mid D^*] = \hat{\theta}^*$, $B_\infty > 0$, $W^* > 0$ almost surely, and that the fourth absolute moment of $\theta^*$ is finite.\\
	Then the excess kurtosis of $\theta^*$ given $D_\mathrm{obs}$ is given by
	\begin{align}
		\gamma_2\left(\theta^* \mid D_\mathrm{obs} \right) = {}& \gamma_2\left(\hat{\theta}^* \mid D_\mathrm{obs} \right) \lambda^2 + 3 \left[ \frac{ \Var\left[W^* \mid D_\mathrm{obs} \right] + 2 \, \Cov \left[ W^*, (\hat{\theta}^* - \bar{\theta}_\infty)^2 \mid D_\mathrm{obs} \right]}{V_\infty^2} \right] \nonumber\\
		& + 4 \, \E\left[ \gamma_1\left(\theta^* \mid D^*\right) \left(\frac{W^*}{\bar{W}_\infty}\right)^{3/2} \left(\frac{\hat{\theta}^* - \bar{\theta}_\infty}{\sqrt{V_\infty}} \right) \mid D_\mathrm{obs} \right] (1-\lambda)^{3/2} \nonumber\\
		& + \E\left[ \gamma_2\left(\theta^* \mid D^*\right) \left(\frac{W^*}{\bar{W}_\infty}\right)^2 \mid D_\mathrm{obs} \right] (1-\lambda)^2 \label{eq:general_kurtosis}
	\end{align}
\end{theorem}
\begin{proof}
	This proof follows very similarly to the proof of Theorem \ref{theorem:general_skewness}, so we omit some intermediate steps.\\
	For a random variable $X$ with mean $\mu$ and variance $\sigma^2$, the excess kurtosis of $X$ is defined by $\gamma_2(X) = \E\left[\left(\frac{X - \mu}{\sigma}\right)^4 \right] - 3$. Note that $\E[\theta^* \mid D_\mathrm{obs}] = \E\big[\hat{\theta}^* \mid D_\mathrm{obs} \big] = \bar{\theta}_\infty$.\\
	Let $\Delta = \hat{\theta}^* - \bar{\theta}_\infty$ and $\mu_r = \E[(\theta^* - \hat{\theta}^*)^r \mid D^*]$. Then the fourth central moment of $\theta^*$ given $D_\mathrm{obs}$ can be expressed as
	\begin{align*}
		\E\left[\left(\frac{\theta^* - \bar{\theta}_\infty}{\sqrt{V_\infty}}\right)^4 \mid D_\mathrm{obs}\right] = {}& \frac{1}{V_\infty^2}\Big[\E\left(\mu_4 \mid D_\mathrm{obs}\right) + 4 \, \E\left(\Delta \, \mu_3 \mid D_\mathrm{obs}\right) \\
		& + 6 \, \E\left(\Delta^2 \mu_2 \mid D_\mathrm{obs}\right) + 4 \, \E\left(\Delta^3 \mu_1 \mid D_\mathrm{obs}\right) + \E\left(\Delta^4 \mid D_\mathrm{obs}\right)\Big]
	\end{align*}
	Now after simplifying we see that
	\begin{align*}
		\mu_4  & = \left[\gamma_2(\theta^* \mid D^*) + 3 \right] W^{*2} \\
		\E\left[ \Delta \, \mu_3 \mid D_\mathrm{obs}\right] & = \E\left[ \Delta \, \gamma_1(\theta^* \mid D^*) W^{*3/2} \mid D_\mathrm{obs}\right] \\
		\E\left[\Delta^2 \mu_2 \mid D_\mathrm{obs}\right] & = \E\left[\Delta^2 W^* \mid D_\mathrm{obs}\right] = \Cov(\Delta^2,W^* \mid D_\mathrm{obs}) + B_\infty \bar{W}_\infty \\
		\E\left[\Delta^3 \mu_1 \mid D_\mathrm{obs}\right] & = 0\\
		\E\left[\Delta^4 \mid D_\mathrm{obs}\right] & = \left[\gamma_2\left(\hat{\theta}^* \mid D_\mathrm{obs} \right) + 3 \right] \, B_\infty^2
	\end{align*}
	Substituting these into the expansion, we see that the first term gives
	\begin{align*}
		\frac{1}{V_\infty^2}\E\left[\mu_4 \mid D_\mathrm{obs}\right] & = \E\left[ \left[\gamma_2(\theta^* \mid D^*) + 3 \right] \left(\frac{W^*}{\bar{W}_\infty}\right)^2 \mid D_\mathrm{obs}\right] \left(\frac{\bar{W}_\infty}{V_\infty}\right)^2\\
		& = \E\left[ \gamma_2\left(\theta^* \mid D^*\right) \left(\frac{W^*}{\bar{W}_\infty}\right)^2 \mid D_\mathrm{obs} \right] (1-\lambda)^2 + 3 \frac{\E\left[W^{*2} \mid D_\mathrm{obs} \right]}{V_\infty^2} \\
		& = \E\left[ \gamma_2\left(\theta^* \mid D^*\right) \left(\frac{W^*}{\bar{W}_\infty}\right)^2 \mid D_\mathrm{obs} \right] (1-\lambda)^2 + 3 \, \frac{\Var\left[W^* \mid D_\mathrm{obs} \right]}{V_\infty^2} + 3(1-\lambda)^2
	\end{align*}
	and a similar argument can be used for the second term.\\
	Note the additional cancellation that 
	\begin{align*}
		3 \lambda^2 + 3 (1-\lambda)^2 + 6 \frac{B_\infty \bar{W}_\infty}{V_\infty^2} - 3 = 3 \, \frac{B_\infty^2 + \bar{W}_\infty^2 + 2 B_\infty \bar{W}_\infty}{V_\infty^2} - 3 = 0 \, .
	\end{align*}
	Substituting these expressions into the fourth central moment and subtracting 3 gives the result.
\end{proof}
To make explicit the dependence on the proportion of variance due to missingness $\lambda$ and the relative variability of the completed-data posterior variances, we present an alternative formulation of the result. Define $s_W = \sqrt{\Var(W^* \mid D_\mathrm{obs})}/B_\infty$, and $\rho_2 = \Cor \left[ W^*, (\hat{\theta}^* - \bar{\theta}_\infty)^2 \mid D_\mathrm{obs} \right]$. Then the excess kurtosis of $\theta^*$ given $D_\mathrm{obs}$ can be expressed as
\begin{align}
	\gamma_2\left(\theta^* \mid D_\mathrm{obs} \right) = {}& \left( \gamma_2\left(\hat{\theta}^* \mid D_\mathrm{obs} \right) + 3 s_W^2 + 6 \, \rho_2 \sqrt{\gamma_2\left(\hat{\theta}^* \mid D_\mathrm{obs} \right) + 2} \, s_W \right) \lambda^2 \nonumber\\
	& + 4 \, \E\left[ \gamma_1\left(\theta^* \mid D^*\right) \left(\frac{W^*}{\bar{W}_\infty}\right)^{3/2} \left(\frac{\hat{\theta}^* - \bar{\theta}_\infty}{\sqrt{V_\infty}} \right) \mid D_\mathrm{obs} \right] (1-\lambda)^{3/2} \nonumber\\
	& + \E\left[ \gamma_2\left(\theta^* \mid D^*\right) \left(\frac{W^*}{\bar{W}_\infty}\right)^2 \mid D_\mathrm{obs} \right] (1-\lambda)^2 \label{eq:general_kurtosis_v2}
\end{align}
This follows by noting that
\begin{align*}
	\Var\left[(\hat{\theta}^*-\bar{\theta}_\infty)^2 \mid D_\mathrm{obs} \right] & = \E\left[(\hat{\theta}^*-\bar{\theta}_\infty)^4 \mid D_\mathrm{obs} \right] - \E\left[(\hat{\theta}^*-\bar{\theta}_\infty)^2 \mid D_\mathrm{obs} \right]^2\\
	& = B_\infty^2(\gamma_2(\hat{\theta}^* \mid D_\mathrm{obs}) + 3) - B_\infty^2\\
	& = B_\infty^2(\gamma_2(\hat{\theta}^* \mid D_\mathrm{obs}) + 2)
\end{align*}
and substituting this in when replacing covariance with correlation.\\
The alternative expression shows that the contributions from the completed-data estimates and posterior variances depend on $\lambda^2$. Consequently, when the excess kurtosis of the completed-data estimates is small, the standard deviation of the completed-data posterior variances is small relative to the variance of the completed-data estimates ($s_W$ small), and the completed-data posterior skewness and excess kurtosis are sufficiently small ($\gamma_1\left(\theta^* \mid D^*\right)$, $\gamma_2\left(\theta^* \mid D^*\right)$ small), the posterior excess kurtosis will be small.
\subsubsection{Posterior skewness and kurtosis under approximate Bayesian pooling}

\begin{corollary}[Skewness and excess kurtosis under approximate Bayesian pooling]\label{corollary:ABpool_skewness_kurtosis}
	~\\
	Let $\theta^*$ be a draw from the approximate Bayesian pooling posterior, obtained by imputing $D_\mathrm{mis}^* \sim p(D_\mathrm{mis} \mid D_\mathrm{obs})$, then drawing $\theta^* \mid D^* \sim t_{\nu_\mathrm{com}}(\hat{\theta}^*, U^*)$. \\
	Let $\nu := \nu_\mathrm{com}$, $\bar{U}_\infty = \E[U^* \mid D_\mathrm{obs}]$ and $\lambda_\nu = \frac{B_\infty}{B_\infty + \bar{U}_\infty (\nu/(\nu-2))}$.\\
	Assume that $\nu := \nu_\mathrm{com} > 4$, $B_\infty > 0$, $U^* > 0$ almost surely, and that the fourth absolute moment of $\theta^*$ is finite.
	Then the skewness of $\theta^*$ is given by
	\begin{equation}
		\gamma_1\left(\theta^* \mid D_\mathrm{obs} \right) = \gamma_1(\hat{\theta}^* \mid D_\mathrm{obs}) \lambda_\nu^{3/2} + 3  \frac{\left(\frac{\nu}{\nu-2}\right) \Cov\left(\hat{\theta}^*,U^* \mid D_\mathrm{obs}\right)}{\left(B_\infty + \bar{U}_\infty (\frac{\nu}{\nu-2})\right)^{3/2}}  \label{eq:ABpool_skewness}
	\end{equation}
	and the excess kurtosis is given by
	\begin{equation}
		\begin{split}
			\gamma_2\left(\theta^* \mid D_\mathrm{obs} \right) = {}& \gamma_2(\hat{\theta}^*  \mid D_\mathrm{obs})\lambda_\nu^2 \, + \, \frac{6}{\nu-4}(1-\lambda_\nu)^2 \\
			& \quad + 3 \Biggl( \frac{\frac{\nu^2}{(\nu-2)(\nu-4)}\Var(U^*  \mid D_\mathrm{obs})+ 2 \frac{\nu}{\nu-2}\Cov\left((\hat{\theta}^*-\bar{\theta}_\infty)^2,U^*  \mid D_\mathrm{obs}\right) }{\left(B_\infty + (\frac{\nu}{\nu-2})\bar{U}_\infty\right)^2} \Biggr) \label{eq:ABpool_kurtosis}
		\end{split}
	\end{equation}
\end{corollary}
\begin{proof}
	Substitute $W^* = U^*\frac{\nu}{\nu-2}$ into Equations \eqref{eq:general_skewness} and \eqref{eq:general_kurtosis}. Note that 
	\begin{equation*}
		V_\infty = B_\infty + \bar{U}_\infty \frac{\nu}{\nu-2}, \qquad \lambda = \lambda_\nu, \qquad \gamma_1(\theta^* \mid D^*) = 0, \qquad \gamma_2(\theta^* \mid D^*) = \frac{6}{\nu-4} \,.
	\end{equation*}
	The skewness result follows directly.\\
	For the kurtosis result, note that 
	\begin{align*}
		\E\Bigg[ \gamma_2\left(\theta^* \mid D^*\right) & \left(\frac{W^*}{\bar{W}_\infty}\right)^2 \mid D_\mathrm{obs} \Bigg] (1-\lambda)^2\\
		& = \E\left[ \frac{6}{\nu-4} \, \left(\frac{\nu}{\nu-2} \, U^{*}\right)^2 \mid D_\mathrm{obs} \right] / \, V_\infty^2\\
		& =  \frac{6}{\nu-4} \, \left( \left(\frac{\nu}{\nu-2}\right)^2 \Var\left(U^{*} \mid D_\mathrm{obs}\right) + \left(\frac{\nu}{\nu-2}\bar{U}_\infty \right)^2 \right)  / \, V_\infty^2\\
		& =  \frac{6}{\nu-4} \,  \left(\frac{\nu}{\nu-2}\right)^2 \frac{\Var\left(U^{*} \mid D_\mathrm{obs}\right)}{V_\infty^2} + \frac{6}{\nu-4} (1-\lambda_\nu)^2
	\end{align*}
	Combining with the $\Var\left(U^{*} \mid D_\mathrm{obs}\right)$ term from \eqref{eq:general_kurtosis}, we see
	\begin{align*}
		\frac{6}{\nu-4} \,  \left(\frac{\nu}{\nu-2}\right)^2 \frac{\Var\left(U^{*} \mid D_\mathrm{obs}\right)}{V_\infty^2} +  3 \frac{\left(\frac{\nu}{\nu-2}\right)^2 \Var\left(U^{*} \mid D_\mathrm{obs}\right)}{V_\infty^2} = 3 \, \frac{\frac{\nu^2}{(\nu-2)(\nu-4)} \, \Var\left(U^{*} \mid D_\mathrm{obs}\right)}{V_\infty^2}\\
	\end{align*}
	the excess kurtosis result then follows.
\end{proof}
The Gaussian case (ABpool\_norm) follows by taking $\nu \to \infty$.

\subsubsection{Comparison with Rubin's rules}\label{subsubsec:comparison-subsec:approximating-sec:theory}
Let $\theta_\mathrm{Rubin}$ be a draw from the posterior approximation defined by Rubin's rules, in the limit as $m \to \infty$. Let $\lambda_\infty = \frac{B_\infty}{B_\infty + \bar{U}_\infty}$, and $\nu_\infty = \nu \left(\frac{\nu + 1}{\nu + 3}\right) (1-\lambda_\infty)$ be the degrees of freedom of Rubin's approximation. Then for $\nu_\infty > 4$, $\theta_\mathrm{Rubin}$ has the following mean, variance, skewness and excess kurtosis:
\begin{align}
	\E\left(\theta_\mathrm{Rubin} \mid D_\mathrm{obs} \right) & = \bar{\theta}_\infty\\
	\Var\left(\theta_\mathrm{Rubin} \mid D_\mathrm{obs} \right) & = \left(B_\infty + \bar{U}_\infty \right) \left(\frac{\nu_\infty}{\nu_\infty -2}\right)\\
	\gamma_1\left(\theta_\mathrm{Rubin} \mid D_\mathrm{obs}\right) & = 0\\
	\gamma_2\left(\theta_\mathrm{Rubin} \mid D_\mathrm{obs}\right) & = \frac{6}{\nu_\infty - 4}
\end{align}

\begin{lemma}[Variance comparison with Rubin's rules for general completed-data posteriors]\label{lemma:var_conservative}~\\
	Let $\theta^*$ be a draw from the general completed-data posterior distribution defined in Theorem \ref{theorem:general_skewness}, with completed-data posterior mean $\E\left[\theta^* \mid D^*\right] = \hat{\theta}^*$ and variance $\Var\left(\theta^* \mid D^*\right) = W^*$. Let $\Var\left(\theta_\mathrm{Rubin} \mid D_\mathrm{obs}\right)$ be the variance of the posterior $t$-approximation given by Rubin's rules, where the number of imputations is infinite.\\
	Assume that $\nu : = \nu_{\mathrm{com}} \in (3,\infty]$, $\bar{U}_\infty > 0$, and $\nu_{\infty} = \nu\Big(\frac{\nu+1}{\nu+3}  \Big)\bar{U}_\infty/\left(B_\infty + \bar{U}_\infty\right) > 2$. For $\nu = \infty$, we set $\nu_\infty = \infty$. Assume further that
	\begin{align*}
		\bar{W}_\infty \leq \frac{\nu_\mathrm{com}}{\nu_\mathrm{com}-2} \, \bar{U}_\infty \, .
	\end{align*}
	We then have that
	\begin{equation}
		\Var\left(\theta_\mathrm{Rubin} \mid D_\mathrm{obs}\right) > \Var\left(\theta^* \mid D_\mathrm{obs}\right), \qquad \text{if } \nu_\mathrm{com} < \infty
	\end{equation}
	and for $\nu_\mathrm{com} = \infty$, $\Var\left(\theta_\mathrm{Rubin} \mid D_\mathrm{obs}\right) \geq \Var\left(\theta^* \mid D_\mathrm{obs}\right)$,
	with equality holding if and only if $\bar{W}_\infty = \bar{U}_\infty$.
\end{lemma}
\begin{proof}
	Note that $\nu_\infty = \nu\Big(\frac{\nu+1}{\nu+3}  \Big)\bar{U}_\infty/\left(B_\infty + \bar{U}_\infty\right) < \nu$.\\
	Let $T_\infty = B_\infty + \bar{U}_\infty$. Then
	\begin{align*}
		\Var\left(\theta_\mathrm{Rubin} \mid D_\mathrm{obs}\right) = T_\infty \frac{\nu_\infty}{\nu_\infty - 2} = T_\infty + \frac{2}{\nu_\infty - 2} T_\infty
	\end{align*}
	and
	\begin{align*}
		B_\infty + \bar{U}_\infty \frac{\nu}{\nu-2} = T_\infty + \frac{2}{\nu - 2} \bar{U}_\infty
	\end{align*}
	Hence for $\nu < \infty$
	\begin{align*}
		\Var\left(\theta_\mathrm{Rubin} \mid D_\mathrm{obs}\right) - \left( B_\infty + \bar{U}_\infty \frac{\nu}{\nu-2} \right) = 2 \, \left(T_\infty \frac{1}{\nu_\infty - 2} - \bar{U}_\infty \frac{1}{\nu - 2} \right) > 0 \,
	\end{align*}
	since $T_\infty \geq \bar{U}_\infty $ and $2 < \nu_\infty < \nu$.\\
	Now if $\frac{\nu}{\nu-2} \bar{U}_\infty \geq \bar{W}_\infty$, the main result follows.\\
	If $\nu = \infty$, then $\nu_\infty = \infty$ and $\Var\left(\theta_\mathrm{Rubin} \mid D_\mathrm{obs}\right) = B_\infty + \bar{U}_\infty$, hence\\ $\Var\left(\theta_\mathrm{Rubin} \mid D_\mathrm{obs}\right) \geq B_\infty + \bar{W}_\infty$ for $\bar{W}_\infty \leq \bar{U}_\infty$, with equality if and only if $\bar{W}_\infty = \bar{U}_\infty$.
\end{proof}
In particular, for finite $\nu_\mathrm{com}$, Rubin's $t$-approximation has a greater variance than approximate Bayesian pooling, and than any posterior satisfying $\bar{W}_\infty = \bar{U}_\infty$.\\
In the Gaussian case $\nu_\mathrm{com} = \infty$, Rubin's rules and approximate Bayesian pooling have equal variance, although their posterior distributions need not coincide.

\begin{lemma}[Bounds on posterior skewness and excess kurtosis under ABpool]\label{lemma:skewness_kurtosis_bound}~\\
	Assume that $\nu_\mathrm{com} := \nu > 4$, $B_\infty > 0$, and that the fourth absolute moment of $\theta^*$ is finite.\\
	Let $s_U = \sqrt{\Var(U^*  \mid D_\mathrm{obs})}/B_\infty$ denote the variability of the within-imputation variance estimates relative to the between-imputation variance.\\
	Then the posterior skewness and excess kurtosis of the approximate Bayesian pooling posterior are bounded by the following quantities:
	\begin{equation}
		\left\lvert\gamma_1\left(\theta^* \mid D_\mathrm{obs} \right)\right\rvert \leq \left[ \left\lvert\gamma_1(\hat{\theta}^* \mid D_\mathrm{obs})\right\rvert  + 3 \frac{\nu}{\nu-2} s_U \right]  \lambda_\nu^{3/2}   \label{eq:ABpool_skewness_bound}
	\end{equation}
	\begin{equation}
		\begin{split}
			\left\lvert\gamma_2\left(\theta^* \mid D_\mathrm{obs} \right) - \frac{6}{\nu-4}(1-\lambda_\nu)^2\right\rvert \leq {}&  \Bigg( \left\lvert\gamma_2(\hat{\theta}^*  \mid D_\mathrm{obs})\right\rvert + 3 \frac{\nu^2}{(\nu-2)(\nu-4)} \, s_U^2 \\
			{}& + 6 \frac{\nu}{\nu-2} \sqrt{\gamma_2(\hat{\theta}^* \mid D_\mathrm{obs}) + 2} \; s_U \Bigg) \lambda_\nu^2  \label{eq:ABpool_kurtosis_bound}
		\end{split}
	\end{equation}
\end{lemma}
\begin{proof}
		Recall the covariance inequality: for random variables $X$ and $Y$,
		\begin{equation*}
			|\Cov(X,Y)| \leq \sqrt{\Var(X)} \sqrt{\Var(Y)}
		\end{equation*}
		and that $\lambda_\nu = B_\infty/\left(B_\infty + (\frac{\nu}{\nu-2})\bar{U}_\infty\right)$.\\
		The skewness bound follows since
		\begin{align*}
			\left\lvert\gamma_1\left(\theta^* \mid D_\mathrm{obs} \right)\right\rvert & \leq \left\lvert\gamma_1(\hat{\theta}^* \mid D_\mathrm{obs})\right\rvert \lambda_\nu^{3/2} + 3  \frac{\left(\frac{\nu}{\nu-2}\right) \left\lvert\Cov\left(\hat{\theta}^*,U^* \mid D_\mathrm{obs}\right)\right\rvert}{\left(B_\infty + \bar{U}_\infty (\frac{\nu}{\nu-2})\right)^{3/2}} \\
			& \leq \left\lvert\gamma_1(\hat{\theta}^* \mid D_\mathrm{obs})\right\rvert \lambda_\nu^{3/2} + 3  \frac{\left(\frac{\nu}{\nu-2}\right) \sqrt{B_\infty} \sqrt{\Var(U^*  \mid D_\mathrm{obs})}}{\left(B_\infty + \bar{U}_\infty (\frac{\nu}{\nu-2})\right)^{3/2}} \\
			& = \left\lvert\gamma_1(\hat{\theta}^* \mid D_\mathrm{obs})\right\rvert \lambda_\nu^{3/2} + 3 \frac{\nu}{\nu-2} \frac{\sqrt{\Var(U^*  \mid D_\mathrm{obs})}}{B_\infty} \lambda_\nu^{3/2} \, , \\
		\end{align*}
		where the first inequality follows by the triangle inequality, the second by the covariance inequality, and the third by the definition of $\lambda_\nu$.\\
		Now for excess kurtosis,
		\begin{align*}
			\Bigg\lvert\gamma_2\left(\theta^* \mid D_\mathrm{obs} \right) {}& - \frac{6}{\nu-4}(1-\lambda_\nu)^2\Bigg\rvert \leq \left\lvert\gamma_2(\hat{\theta}^*  \mid D_\mathrm{obs})\right\rvert\lambda_\nu^2 \\
			& \quad + 3 \Biggl( \frac{\frac{\nu^2}{(\nu-2)(\nu-4)}\Var(U^* \mid D_\mathrm{obs}) + 2 \frac{\nu}{\nu-2}\left\lvert\Cov\left[(\hat{\theta}^*-\bar{\theta}_\infty)^2,U^*  \mid D_\mathrm{obs}\right]\right\rvert }{\left(B_\infty + (\frac{\nu}{\nu-2})\bar{U}_\infty\right)^2} \Biggr)
		\end{align*}
		by the triangle inequality. Now
		\begin{align*}
			\frac{\Var(U^*  \mid D_\mathrm{obs})}{\left(B_\infty + (\frac{\nu}{\nu-2})\bar{U}_\infty\right)^2} & = \frac{\Var(U^*  \mid D_\mathrm{obs})}{B_\infty^2} \lambda_\nu^2
		\end{align*}
		and
		\begin{align*}
			\frac{\left\lvert\Cov\left[(\hat{\theta}^*-\bar{\theta}_\infty)^2,U^*  \mid D_\mathrm{obs}\right]\right\rvert}{\left(B_\infty + (\frac{\nu}{\nu-2})\bar{U}_\infty\right)^2} \leq \frac{\sqrt{\Var\left[(\hat{\theta}^*-\bar{\theta}_\infty)^2 \mid D_\mathrm{obs} \right]}\sqrt{\Var(U^*  \mid D_\mathrm{obs})}}{\left(B_\infty + (\frac{\nu}{\nu-2})\bar{U}_\infty\right)^2} 
		\end{align*}
		by the covariance inequality. Now
		\begin{align*}
			\Var\left[(\hat{\theta}^*-\bar{\theta}_\infty)^2 \mid D_\mathrm{obs} \right] & = \E\left[(\hat{\theta}^*-\bar{\theta}_\infty)^4 \mid D_\mathrm{obs} \right] - \E\left[(\hat{\theta}^*-\bar{\theta}_\infty)^2 \mid D_\mathrm{obs} \right]^2\\
			& = B_\infty^2\left(\gamma_2(\hat{\theta}^* \mid D_\mathrm{obs}) + 3\right) - B_\infty^2\\
			& = B_\infty^2\left(\gamma_2(\hat{\theta}^* \mid D_\mathrm{obs}) + 2\right)
		\end{align*}
		substituting this in, we see that
		\begin{align*}
			\frac{\left\lvert\Cov\left[(\hat{\theta}^*-\bar{\theta}_\infty)^2,U^*  \mid D_\mathrm{obs}\right]\right\rvert}{\left(B_\infty + (\frac{\nu}{\nu-2})\bar{U}_\infty\right)^2} & \leq \frac{B_\infty \sqrt{\gamma_2(\hat{\theta}^* \mid D_\mathrm{obs}) + 2}\sqrt{\Var(U^*  \mid D_\mathrm{obs})}}{\left(B_\infty + (\frac{\nu}{\nu-2})\bar{U}_\infty\right)^2} \\
			& = \sqrt{\gamma_2(\hat{\theta}^* \mid D_\mathrm{obs}) + 2} \; \frac{\sqrt{\Var(U^*  \mid D_\mathrm{obs})}}{B_\infty} \lambda_\nu^2
		\end{align*}
		The kurtosis result follows by collecting terms and substituting in $s_U$.
\end{proof}
Assume $\hat{\theta}^*$ is approximately Gaussian for a given analysis, with $\gamma_1(\hat{\theta}^* \mid D_\mathrm{obs}) \approx 0$ and $\gamma_2(\hat{\theta}^* \mid D_\mathrm{obs}) \approx 0$, analogous to Rubin's assumption (3.3.2) (Eq.\ \ref{eq:3.3.2}). Further assume the variability of $U^*$ is small relative to $B_\infty$, that is $s_U = \frac{\sqrt{\Var(U^* \mid D_\mathrm{obs})}}{B_\infty} \approx 0$, analogous to Rubin's assumption (3.3.3) (Eq.\ \ref{eq:3.3.3}). When both assumptions hold for a given dataset, we see that the posterior skewness and excess kurtosis are approximately given by
\begin{equation}
	\gamma_1\left(\theta^* \mid D_\mathrm{obs} \right) \approx 0 \qquad \text{and} \qquad \gamma_2\left(\theta^* \mid D_\mathrm{obs} \right) \approx \frac{6}{\nu_\mathrm{com}-4}(1-\lambda_{\nu_\mathrm{com}})^2
\end{equation}
We show in Lemma \ref{lemma:kurt_conservative} that the excess kurtosis from Rubin's rules is strictly greater than $\frac{6}{\nu-4}(1-\lambda_\nu)^2$. Thus when the additional contributions to excess kurtosis in ABpool are negligible, Rubin's $t$-approximation has greater excess kurtosis than ABpool.\\
The same approach can also be applied to general completed-data posteriors satisfying $W^* = \nu U^*/(\nu-2)$, with additional contributions arising from completed-data posterior skewness and excess kurtosis.

\begin{lemma}[Comparison of excess kurtosis with Rubin's rules] \label{lemma:kurt_conservative}
	Assume that $\bar{U}_\infty > 0$ and $B_\infty > 0$.\\
	For any finite $\nu_{\mathrm{com}} := \nu >4$ and $\nu_\infty = \nu\frac{\nu+1}{\nu+3} \, \bar{U}_\infty/(B_\infty + \bar{U}_\infty)>4$, we have that
	\begin{equation}
		\gamma_2\left(\theta_\mathrm{Rubin} \mid D_\mathrm{obs}\right) = \frac{6}{\nu_\infty - 4} > \frac{6}{\nu-4}(1-\lambda_\nu)^2
	\end{equation}
	with both terms equal to 0 when $\nu = \infty$.
\end{lemma}
\begin{proof}
	Note that  $4 < \nu_\infty = \nu \frac{\nu+1}{\nu+3}(1-\lambda) < \nu$ and that $\lambda_\nu \in (0,1)$ since $\bar{U}_\infty > 0$ and $B_\infty > 0$. Hence,
	\begin{equation}
		\frac{6}{\nu-4}(1-\lambda_\nu)^2 < \frac{6}{\nu-4} < \frac{6}{\nu_\infty - 4}
	\end{equation}
	Further when $\nu = \infty$, then $\nu_\infty = \infty$, and both terms are equal to 0.
\end{proof}

\subsubsection{Posterior skewness in Poisson and logistic regression}\label{subsubsec:Poisson_logistic-subsec:approximating-sec:theory}
Two important examples where correlation between $\hat{\theta}^*$ and $U^*$ may occur are given by Poisson and logistic regression, estimated on the log and logit scale respectively. For the simplest case of intercept-only regression, the plug-in estimator for the within-imputation variance $U^*$ is a deterministic function of the estimate $\hat{\theta}^*$, given by $U^* = e^{-\hat{\theta}^*}/n$ for Poisson and $U^* = \big( e^{\hat{\theta}^*} + 2 + e^{-\hat{\theta}^*} \big)/n$ for logistic regression. This tends to lead to strong negative correlation between the MLE and the associated variance for intercept-only Poisson regression. For logistic regression, if the true proportion is far from $1/2$ (i.e.\ the log odds $\theta$ is far from 0), then the maximum likelihood estimate and associated variance will be highly correlated. Correlation may also be present in multi-parameter Poisson or logistic regression, depending on the design matrix and the true parameter values. When this correlation is non-negligible compared to $\lambda^{3/2} \sqrt{\Var(U^* \mid D_\mathrm{obs})}/B_\infty$, skewness may be introduced to the observed-data posterior.

\subsubsection{Cornish-Fisher approximation to estimate error in the uncertainty interval}\label{subsubsec:Cornish_Fisher-subsec:approximating-sec:theory}
We approximate the difference between quantiles given by Rubin's $t$-approximation and those of the general posterior, using a Cornish-Fisher expansion \cite{cornish1938moments, abramowitz1965handbook}, since uncertainty (confidence/credible) interval bounds are given by quantiles of the distribution. Kolassa and Kuffner (2020) establish the validity of the formal Edgeworth expansion for the posterior distribution of a scalar parameter $\theta$ under suitable regularity conditions \cite{kolassa2020validity}. The corresponding Cornish–Fisher expansion provides an approximation to posterior quantiles \cite{cornish1938moments, abramowitz1965handbook}. We use this expansion to illustrate how differences in posterior variance, skewness and excess kurtosis may contribute to discrepancies in uncertainty interval bounds. The approximation is intended for distributions which are approximately Gaussian, and may be inaccurate when posterior skewness or excess kurtosis is large. \\ 
Letting $z_\alpha = \Phi^{-1}(\alpha)$, the posterior $\alpha$-quantile of $\theta$, $Q_\theta(\alpha)$, can be approximated by
\begin{align}
	Q_\theta(\alpha) & \approx \mu + \sigma\left[z_\alpha + \frac{\gamma_1(\theta)}{6}(z_\alpha^2-1) + \frac{\gamma_2(\theta)}{24}(z_\alpha^3-3z_\alpha) - \frac{\gamma_1(\theta)^2}{36}(2z_\alpha^3-5z_\alpha) \right] \label{eq:CornishFisher}
\end{align}
for $\mu$ the posterior mean of $\theta$, $\sigma$ the posterior standard deviation, $\gamma_1(\theta)$ the posterior skewness, $\gamma_2(\theta)$ the posterior excess kurtosis.\\
Consider the general posterior distribution defined in Section \ref{subsubsec:general_moments-subsec:approximating-sec:theory}. Let $\sigma^2_{\theta^*} = \Var\left[\theta^* \mid D_\mathrm{obs}\right]$ and $\sigma^2_{R} = \Var\left[\theta_\mathrm{Rubin} \mid D_\mathrm{obs}\right]$, and assume $\nu_{\infty}>4$ and $\nu_\mathrm{com}> 4$. Applying the Cornish-Fisher expansion (Eq. \ref{eq:CornishFisher}) to the general posterior distribution (Section \ref{subsubsec:general_moments-subsec:approximating-sec:theory}), and to the $t$-approximation given by Rubin's rules with $m = \infty$ (Section \ref{subsubsec:comparison-subsec:approximating-sec:theory}), gives an approximation to the quantiles for each of these distributions in terms of $z_\alpha$. Subtracting them from each other gives the approximate difference in the quantiles,
\begin{align}
	Q_\mathrm{Rubin}(\alpha) - Q_{\theta^*}(\alpha) \approx & \, (\sigma_{R} - \sigma_{\theta^*})z_\alpha - \frac{1}{6} \gamma_1(\theta^*)\, \sigma_{\theta^*} \, (z_\alpha^2-1) \nonumber\\
	& + \frac{1}{24}\left(\sigma_{R} \left(\frac{6}{\nu_{\infty}-4} \right) - \sigma_{\theta^*}  \gamma_2(\theta^*)\right) (z_\alpha^3-3z_\alpha)
	\nonumber\\
	& + \frac{1}{36} \gamma_1(\theta^*)^2 \sigma_{\theta^*} \, (2z_\alpha^3-5z_\alpha) \label{eq:CornishFisher_t}
\end{align}
where all quantities are conditioned on the observed data $D_\mathrm{obs}$, and the moments of $\theta^*$ are derived in Theorems \ref{theorem:general_skewness} and \ref{theorem:general_kurtosis}. This will be a reasonable approximation when both the general posterior and the posterior due to Rubin's rules are sufficiently close to a Gaussian distribution. Any error in estimating quantiles will translate into an error in estimating the bounds of the uncertainty interval generated by Rubin's rules. The equation can also be used to estimate the difference in posterior quantiles between Rubin's rules and ABpool, by substituting in the ABpool posterior moments for $\theta^*$ from Corollary \ref{corollary:ABpool_skewness_kurtosis}.\\
Consider a 95\% uncertainty interval. Note that the first term due to variance shifts in opposite directions for $z_\alpha$ and $z_{1-\alpha} = -z_\alpha$, meaning when Rubin's rules overestimates the variance, the variance contribution will widen Rubin's uncertainty interval. Similarly, when the posterior variances are equal, overestimation of the excess kurtosis by Rubin's rules will contribute to widening the confidence interval, and vice-versa. For the linear term due to posterior skewness, the linear term shifts both quantiles $Q_\mathrm{Rubin}(\alpha)$ and $Q^{Rubin}_{\theta}(1-\alpha)$ in the same direction. If the true posterior is positively skewed, Rubin's 95\% uncertainty interval will be shifted towards smaller values of the parameter, and vice versa. Consequently, posterior skewness may have a greater impact on coverage for one-sided intervals from Rubin's rules than for two-sided intervals.\\
When $\nu_{\mathrm{com}} = \infty$, Rubin's approximation is Gaussian when $m = \infty$. If additionally $\bar{W}_\infty = \bar{U}_\infty$, then $\sigma_{\theta^*} = \sigma_R$ and $\nu_\infty = \infty$, simplifying the equation. Figure \ref{fig:Cornish_Fisher_error} shows the error in the quantile from Rubin\_norm when $\nu_\mathrm{com} = \infty$, and $\sigma_{\theta^*}$ is chosen such that the uncertainty interval from Rubin\_norm has a width of 1. The figure shows that posterior skewness may have a larger impact on the uncertainty interval bounds than posterior kurtosis of the same magnitude.
\begin{suppfigure}
	\centering
	\includegraphics[width=0.9\linewidth]{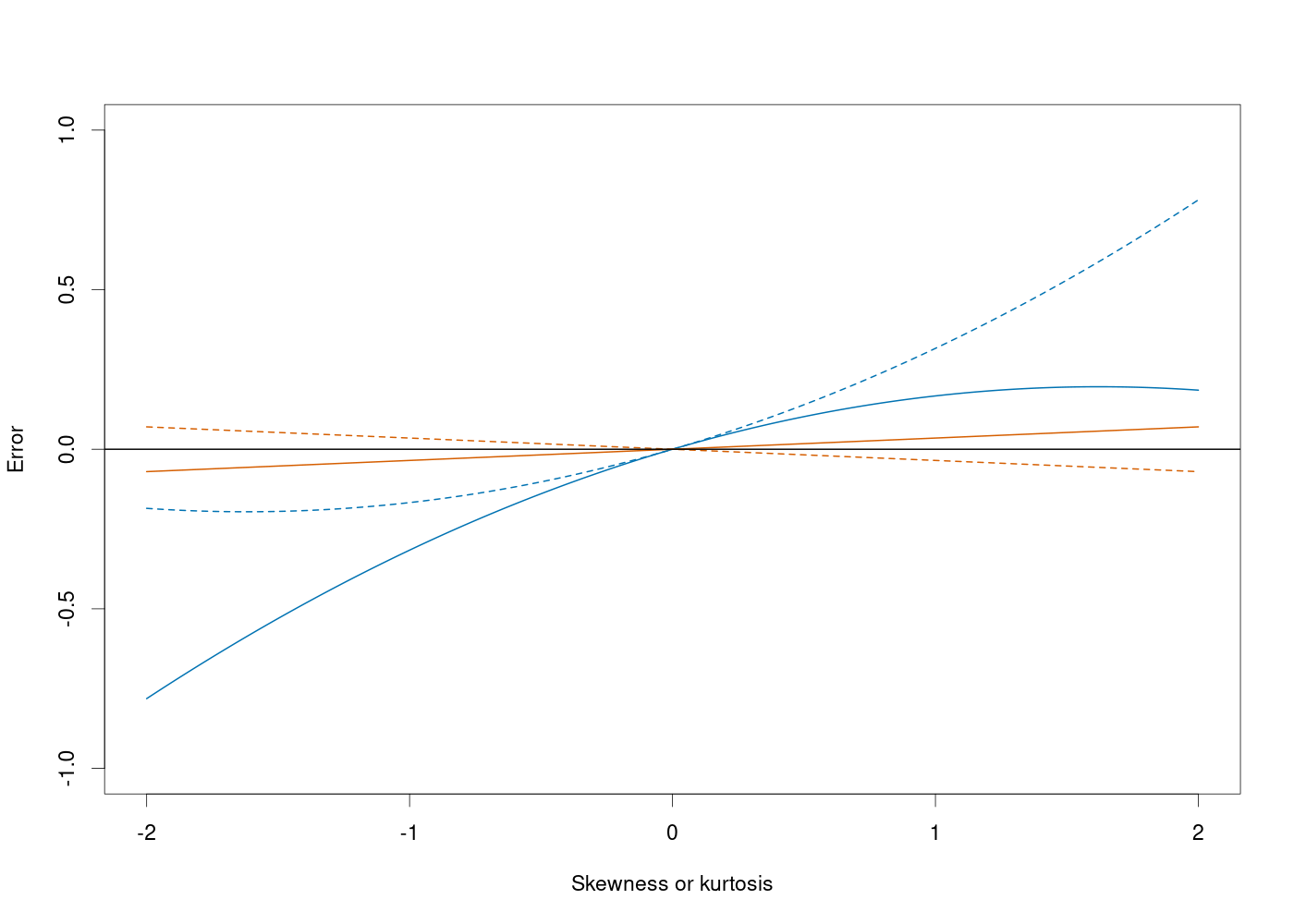}
	\captionof{suppfigure}{\textbf{Approximate error in uncertainty interval bounds due to posterior skewness or kurtosis\\} The approximate error in the uncertainty interval bounds estimated by Rubin's rules with infinite complete-data degrees of freedom and an infinite number of imputations, assuming infinite completed-data degrees of freedom (ABpool\_norm). The blue lines show the approximate error due to posterior skewness, when the excess kurtosis is set to zero. The orange lines show the approximate error due to posterior excess kurtosis, when the skewness is set to zero. The solid lines show the error in the 2.5\% quantile, and the dotted lines in the 97.5\% quantile, that is, the lower and upper bound of a 95\% uncertainty interval respectively. Approximate error is relative to the width of the uncertainty interval. The approximation of the error shown in this figure may be inaccurate when posterior skewness or excess kurtosis is large.}\label{fig:Cornish_Fisher_error}
\end{suppfigure}\noindent

\subsection{Justification of approximate Bayesian pooling for the Cox model}\label{subsec:Cox-sec:theory}
In order to apply approximate Bayesian pooling after MI to the Cox proportional hazards model \cite{cox1972regression}, we must first justify the use of the maximum partial likelihood estimator and associated variance to approximate an appropriate Bayesian posterior. Sinha, Chen and Ibrahim (2003) \cite{sinha2003bayesian} show that the posterior derived using the partial likelihood is an approximation to the posterior derived from the full likelihood, when using a diffuse gamma process prior on the cumulative hazard function. Then following our arguments in Section \ref{main-sec:approximate_bayesian_mi} (main text), approximate Bayesian pooling can be applied, to approximate Bayesian inference with a diffuse gamma process prior after MI.

\section{Simulations}\label{sec:simulations}
\subsection{Generating simulated data}
We generated simulated data to compare the performance of Rubin's rules, approximate Bayesian pooling and Bayesian inference after MI. We simulated data compatible with each of three widely-used statistical regression models, generating the outcome $Y$ given covariates $X$ and $Z$ as follows:\\
(i) Linear regression: $Y_i \sim N(\beta_0 + \beta_X X_i + \beta_Z Z_i, 1)$\newline
(ii) Logistic regression: $Y_i \sim \text{Bernoulli}(\textrm{logit}^{-1}(\eta_i))$, $\, \eta_i = \beta_0 + \beta_X X_i + \beta_Z Z_i$\newline
(iii) Cox regression: $ Y_i \sim \text{Exponential}(h_0 \exp(\beta_X X_i + \beta_Z Z_i))$ for $h_0 = 1$.\newline
For all settings we chose binary $Z_i$ to be 0 for the first half of entries ($i = 1, \dots, \mbox{$\lfloor(n+1)/2\rfloor$}$) and 1 for the remaining entries. We chose $\beta_Z = 0.2$ and $\beta_0 = 0$.\\
Within each model, we simulated the key covariate $X$ either from a Gaussian distribution ($X_i \sim N(0,1)$) or a lognormal distribution ($\log(X_i) \sim N(0,0.551^2)$) where the standard deviation $0.551$ was chosen such that $X$ has a skewness of 2. We set $X_i$ to be missing for $i = 1, \dots, n_{\text{mis}}$, so the data are missing completely at random (MCAR). The three choices of regression model and two choices of covariate distribution give six settings in total.
\subsubsection{Choice of $\beta_X$, $n$, $n_{\text{obs}}$ and $\nu_\mathrm{com}$}
For each setting, we simulated data from up to 25 different scenarios. We varied the number of fully observed data points $n_{\text{obs}} = n - n_{\text{mis}}$, choosing $n_{\text{obs}} = 10, 20, 50, 100, 200$. \\
For each value of $n_{\text{obs}}$, we chose 5 different values of the total number of observations, $n$. Namely $n = n_{\text{obs}} \times \left(11, 14, 20, 35, 100\right) / 10$, corresponding to a proportion of missing $X$ (prop\_mis) of $9\%, 29\%, 50\%, 71\%$ and $90\%$ respectively.\\
For each value of $n_{\text{obs}}$, we chose $\beta_X$ such that a complete-case analysis using the corresponding model will have roughly 80\% power to detect a non-zero effect (Table \ref{tab:sim_beta_X}). Note this means within each choice of $n_{\text{obs}}$, the total sample size $n$ is increasing with prop\_mis. Hence for a given $n_\text{obs}$, we expect the power to increase with prop\_mis for all methods except complete-case analysis, since more partially missing data is available. \\
We simulated 5000 datasets for each scenario, and compared the performance of the pooling methods in terms of power and coverage for $\beta_X$. We do not present results for Cox regression with $n_{\text{obs}}=10$ or logistic regression with $n_{\text{obs}}=10, 20$ due to the models not converging in a high proportion of these simulations, leaving just 20 and 15 scenarios respectively for each distribution of $X$ in these settings.
\subsubsection{Imputing the missing data}
We imputed the missing data from a Bayesian posterior chosen to mirror the data generating process. This approach would not generally be combined with multiple imputation in practice, as the parameter of interest may be derived from the posterior directly, meaning multiple imputation is not required. We used this approach to generate the imputations here, with the aim to ensure any poor performance of the pooling rules is not due to inappropriate imputations. We fitted the joint Bayesian imputation model in Stan \cite{Stan, RStan}, and sampled 10,000 imputations from the model.\\ 
We also generated 10,000 draws from the posterior for $\beta_X$ in order to compare the pooling methods with a joint Bayesian approach (Bayes), which is equivalent to Bayesian inference after MI with matching priors (Equation \eqref{main-eq:motivation_posterior}). We compared results from the Bayesian approach with Rubin's rules and ABpool under finite and infinite completed-data degrees of freedom, denoted by \_t and \_norm respectively. We consider the most appropriate choice of $\nu_{\mathrm{com}}$ to be $\nu_{\mathrm{com}}=n-p$ for linear regression and $\nu_{\mathrm{com}}=\infty$ for logistic and Cox regression, corresponding to the usual assumptions for complete-data inference. However, MI software such as the R package \texttt{mice} uses finite complete-data degrees of freedom by default for these models \cite{van2011mice}. For finite $\nu_{\mathrm{com}}$, we used the defaults $n - p$ for linear and logistic regression, and $n_\mathrm{event} - p$ for Cox regression, where $n_\mathrm{event}$ denotes the number of events observed in the simulated dataset. Results for both choices are presented here to investigate sensitivity to the choice of completed-data degrees of freedom. Finally, we compared with a complete-case analysis (CC), which is unbiased in these simple MCAR simulations, but in general may be biased. Additional information including priors and assumptions for the imputation model is given in Section \ref{subsec:details-sec:simulations}.

\subsection{Results} \label{subsec:results-sec:simulations}
The coverage and power of a 95\% two-sided uncertainty interval for the methods across the six settings are shown in Figures \ref{fig:Sims_coverage} and \ref{fig:Sims_power}. The coverage given by the lower- and upper-bound of the uncertainty interval are shown in Figures \ref{fig:Sims_coverage_lower} and \ref{fig:Sims_coverage_upper}. The discrepancy of the interval midpoints from the Bayesian credible interval is shown in Figure \ref{fig:Sims_midpoint}, and the uncertainty interval widths are compared in Figure \ref{fig:Sims_interval_width}. We have displayed the results in groups of 5 scenarios with the same value of $n_{\text{obs}}$ and $\beta_X$, separated by vertical lines. Within each group, we display the results with both $n = n_{\text{obs}} \times (1.1, 1.4, 2, 3.5, 10)$ and equivalently the proportion of missing $X$ (prop\_mis$ = 9\%, 29\%, 50\%, 71\%, 90\%$) increasing from left to right.\\
For a method with true coverage of 95\% in every scenario, the observed coverage is expected to exceed 94.38\% (which we define as nominal coverage) in approximately 97.5\% of scenarios (117 out of 120). Bayes, Rubin\_t, ABpool\_t, Rubin\_norm and ABpool\_norm show nominal coverage for 117, 120, 119, 109, and 111 of the 120 scenarios respectively. Rubin's rules and ABpool show appropriate coverage overall under the $t$-assumption. Under the Gaussian assumption, both methods show undercoverage in some linear regression scenarios, but nominal coverage for logistic and Cox regression. Some methods give overcoverage where the number of fully-observed samples $n_\text{obs}$ is small, especially Rubin\_t.\\
For a fixed value of prop\_mis, the differences between the pooling methods diminish as $n$ grows (e.g.\ comparing the first scenario in each group). This is as expected, due to the large-sample arguments in Section \ref{subsec:ABpool_Rubin_equiv-sec:theory}.\\
For each of the three regression models, we observe broadly similar results whether $X$ follows a symmetric Gaussian or a skewed lognormal distribution.\\
For linear regression (left column, Fig.\ \ref{fig:Sims_coverage} and \ref{fig:Sims_power}), frequentist inference would be based on a $t$-distribution rather than a Gaussian. Hence, a Gaussian completed-data approximation may be inappropriate for small $n$, and both Rubin\_norm and ABpool\_norm show undercoverage in these settings (small $n_\text{obs}$, small prop\_mis). Under the $t$-assumption, both methods give nominal coverage for a two-sided interval in almost all scenarios. When the proportion of missing data is high, the lower bound of the Rubin\_t uncertainty interval slightly undercovers, as does the upper bound for ABpool and Bayes (Fig.\ \ref{fig:Sims_coverage_lower} and \ref{fig:Sims_coverage_upper}). The undercoverage of a one-sided Rubin\_t interval correlates with Rubin's uncertainty interval bounds being shifted towards higher values than Bayes due to posterior skewness at high levels of missingness (Fig. \ref{fig:Sims_midpoint}). ABpool\_t and Bayes give higher power than Rubin\_t for small samples ($n_\text{obs} = 10$) and low missingness (prop\_mis $\leq 29\%$). Similarly when the proportion of missing values is large (prop\_mis $\geq 50\%$, and $n \geq 35$), Rubin\_t gives higher power than ABpool\_t and Bayes, with the results converging as $n_\text{obs}$ grows.\\
In the logistic regression simulations (middle column, Fig.\ \ref{fig:Sims_coverage} \& \ref{fig:Sims_power}), the complete-case analysis (CC) slightly undercovers for small sample sizes $n_\text{obs} \leq 100$. The other methods give nominal coverage for a two-sided interval in general. The upper bounds of the uncertainty intervals given by Rubin's rules undercover for a high proportion of missingness (Fig.\ \ref{fig:Sims_coverage_upper}). This correlates with Rubin's uncertainty interval bounds being shifted towards lower values than Bayes due to posterior skewness at high levels of missingness (Fig. \ref{fig:Sims_midpoint}). Bayes and CC give the highest power to detect an effect, followed by ABpool and Rubin's rules. For ABpool and Rubin's rules, the Gaussian assumption gives slightly higher power than the $t$ assumption. The difference in power between Bayes and ABpool is largest for small $n_\text{obs} \leq 100$ and low missingness. ABpool gives much higher power than Rubin's rules for high missingness (prop\_mis $\geq 50\%$), small $n_\text{obs} \leq 100$ and a skewed covariate (bottom panel).\\
For Cox regression (right column, Fig.\ \ref{fig:Sims_coverage} \& \ref{fig:Sims_power}), all MI pooling methods give appropriate coverage. For some scenarios with a small proportion of missing data, the lower bounds for both Rubin's rules and ABpool undercover (Fig.\ \ref{fig:Sims_coverage_lower}). This may indicate skewness in the complete-data posterior is present, which neither method accounts for. When $n_\text{obs} = 20$, the upper bound of the Bayesian credible interval undercovers (Fig.\ \ref{fig:Sims_coverage_upper}). ABpool\_norm and Rubin\_norm give higher power than ABpool\_t, and more so Rubin\_t, for small $n_\text{obs}$ with low to medium missingness ($n_\text{obs}=20$, prop\_mis $\leq 71\%$). For high missingness (prop\_mis $= 90\%$), Rubin's rules gives higher power than ABpool.\\
Where the results differ, Rubin\_t gives the widest uncertainty intervals, followed by ABpool\_t. Rubin\_norm and ABpool\_norm give narrower intervals, of a similar width to each other (Fig.\ \ref{fig:Sims_interval_width}). The mean absolute midpoint discrepancy from Bayes across all scenarios was smaller for ABpool (0.0258) than for Rubin's rules (0.0347), noting that results were the same for a $t$ or Gaussian completed-data approximation.\\
Finally, we consider the required number of imputations $m$ for each method. Table \ref{tab:sim_results_average} shows the average power and coverage across all simulation settings and scenarios for each method, with different values of $m$. These results suggests that in our simulation settings, roughly $m = 1000$ or more imputations were required to give appropriate coverage for ABpool and Bayes, and around $m = 100$ or more imputations were required to give full power for Rubin's rules. We present a second simulation study in Section \ref{subsec:m_J_sims-sec:simulations} to consider the Monte Carlo error in uncertainty interval endpoints given by the two methods, and the impact of calculating quantiles directly from the ABpool mixture rather than via sampling.

\begin{landscape}
	\begin{suppfigure}
		\centering
		\includegraphics[width=0.85\linewidth]{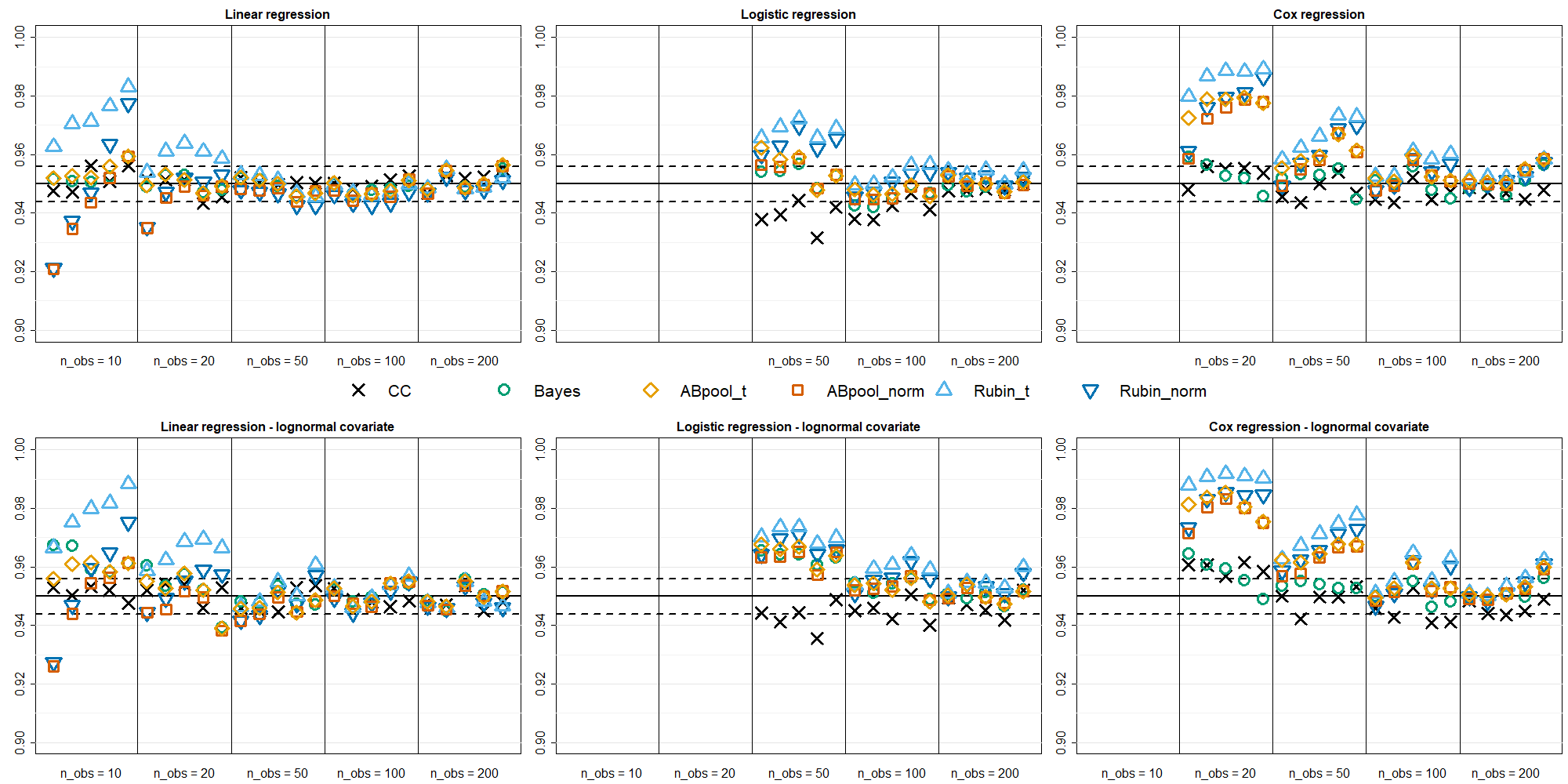}
		\captionof{suppfigure}{\textbf{Coverage for the pooling methods in each simulation scenario\\} Coverage for a 95\% uncertainty interval from the three models: linear, logistic and Cox regression, with a Gaussian covariate (top row) or lognormal covariate (bottom row). For any value of n\_obs, the 5 scenarios show a proportion of missing $X$ values (prop\_mis) of 9\%, 29\%, 50\%, 71\%, 90\% from left to right. CC = complete-case analysis, Bayes = Bayesian analysis, ABpool = Approximate Bayesian pooling, and \_t and \_norm denote assuming a $t$- and Gaussian-distributed complete-data posterior respectively. The black horizontal line shows the nominal coverage level of 0.95. A method with nominal coverage level of 95\% will lie between the dotted horizontal lines at 0.9438 and 0.956 for 95\% of the scenarios on average. }\label{fig:Sims_coverage}
	\end{suppfigure}\noindent
	
	\begin{suppfigure}
		\centering
		\includegraphics[width=0.85\linewidth]{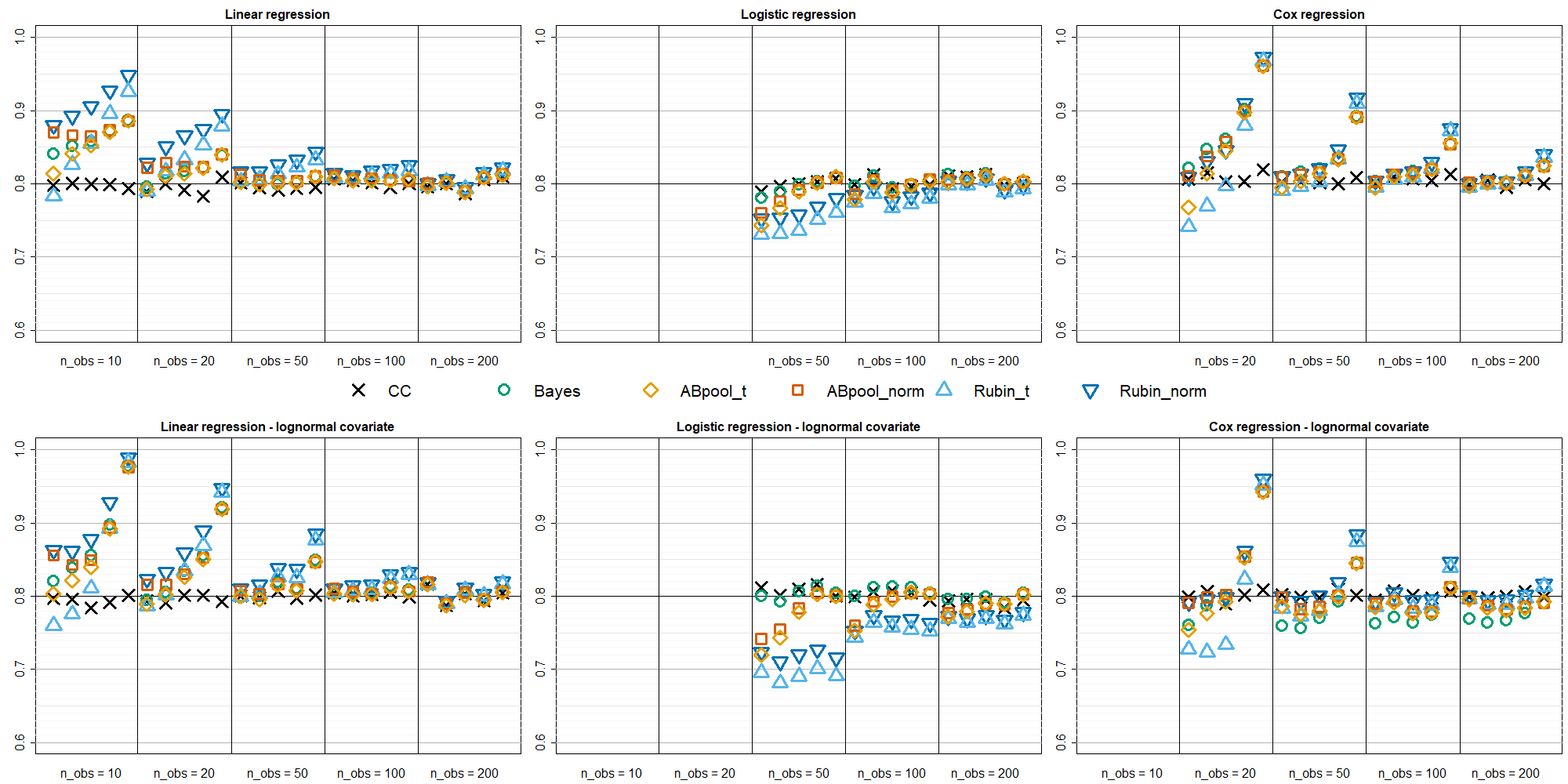}
		\captionof{suppfigure}{\textbf{Power for the pooling methods in each simulation scenario\\} Power for a 95\% uncertainty interval from the three models: linear, logistic and Cox regression, with a Gaussian covariate (top row) or lognormal covariate (bottom row). For any value of n\_obs, the 5 scenarios show a proportion of missing $X$ values (prop\_mis) of 9\%, 29\%, 50\%, 71\%, 90\% from left to right. CC = complete-case analysis, Bayes = Bayesian analysis, ABpool = Approximate Bayesian pooling, and \_t and \_norm denote assuming a $t$- and Gaussian-distributed complete-data posterior respectively. Regression coefficients were chosen so that a complete-case analysis will have power of roughly 0.8 -- denoted by the black horizontal line.}\label{fig:Sims_power}
	\end{suppfigure}\noindent
	
	\begin{suppfigure}
		\centering
		\includegraphics[width=0.85\linewidth]{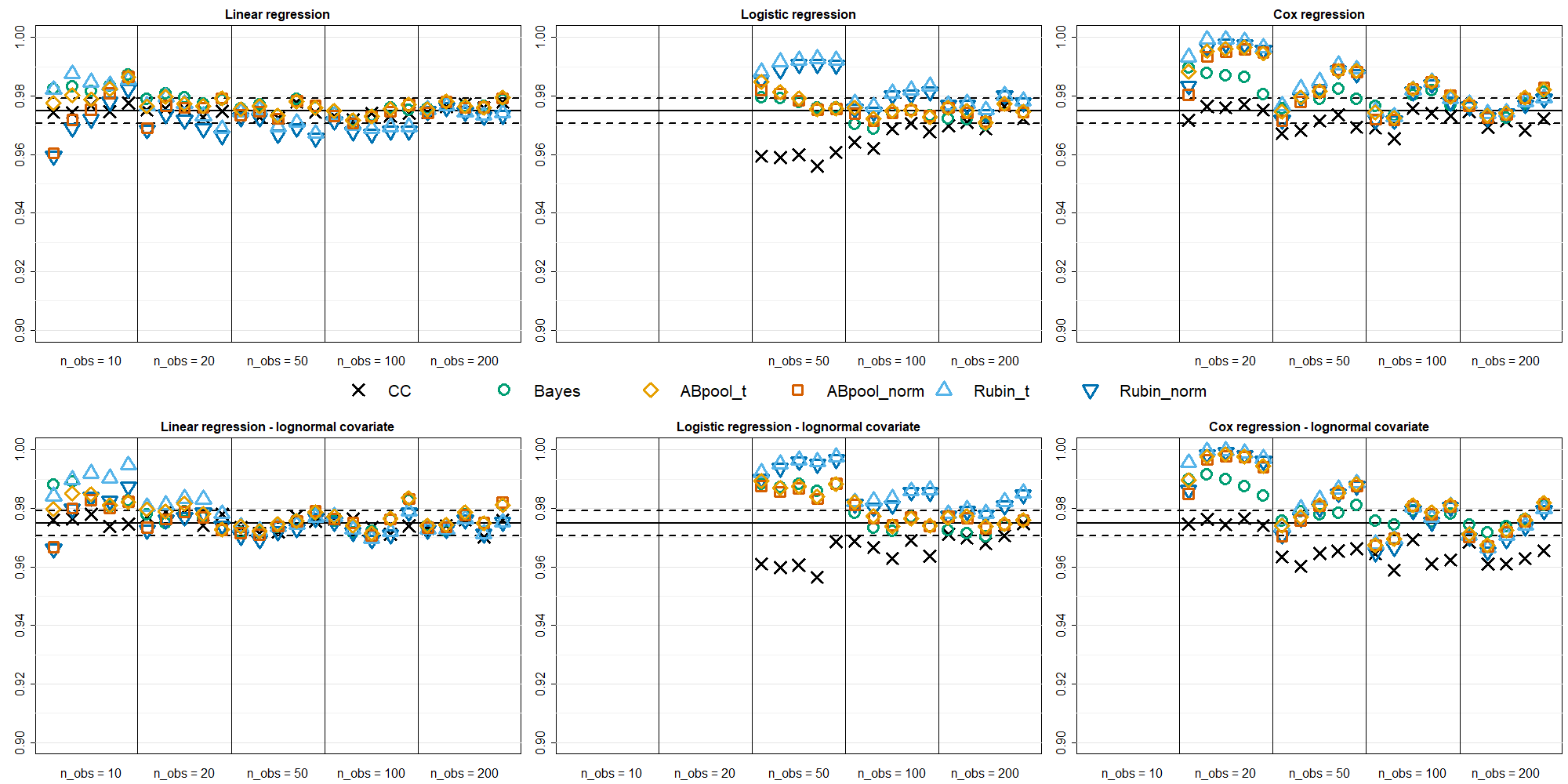}
		\captionof{suppfigure}{\textbf{Coverage of the lower bound of the 95\% uncertainty intervals\\} Coverage of the lower bound of the 95\% uncertainty interval from the three models: linear, logistic and Cox regression, with a Gaussian covariate (top row) or lognormal covariate (bottom row). For any value of n\_obs, the 5 scenarios show a proportion of missing $X$ values (prop\_mis) of 9\%, 29\%, 50\%, 71\%, 90\% from left to right. CC = complete-case analysis, Bayes = Bayesian analysis, ABpool = Approximate Bayesian pooling, and \_t and \_norm denote assuming a $t$- and Gaussian-distributed complete-data posterior respectively. The black horizontal line shows the nominal coverage level of 0.975. A method with nominal coverage level of 97.5\% for the one-sided interval will lie between the dotted horizontal lines at 0.9706 and 0.9792 for 95\% of the scenarios on average. }\label{fig:Sims_coverage_lower}
	\end{suppfigure}\noindent
	
	\begin{suppfigure}
		\centering
		\includegraphics[width=0.85\linewidth]{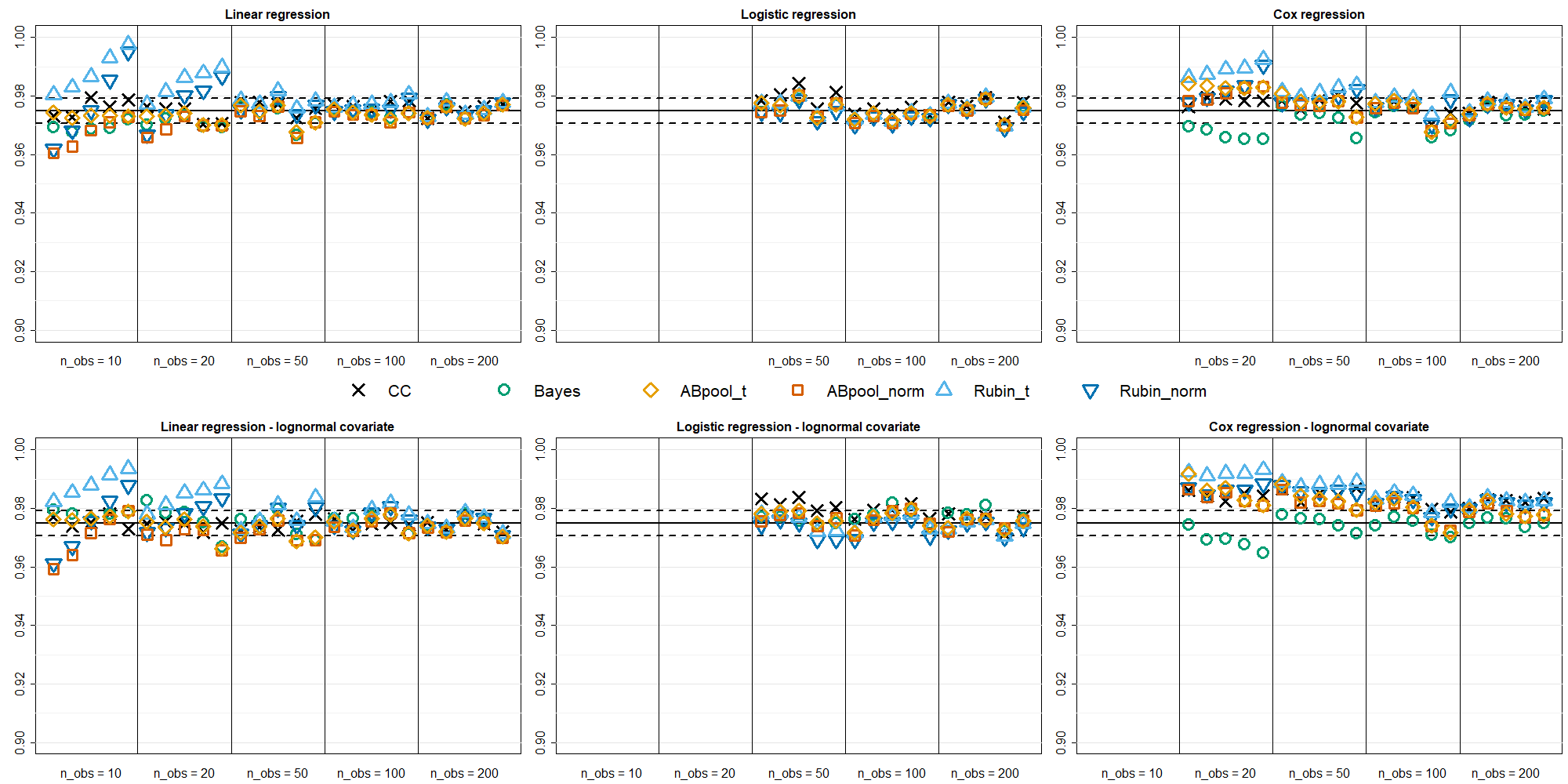}
		\captionof{suppfigure}{\textbf{Coverage of the upper bound of the 95\% uncertainty intervals\\} Coverage of the upper bound of the 95\% uncertainty interval from the three models: linear, logistic and Cox regression, with a Gaussian covariate (top row) or lognormal covariate (bottom row). For any value of n\_obs, the 5 scenarios show a proportion of missing $X$ values (prop\_mis) of 9\%, 29\%, 50\%, 71\%, 90\% from left to right. CC = complete-case analysis, Bayes = Bayesian analysis, ABpool = Approximate Bayesian pooling, and \_t and \_norm denote assuming a $t$- and Gaussian-distributed complete-data posterior respectively. The black horizontal line shows the nominal coverage level of 0.975. A method with nominal coverage level of 97.5\% for the one-sided interval will lie between the dotted horizontal lines at 0.9706 and 0.9792 for 95\% of the scenarios on average. }\label{fig:Sims_coverage_upper}
	\end{suppfigure}\noindent
	
	\begin{suppfigure}
		\centering
		\includegraphics[width=0.85\linewidth]{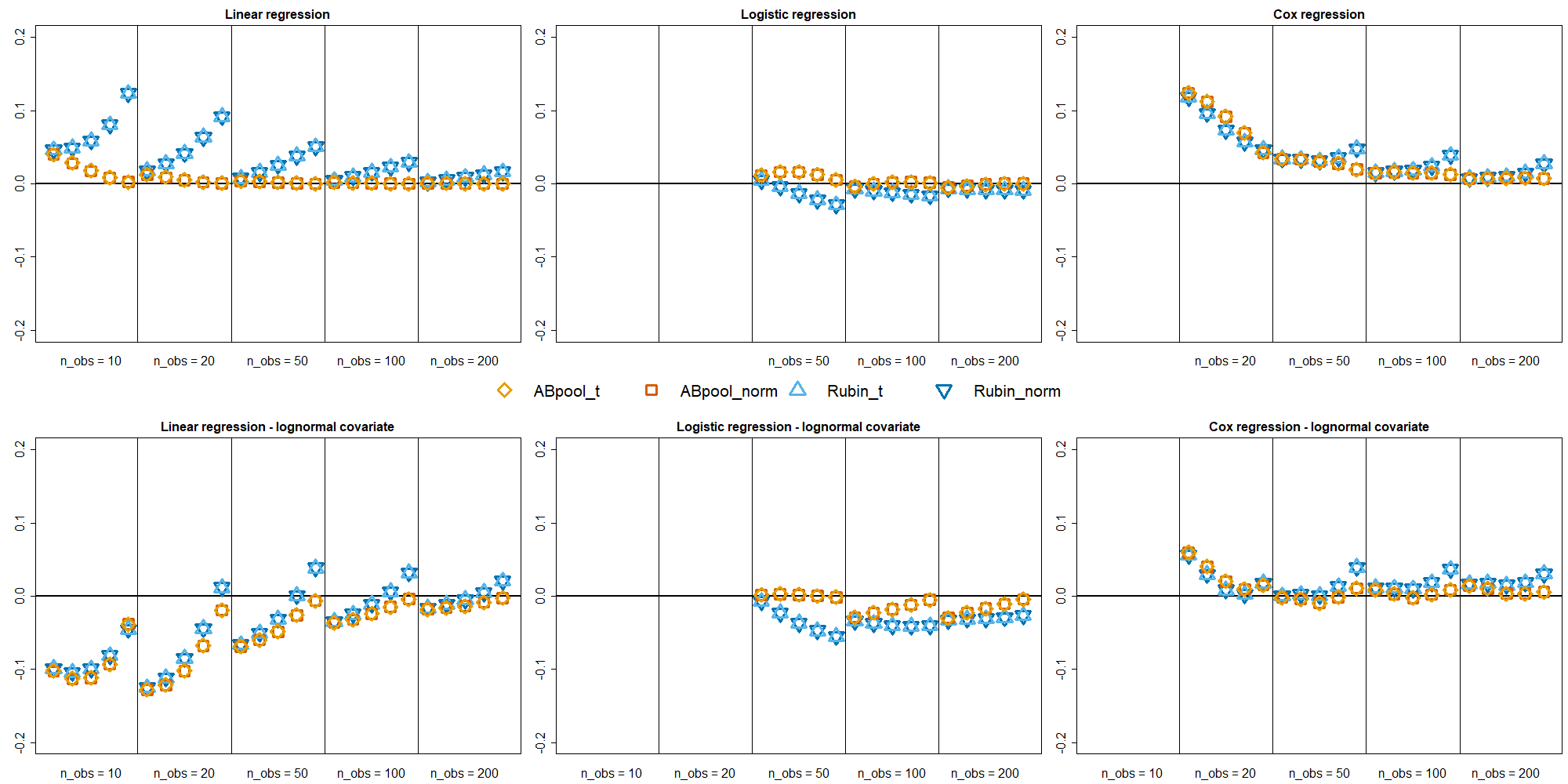}
		\captionof{suppfigure}{\textbf{Midpoint discrepancy for ABpool and Rubin's rules\\} 
			The discrepancy between a 95\% uncertainty interval midpoint given by ABpool or Rubin's rules and the 95\% credible interval midpoint given by Bayesian inference, divided by the width of the 95\% credible interval given by Bayesian inference. For any value of n\_obs, the 5 scenarios show a proportion of missing $X$ values (prop\_mis) of 9\%, 29\%, 50\%, 71\%, 90\% from left to right. ABpool = Approximate Bayesian pooling, and \_t and \_norm denote assuming a $t$- and Gaussian-distributed complete-data posterior respectively.}\label{fig:Sims_midpoint}
	\end{suppfigure}\noindent
	
	\begin{suppfigure}
		\centering
		\includegraphics[width=0.85\linewidth]{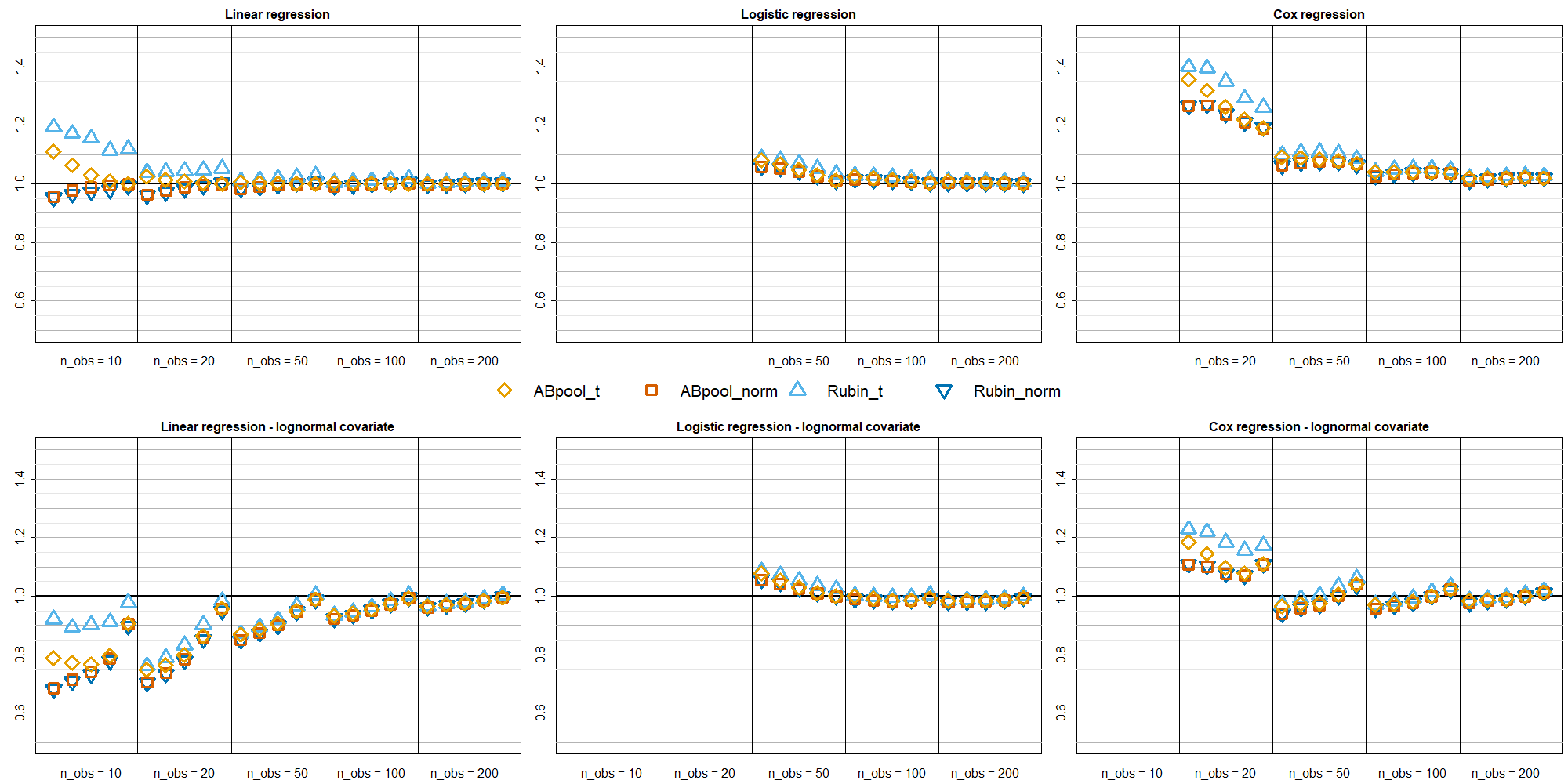}
		\captionof{suppfigure}{\textbf{Uncertainty interval width for ABpool and Rubin's rules\\} 
			The width of a 95\% uncertainty interval given by ABpool or Rubin's rules, divided by the width of the 95\% credible interval given by Bayesian inference. For any value of n\_obs, the 5 scenarios show a proportion of missing $X$ values (prop\_mis) of 9\%, 29\%, 50\%, 71\%, 90\% from left to right. ABpool = Approximate Bayesian pooling, and \_t and \_norm denote assuming a $t$- and Gaussian-distributed complete-data posterior respectively.}\label{fig:Sims_interval_width}
	\end{suppfigure}\noindent
\end{landscape}

\captionof{supptable}{\textbf{Choice of $\beta_X$ in each scenario}}
\centering
\begin{tabular}{|l|l|l|l|l|l|l|}
	\hline
	Setting & X distribution & $n_\text{obs} = 10,$ & 20 & 50 & 100 & 200 \\ \hline
	Linear regression & Gaussian & 1.285 & 0.734 & 0.420 & 0.288 & 0.201 \\
	~ & Lognormal & 1.506 & 0.815 & 0.442 & 0.296 & 0.204 \\ \hline
	Logistic regression & Gaussian & ~ & ~ & 0.870 & 0.590 & 0.410 \\
	~ & Lognormal & ~ & ~ & 0.980 & 0.636 & 0.425 \\ \hline
	Cox regression & Gaussian & ~ & 0.865 & 0.475 & 0.325 & 0.225 \\
	~ & Lognormal & ~ & 0.894 & 0.471 & 0.315 & 0.217 \\ \hline
\end{tabular}
\\\vspace{0.2cm}\flushleft
The values 10, 20, 50, 100, 200 in the top row give the value of $n_\text{obs}$, the number of completely-observed samples. The values in the table below give the value of $\beta_X$ used to generate the simulated data for each setting and data-generating distribution of $X$, and each choice of $n_\text{obs}$. \label{tab:sim_beta_X}

\subsection{Details on the simulation study}\label{subsec:details-sec:simulations}
For the settings with Gaussian $X$, we simulated $X \sim N(0,1)$, and assumed this was known when fitting the Bayesian imputation model. This is equivalent to assuming $X$ came from a Gaussian distribution, and was standardized before analysis by subtracting the true mean and dividing by the true standard deviation.\\
For the settings with lognormal $X$, we simulated $\log(X) \sim N(0,0.551^2)$, where the standard deviation 0.551 was chosen such that $X$ has a skewness of 2. Now for $Z \sim N(0,1)$, and $X = \exp(Z\sigma+\mu)$ lognormal($\mu,\sigma^2$), consider the standardized variable $\tilde{X} = (X - \E[X])/\text{sd}(X)$. Then by properties of the lognormal distribution we see that
\begin{align*}
	\tilde{X} & = \frac{\exp(Z\sigma+\mu) - \exp(\mu + \sigma^2/2)}{\sqrt{\left(\exp\left(\sigma^2\right)-1\right)\exp(2\mu+\sigma^2)}}\\
	& = \frac{\exp(Z\sigma) - \exp(\sigma^2/2)}{\sqrt{\left(\exp(\sigma^2)-1\right)\exp(\sigma^2)}}\\
	& = \frac{\exp(Z\sigma-\sigma^2/2) - 1}{\sqrt{\exp(\sigma^2)-1}}
\end{align*}
Hence after standardising, $\mu$ cancels out and does not affect the distribution of $\tilde{X}$. We assumed the standardized covariate $\tilde{X}$ was available, namely $X$ after subtracting the true mean of $X$ and dividing by the true standard deviation. Hence we included the scale parameter $\sigma$ of the lognormal random variable as a parameter in the Bayesian imputation model, but not the location $\mu$. In practice, it is only likely to be possible to standardize an observed covariate by subtracting the sample mean and dividing by the sample standard deviation, rather than the true mean and sd. We assumed the true values to be known with the aim to ensure any poor performance of the pooling rules is not due to inappropriate imputations, and improve mixing in the imputation model. Our study aims to test the performance of pooling methods after MI, rather than the imputation models themselves, so imputing from an ideal model seems reasonable.\\
For the Cox scenario, the imputation model assumed an exponential proportional hazards model (i.e.\ that the baseline hazard was constant). The imputation model imposes the additional restriction that the baseline hazard is constant, which the analysis model does not, although the two models are compatible with each other.\\
We set weakly-informative priors on the model parameters (including the error variance in linear regression, and log baseline hazard in the exponential model), given in Appendix \ref{subsec:sim_priors-sec:sims_appendix}. These were intended to restrict the prior distribution to reasonable parameter values and improve stability. We then ran a model in Stan \cite{Stan, RStan}, to sample from the observed-data posterior for each model. From this, we drew imputations for the missing $X_i$ values from the first 10,000 iterations after warm up. We also generated 10,000 draws from the posterior for $\beta_X$ in order to compare the pooling methods with a Bayesian approach (Bayes). We used 1000 imputations for Rubin's rules, thinning the Stan draws to ensure imputations are approximately independent.

\subsubsection{Priors used in simulation study} \label{subsec:sim_priors-sec:sims_appendix}
For all scenarios, we first centred $Z$ by subtracting 0.5, and then set priors on $\beta_X$ the effect of $X$, $\beta_Z$ the effect of $(Z-0.5)$ and any other parameters. Where an intercept is present, this gives the value of the linear predictor at $Z = 0.5$, $X=0$. We used the same priors for all choices of $n_\text{obs}$ and prop\_mis within each setting.\\
Note for linear regression, we use a wider prior for $\beta_X$ than Cox regression, because the largest true value of $\beta_X$ used to generate the data was larger, to avoid a prior-data conflict. For logistic regression, we used Student-$t$ priors with 5 degrees of freedom, compatible with the recommendations by the authors of the stan package \cite{stan_priors,ghosh2018on}. For the lognormal $X$ scenarios, $\sigma_X$ denotes the scale parameter in the lognormal distribution. The true parameter used to generate the data was 0.551, so that the skew of the lognormal distribution is 2.\\
Let $N^+(0,1)$ be $N(0,1)$ truncated to $(0,\infty)$.
\subsubsection*{Linear regression, Gaussian $X$}
$\beta_0 \sim N(0,1), \qquad \beta_X \sim N(0,2), \qquad \beta_Z \sim N(0,1), \qquad \sigma \sim N^+(0,1)$
\subsubsection*{Linear regression, lognormal $X$}
$\beta_0 \sim N(0,1), \qquad \beta_X \sim N(0,2), \qquad \beta_Z \sim N(0,1), \qquad \sigma \sim N^+(0,1),$\\
$\log \sigma_X \sim N(\log(0.5),1)$ 
\subsubsection*{Logistic regression, Gaussian $X$}
$\beta_0 \sim t_5(0,1), \qquad \beta_X \sim t_5(0,1), \qquad \beta_Z \sim t_5(0,1)$
\subsubsection*{Logistic regression, lognormal $X$}
$\beta_0 \sim t_5(0,1), \qquad \beta_X \sim t_5(0,1), \qquad \beta_Z \sim t_5(0,1), \qquad \log \sigma_X \sim N(\log(0.5),1)$
\subsubsection*{Cox/exponential regression, Gaussian $X$}
$\log h_0 \sim N(0,1), \qquad \beta_X \sim N(0,1), \qquad \beta_Z \sim N(0,1)$
\subsubsection*{Cox/exponential regression, lognormal $X$}
$\log h_0 \sim N(0,1), \qquad \beta_X \sim N(0,1), \qquad \beta_Z \sim N(0,1), \qquad \log \sigma_X \sim N(\log(0.5),1)$
\pagebreak

\captionof{supptable}{\textbf{Average power and coverage across all simulation scenarios by $m$}}
\vspace{0.2cm}
\centering
\begin{tabular}{|l|l|c|c|}
	\hline
	Method & m & Power & Coverage \\ \hline
	CC &  & 0.801 & 0.948 \\ \hline
	Bayes & 100 & 0.829 & 0.935 \\
	Bayes & 1000 & 0.816 & 0.950 \\
	Bayes & 10000 & 0.815 & 0.952 \\ \hline
	Rubin\_t & 5 & 0.695 & 0.955 \\
	Rubin\_t & 20 & 0.780 & 0.960 \\
	Rubin\_t & 100 & 0.799 & 0.961 \\
	Rubin\_t & 1000 & 0.803 & 0.961 \\ \hline
	Rubin\_norm & 1000 & 0.821 & 0.955 \\ \hline
	ABpool\_norm & 100 & 0.830 & 0.936 \\
	ABpool\_norm & 1000 & 0.817 & 0.951 \\
	ABpool\_norm & 10000 & 0.816 & 0.953 \\ \hline
	ABpool\_t & 100 & 0.824 & 0.939 \\
	ABpool\_t & 1000 & 0.811 & 0.954 \\
	ABpool\_t & 10000 & 0.810 & 0.955 \\ \hline
\end{tabular}
\\\vspace{0.2cm}\flushleft
CC = complete-case analysis, Bayes = Bayesian analysis, ABpool = Approximate Bayesian pooling, and \_t and \_norm denote assuming a $t$- and Gaussian-distributed complete-data posterior respectively. Power and coverage are averaged across all scenarios and regression models for each method -- 25 linear regression scenarios with a Gaussian covariate and 25 with a lognormal covariate, 15 logistic regression scenarios, and 20 Cox regression scenarios. \label{tab:sim_results_average}

\subsection{Comparing number of imputations $m$ and number of draws per imputation $J$ required}\label{subsec:m_J_sims-sec:simulations}
We ran a small simulation study to compare the number of imputations $m$ and number of posterior draws per imputation $J$ required. We used five fixed datasets. The first dataset is the HPV example, with a high proportion of variance due to missingness $\lambda$. The remaining four datasets were each generated once under scenarios considered in the main simulation study, with a partially missing Gaussian covariate $X$. The second and third were simulated once from the logistic regression scenario with $n_\mathrm{obs} = 50$, where the proportion of missing $X$ values was set to 1/2 (50.0\%) and 1/11 (9.1\%) respectively. The fourth and fifth were simulated once from the linear regression scenario with $n_\mathrm{obs} = 10$, with proportion of missing values 1/2 (50.0\%) and 1/11 (9.1\%) respectively.\\
For each dataset, we generated $M = 200,000$ imputations. We then estimated the ABpool $95\%$ uncertainty interval using $M = 200,000$ by calculating the quantiles of the finite mixture of completed-data $t$-distributions exactly \cite{steele2010inference, rashid2015using}. We treat this as the large $M$ reference interval for ABpool, comparing the ability of intervals calculated with smaller values of $m$ to replicate this interval. Let the width of this interval be $W = q^{(M)}_{0.975} - q^{(M)}_{0.025}$.\\
Then, for different values of $m < M$, we randomly resample $m$ imputations without replacement from the $M = 200,000$ imputations generated earlier, doing this $R = 1000$ times. For $r = 1, \dots, R$ and different values of $J$, we estimate the quantile $\hat{q}^{(m,J)}_{r,p}$ by generating $J$ ABpool draws for each of the $m$ sampled imputations, pooling, and finding the quantile. We calculate the relative error in the endpoint estimation, given by
\begin{equation}
	e^{(m,J)}_{r,p} = \frac{\hat{q}^{(m,J)}_{r,p} - q_p^{(M)}}{W} \label{eq:m_J_error}
\end{equation}
for $p = 0.025, 0.975$.\\
We also consider the method which pools the $m$ components of the ABpool completed-data mixture directly \cite{steele2010inference, rashid2015using}. Namely, for a given set of $m$ imputations, the finite-mixture CDF is
\begin{equation}
	\hat{F}_m(x) = \frac{1}{m} \sum_{l=1}^m T_{\nu_\mathrm{com}}\left(\frac{x - \hat{\theta}^{*(l)}}{\sqrt{U^{*(l)}}}\right)
\end{equation}
Its $p$-quantile is then obtained by numerically solving $\hat{F}_m(q) = p$. We refer to this method as $J = \infty$.
Finally, we compare Rubin's rules for each $m$. When comparing Rubin's rules, we replace the large $M$ reference quantiles $q^{(M)}_{p}$ and width $W$ in Equation \eqref{eq:m_J_error} with quantiles calculated from Rubin's $t$ approximation given the $M$ imputations.\\
To determine the required number of imputations, we considered the proportion of replicates for which the relative endpoint error in \eqref{eq:m_J_error} has absolute value less than $\delta$, for $\delta = 0.1, 0.05$.
\begin{equation}
	\hat{P}_{m,J}(\delta) = \frac{1}{R} \sum_{r=1}^R \mathbbm{1} \left\{ \max_{p \in \{0.025,0.975\}}\left\lvert e^{(m,J)}_{r,p} \right\rvert \leq \delta\right\}.
\end{equation}
We require $\hat{P}_{m,J}(\delta)$ to be greater than or equal to 0.95. That is, both of the relative endpoint errors must lie within 10\% (or 5\%) of the corresponding reference interval width, for 95\% of replications. We report the smallest value of $m$ for which this criterion is met.\\
Characteristics of the large $M$ analyses on the five datasets are presented in Table \ref{tab:mJ_scenarios}, including the estimated proportion of variance due to missingness $\lambda$, and the estimated skewness and excess kurtosis of the large $M$ reference ABpool posterior.\\
Table \ref{tab:mJ_required} shows the number of imputations required for each method to meet the interval endpoint error criteria. The table suggests that pooling the mixture components directly ($J = \infty$) considerably reduced the required number of imputations in the scenarios where $\lambda$ was small ($\approx 0.15$), by at least tenfold. For the HPV example where $\lambda$ is extremely high (0.98), increasing $J$ or pooling the mixture components directly made only a small impact on the required number of imputations. In the scenarios where $\lambda$ was small, ABpool required a similar number or even fewer imputations than Rubin's rules when pooling the mixture components directly. When sampling with $J = 1$ in these scenarios, ABpool required many more imputations. In the HPV example where $\lambda$ was high, ABpool required around 2-3 times as many imputations as Rubin's rules to meet the criterion.
\vspace{2cm}
\begin{table}[h]
	\captionof{supptable}{\textbf{Characteristics of the ABpool posterior for the five analyses.}}
	\label{tab:mJ_scenarios}
	\centering
	
	\begin{tabular}[t]{lrrrr}
		\toprule
		Scenario & $\nu_{\mathrm{com}}$ & $\lambda$ & Skewness & Excess kurtosis\\
		\midrule
		Poisson HPV (large $\lambda$) & $\infty$ & 0.98 & 0.60 & 0.60\\
		Logistic (medium $\lambda$) & $\infty$ & 0.54 & 0.24 & 0.08\\
		Logistic (small $\lambda$) & $\infty$ & 0.13 & 0.06 & -0.02\\
		Linear (medium $\lambda$) & 17 & 0.35 & -0.46 & 1.48\\
		Linear (small $\lambda$) & 8 & 0.16 & 0.17 & 3.49\\
		\bottomrule
	\end{tabular}\\
	\vspace{0.5cm}
	\raggedright $\lambda$ denotes the proportion of ABpool posterior variance due to missing data, that is, the between-imputation variance divided by the total variance.\\
	\vspace{1cm}
	\captionof{supptable}{\textbf{Number of imputations required for accurate uncertainty-interval endpoints.}}
	\label{tab:mJ_required}
	\centering
	
	\begin{tabular}[t]{lrrrrrr}
		\toprule
		Scenario & $J=1$ & $J=2$ & $J=5$ & $J=10$ & $J=\infty$ & Rubin\\
		\midrule
		\addlinespace[0.3em]
		\multicolumn{7}{l}{\textbf{A. Both endpoints within 10\% of reference width}}\\
		\hspace{1em}Poisson HPV (large $\lambda$) & 350 & 300 & 300 & 300 & 300 & 150\\
		\hspace{1em}Logistic (medium $\lambda$) & 250 & 150 & 90 & 70 & 50 & 40\\
		\hspace{1em}Logistic (small $\lambda$) & 250 & 150 & 50 & 30 & 10 & 10\\
		\hspace{1em}Linear (medium $\lambda$) & 400 & 250 & 200 & 150 & 150 & 70\\
		\hspace{1em}Linear (small $\lambda$) & 600 & 250 & 150 & 80 & 50 & 50\\
		\addlinespace[0.3em]
		\multicolumn{7}{l}{\textbf{B. Both endpoints within 5\% of reference width}}\\
		\hspace{1em}Poisson HPV (large $\lambda$) & 1500 & 1500 & 1500 & 1500 & 1500 & 500\\
		\hspace{1em}Logistic (medium $\lambda$) & 1000 & 600 & 350 & 300 & 200 & 150\\
		\hspace{1em}Logistic (small $\lambda$) & 1000 & 450 & 200 & 150 & 20 & 30\\
		\hspace{1em}Linear (medium $\lambda$) & 2000 & 1500 & 700 & 600 & 450 & 300\\
		\hspace{1em}Linear (small $\lambda$) & 2000 & 1000 & 450 & 300 & 150 & 200\\
		\bottomrule
	\end{tabular}\\
	\vspace{0.5cm}
	\raggedright
	We report the smallest value of $m$ considered in the study for which both of the relative endpoint errors must lie within 10\% (or 5\%) of the corresponding reference interval width, for 95\% of replications. We considered $m = 10, 20, \dots,$ $100, 150, 200, 250, \dots,$ $500, 600, 700, \dots,$ $1000, 1500, 2000, 2500, \dots, 4000$, increasing by units of 10, then 50, then 100, then 500.
\end{table}

\section{Real data}\label{sec:real_data}
\subsection{HPV and cervical cancer correlation}
\subsubsection{Data}
The 13 observed values of $N_i$ range from 37 to 696, $Z_i$ range from 0 to 35, and $Y_i$ from 16 to 710.
\subsubsection{Fitting the imputation model}
We drew imputations from a Bayesian binomial model (Eq. \ref{main-eq:Plummer_binom}) in Stan \cite{Stan,RStan}, drawing $m = 10,000$ imputations from the posterior distribution for $\varphi$. We then estimated $\theta_2$ via a Poisson generalized linear model (GLM) regression (Eq. \ref{main-eq:Plummer_Poisson_outcome}-\ref{main-eq:Plummer_Poisson_rate}) given each imputation, and pooled the results using Rubin's rules and approximate Bayesian pooling. Finally, we estimated via Bayesian inference after MI (MI\_Bayes), sampling once from the (cut) posterior distribution for $\theta_2$ for each of the 10,000 imputed datasets, and pooling the samples (Eq. \ref{main-eq:Plummer_Poisson_outcome}-\ref{main-eq:Plummer_Poisson_rate}). For each imputed dataset, we target the cut posterior in Stan for 200 warmup iterations, and take the following iteration as the sample. We pool samples across the imputed datasets, giving 10,000 samples in total.\\
Generating 10,000 imputations took 19 seconds of runtime, after 2 minutes to compile. Fitting the maximum likelihood procedure took 11 seconds, after which ABpool took just 2 seconds to run, considerably faster than MI\_Bayes, which took 1min 8s to compile and an additional 2min 49s to run.
\subsubsection{Additional Results}
Let Rubin\_t and ABpool\_t refer to the methods assuming $\nu_\mathrm{com} = n - p = 11$, and Rubin\_norm and ABpool\_norm the methods with $\nu_\mathrm{com} = \infty$. Rubin\_t is used as the default method in the \textit{mice} R package \cite{van2011mice}. However, Rubin\_norm would be a more appropriate choice than Rubin\_t in this case, since complete-data inference on the parameters in a Poisson GLM would be based on a Gaussian approximation.
\begin{supptable}
	\captionof{supptable}{\textbf{Credible intervals for slope parameter $\theta_2$}}
	\centering
	\begin{tabular}{rcrr}
		\hline
		& Estimate & 2.5\% & 97.5\% \\
		\hline
		MI\_Bayes  & 13.7 & 9.4 & 19.4 \\
		ABpool\_norm & 13.7 & 9.5 & 19.4 \\
		ABpool\_t & 13.7 & 9.5 & 19.4 \\
		Rubin\_norm & 13.7 & 8.7 & 18.7 \\
		Rubin\_t & 13.7 & -9236857.9 & 9236885.3 \\
		\hline
	\end{tabular}
	\label{tab:Plummer_theta_2}
\end{supptable}
The heavy-tailed distribution of Rubin\_t was due to very small complete-data degrees of freedom (11), and an extremely high proportion of variance due to missing data (0.98), which in combination make the degrees of freedom for Rubin\_t extremely small (0.18).\\
By calculating each term from \eqref{eq:ABpool_skewness} \& \eqref{eq:CornishFisher_t}, we see that the posterior skewness (0.55) comes from skewness in the estimates $\hat{\theta}^*$, and is the cause of the difference between Rubin\_norm and the ABpool methods, pushing both ends of the Rubin\_norm uncertainty interval towards lower values. Excess kurtosis and skewness due to correlation between $\hat{\theta}^*$ and $U^*$ have a minimal effect.\\
\vspace{0.2cm}
\centering
\includegraphics[width=\textwidth]{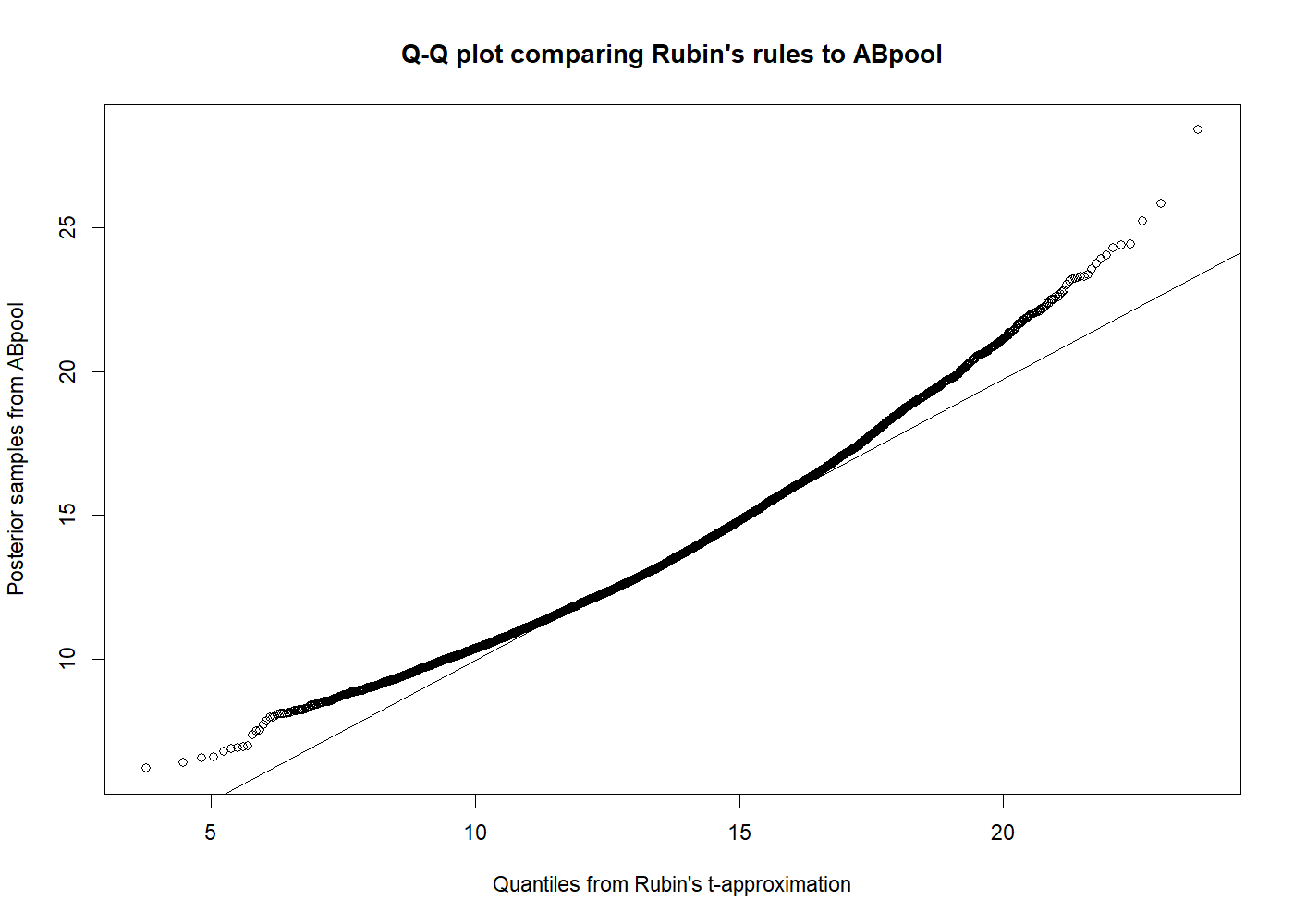}
\captionof{suppfigure}{\textbf{A Q--Q plot comparing the distribution of $\theta_2$ estimated by Rubin's rules to approximate Bayesian pooling.\\} A quantile--quantile plot comparing 10,000 samples from approximate Bayesian pooling to the quantiles given by Rubin's rules, where both methods assume $\nu_\text{com} = \infty$. Systematic deviation from the straight line indicates the two distributions differ.}\label{fig:Plummer_QQ_diagnostic_large}
\raggedright Similar results, while slightly less extreme, are observed for $\theta_1$, which is negatively skewed.\\
\centering
\includegraphics[width=\textwidth]{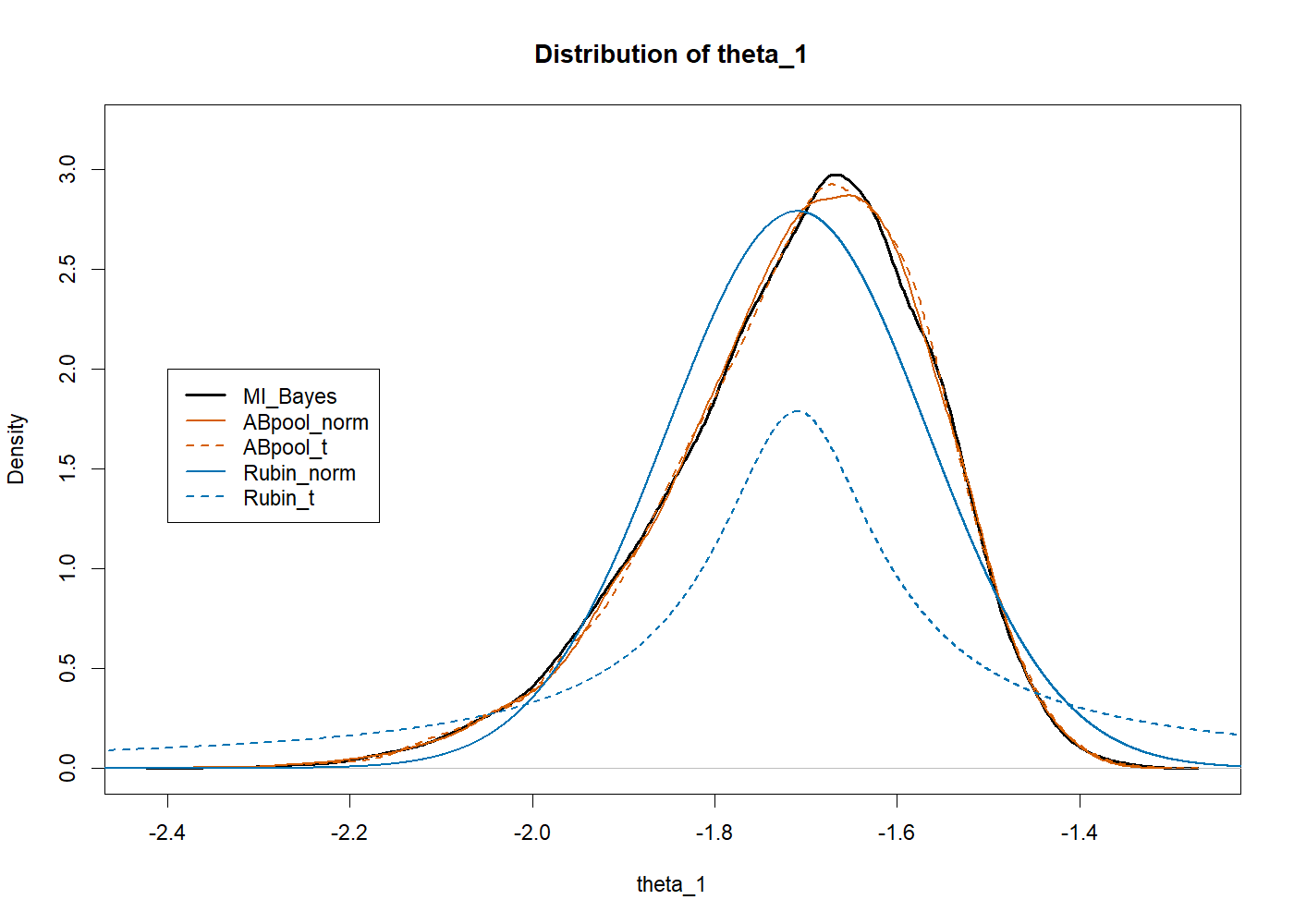}
\captionof{suppfigure}{\textbf{The distribution of $\theta_1$ estimated by Rubin's rules, approximate Bayesian pooling and Bayesian inference after multiple imputation.\\} The posterior distribution for the intercept $\theta_1$. The black, orange and blue lines denote the posterior distribution estimated by Bayesian inference after multiple imputation (MI\_Bayes), approximate Bayesian pooling (ABpool) and Rubin's rules (Rubin) respectively. For approximate Bayesian pooling and Rubin's rules, the solid line denotes the method assuming a Gaussian distribution given complete data, and the dashed line denotes the method assuming a $t$-distribution given complete data.}\label{fig:Plummer_theta_1}
\raggedright
\subsection{Joint model for COVID-19 antibody decay, vaccine efficacy and correlates of protection}\label{subsec:COVID-sec:real_data}
\subsubsection{Methods}
The data included 4605 individuals vaccinated with the ChAdOx1 nCoV-19 vaccine (vaccine arm) and 4423 control individuals. In the vaccine and control arms respectively, 71 (1.5\%) and 217 (4.9\%) individuals developed primary symptomatic COVID-19, the event of interest. We assumed antibody levels in the control arm were 0, and modelled antibody levels in the vaccine arm over time, including the estimated true antibody levels in a model for the risk of infection.\\
Briefly, we assumed antibody levels decayed exponentially, and developed a Bayesian hierarchical model to predict the slope and intercept of the log-antibody levels for each individual. For each posterior draw of the log-antibody intercepts and slopes, we then derived the predicted antibody levels at each event time. Doing this across 60,000 posterior draws gave us 60,000 multiply imputed datasets.\\ 
In the post-imputation analysis, we included the predicted vaccine-induced antibody levels as a time-varying covariate in a Cox proportional hazards model (effect parameter $\gamma$), where the outcome was the time until primary symptomatic COVID-19 infection. We included COVID-19 vaccination (effect parameter $\zeta$) and other covariates in the Cox model which may affect time-to-infection, and stratified by study site.\\
Detailed methods are given in Phillips et al.\ \cite{phillips2024improved}. We report posterior medians for this analysis, as in the previous work. Transforming to the vaccine efficacy scale can produce a heavy negative tail. Since the mean is sensitive to tail behaviour, the median is a more appropriate summary in this example.
\subsubsection{Additional Results}
Figure \ref{fig:COVID_diagnostic} shows the diagnostic Q--Q plot explained in the paper, comparing ABpool samples to quantiles from Rubin's rules for 200 imputations. The diagnostic suggests that the ABpool samples are skewed, differing from Rubin's rules. The top panel of Figure \ref{fig:COVID_QQ} shows that the estimates for both $\gamma$ and $\zeta$ are non-Gaussian, showing negative and positive skew respectively, which causes the difference in distribution. The bottom panel repeats the diagnostic with 60,000 imputations, which shows a much clearer difference. Hence the diagnostic suggests that Rubin's rules may be inappropriate for this particular analysis. \\
The posterior distribution for $\gamma$ estimated by Approximate Bayesian pooling shows a strong negative skew ($-0.93$), which Rubin's rules is unable to account for (Supp.\ Fig.\ \ref{fig:COVID_gamma}). The posterior skewness is caused by skewness in the MLE, and covariance between the MLE and associated variance, contributing $-0.65$ and $-0.28$ respectively. There is also a noticeable posterior excess kurtosis, caused by kurtosis in the MLE, and covariance between the squared deviation of the MLE from its mean, and the associated variance, contributing $0.97$ and 0.55 respectively to the kurtosis of 1.55. The effect of the posterior skewness on the credible interval is 4 times larger than the effect due to the posterior excess kurtosis, biasing Rubin's CI towards larger values of $\gamma$. Similar results of opposite sign (i.e.\ with positive skewness instead of negative), are observed for $\zeta$, and the results for vaccine efficacy interpolate the two. 

\begin{suppfigure}
	\centering
	\includegraphics[width=\textwidth]{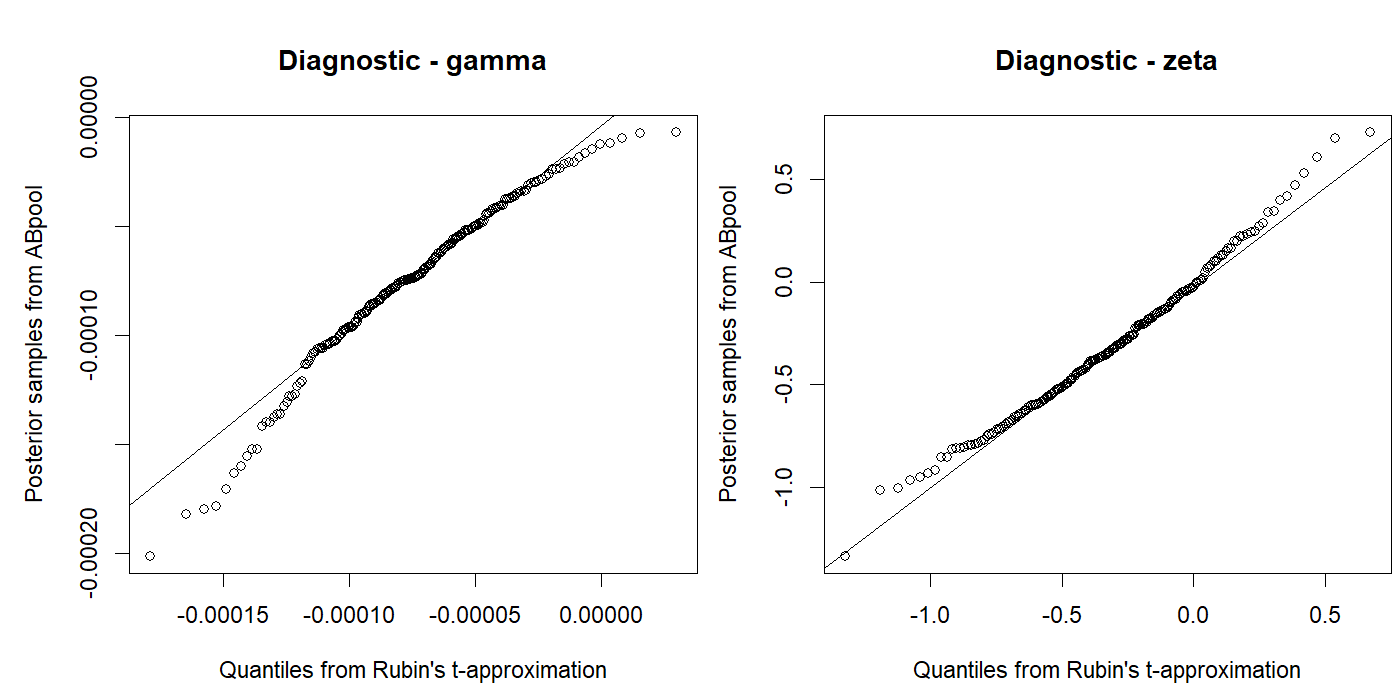}
	\captionof{suppfigure}{\textbf{Q--Q diagnostic for COVID-19 vaccine efficacy parameters\\} The diagnostic Q--Q plot comparing ABpool samples to quantiles from Rubin's rules for $\gamma$ and $\zeta$ respectively. We restricted to the first 200 imputations to generate these plots. The completed-data degrees of freedom are assumed to be infinite.}\label{fig:COVID_diagnostic}
\end{suppfigure}\noindent

\begin{suppfigure}
	\centering
	\includegraphics[width=\textwidth]{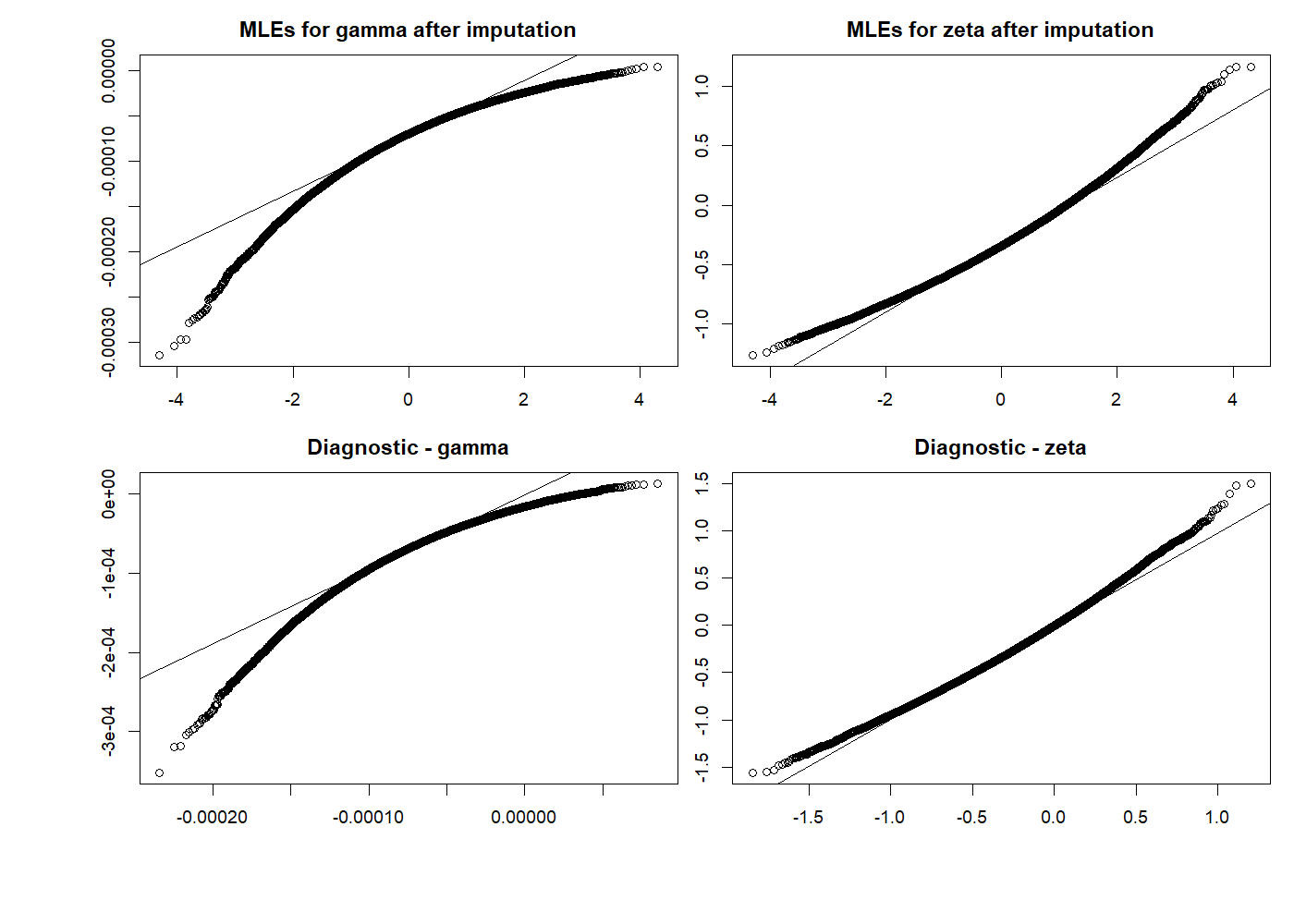}
	\captionof{suppfigure}{\textbf{Q--Q plots for COVID-19 vaccine efficacy parameters\\} The top panel shows normal quantile-quantile plots for the completed-data maximum likelihood estimates of $\gamma$ and $\zeta$, the slope and intercept of the antibody effect on COVID-19 vaccine efficacy respectively. The bottom panel shows the diagnostic Q--Q plot comparing the distribution of ABpool to Rubin's rules for $\gamma$ and $\zeta$ respectively. The completed-data degrees of freedom are assumed to be infinite. 60,000 imputations are shown in each plot.}\label{fig:COVID_QQ}
\end{suppfigure}\noindent

\begin{suppfigure}
	\centering
	\includegraphics[width=\textwidth]{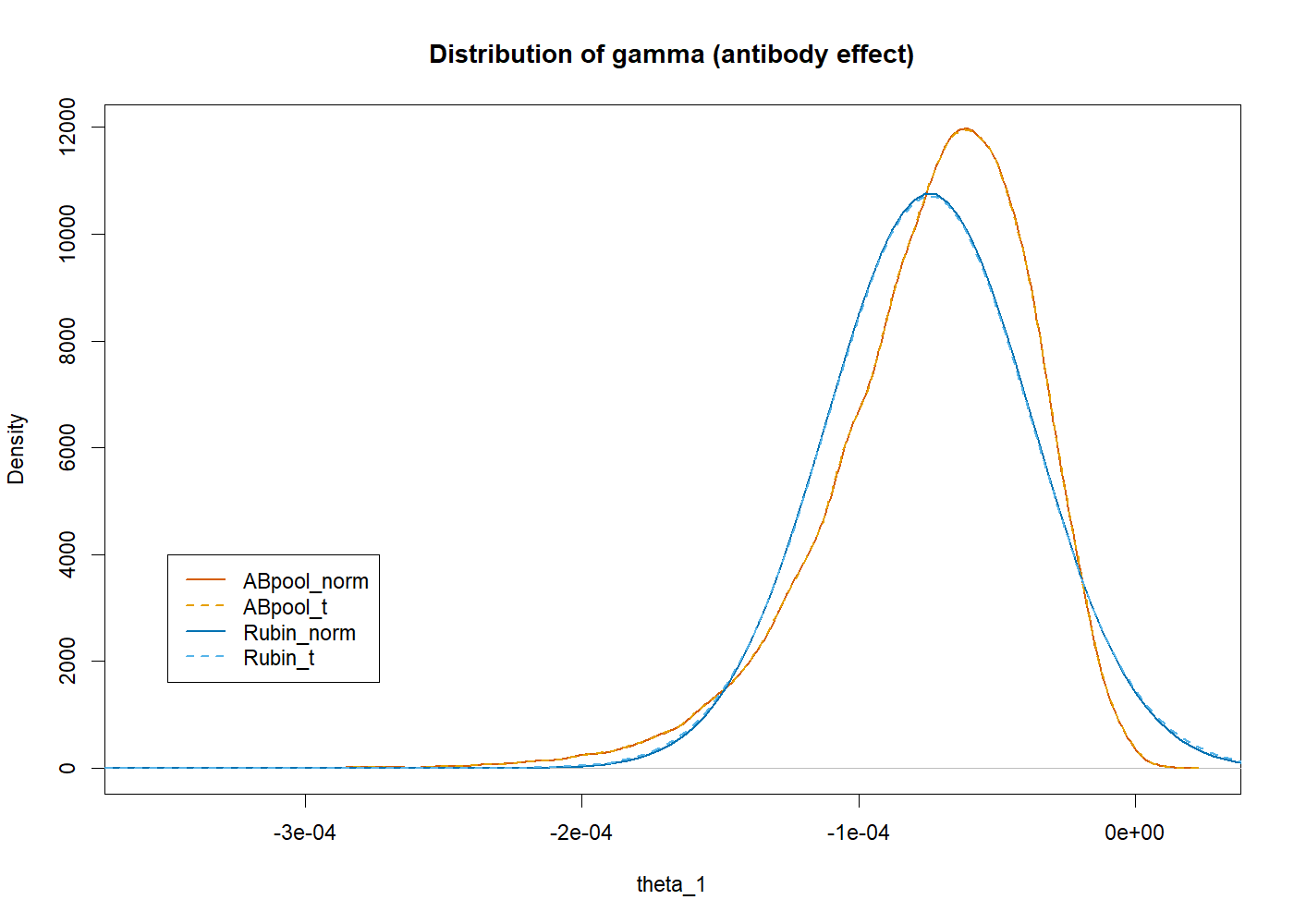}
	\captionof{suppfigure}{\textbf{The distribution of $\gamma$ estimated by Rubin's rules, and approximate Bayesian pooling.\\} The posterior distribution for the slope of the antibody effect $\gamma$. The orange and blue lines denote the posterior distribution estimated by approximate Bayesian pooling and Rubin's rules respectively. For approximate Bayesian pooling and Rubin's rules, the darker-shaded solid line denotes the method assuming a Gaussian distribution given complete data, and the lighter shaded dashed line denotes the method assuming a $t$-distribution given complete data.}\label{fig:COVID_gamma}
\end{suppfigure}\noindent

\begin{absolutelynopagebreak}
	\captionof{supptable}{\textbf{Uncertainty intervals for antibody effect and vaccine efficacy at 10, 100, 1000 BAU/mL}}
	\centering
	\begin{tabular}{|c|c|cccc|}
		\hline
		Outcome & Method & Mean & Median & 2.5\% & 97.5\% \\
		\hline
		Antibody effect & ABpool\_norm & -0.01153 & -0.01071 & -0.02490 & -0.00274 \\
		& ABpool\_t & -0.01153 & -0.01072 & -0.02494 & -0.00274 \\
		& Rubin\_norm & -0.01154 & -0.01154 & -0.02281 & -0.00027 \\
		& Rubin\_t & -0.01154 & -0.01154 & -0.02304 & -0.00003 \\
		\hline
		VE(10) & ABpool\_norm & 32.3 & 36.1 & -20.7 & 63.0 \\
		& ABpool\_t & 32.3 & 36.1 & -20.9 & 63.1 \\
		& Rubin\_norm & 35.4 & 35.4 & -16.9 & 64.3 \\
		& Rubin\_t & 35.4 & 35.4 & -17.7 & 64.6 \\
		\hline
		VE(100) & ABpool\_norm & 76.2 & 76.1 & 64.4 & 88.7 \\
		& ABpool\_t & 76.2 & 76.1 & 64.3 & 88.7 \\
		& Rubin\_norm & 77.1 & 77.1 & 59.5 & 87.1 \\
		& Rubin\_t & 77.1 & 77.1 & 59.2 & 87.2 \\
		\hline
		VE(1000) & ABpool\_norm & 99.6 & 100.0 & 97.3 & 100.0 \\
		& ABpool\_t & 99.6 & 100.0 & 97.3 & 100.0 \\
		& Rubin\_norm & 100.0 & 100.0 & 70.5 & 100.0 \\
		& Rubin\_t & 100.0 & 100.0 & 63.1 & 100.0 \\
		\hline
	\end{tabular}
	\\\vspace{0.2cm}\flushleft
	Mean and median are the posterior mean and median respectively, as estimated by each method. Antibody effect is the effect on the log-hazard per increase of 1 BAU/mL. Vaccine efficacy (VE) is given in percentages. \label{tab:COVID_results}
\end{absolutelynopagebreak}

\newpage
\subsection{SUPPORT}\label{subsec:SUPPORT-sec:real_data}
We now consider data from the SUPPORT study, which aimed to improve end-of-life decision making and quality of life for dying patients \cite{connors1995support}. A prognostic model was developed from the study to predict the risk of death in seriously ill hospitalized patients \cite{knaus1995support}. We use the support dataset which is publicly available in the Hmisc package \cite{hmisc}, which is a random sample of 1000 patients from phases I \& II of SUPPORT, of whom 668 died during follow-up. Our analysis is only intended to be used to compare multiple imputation pooling methods, not to provide clinical insight. 
The prognostic model used a Cox model for time-to-death including non-linear effects via restricted cubic splines, interaction terms, and stratification \cite{knaus1995support}. The authors recommend replacing missing values with a single imputation ``within the normal range" \cite{knaus1995support}, imputing the same value for all individuals \cite{supportdesc}. However, this does not account for the added uncertainty due to the missing data, so may bias results and lead to invalid uncertainty intervals  \cite{rubin1987multiple}. 
To compare the pooling methods, we fitted a simplified Cox regression model, selecting covariates by backward elimination from an initial model fitted to singly-imputed data. We did not include splines, interaction terms or stratification.
Four covariates in our final model had missing values, with missingness rates of 37.8\% for albumin (alb), 29.7\% for bilirubin (bili), 25.3\% for \ce{PaO_2}/\ce{FiO_2} ratio (pafi), 0.3\% for creatinine (crea). We generated multiple imputations by chained equations using the mice package in R \cite{van2011mice,r}. Since the covariates with missing values exhibited skewness, we generated multiple imputations of the missing values using type-1 predictive mean matching \cite{little1988missing} with 5 candidate donors, based on an underlying linear regression model. The imputation model included all covariates present in the Cox analysis model, as well as the Nelson-Aalen estimator and event indicator, to account for the time-to-death \cite{white2009imputing}.
We generated a large number of imputations ($m$ = 100,000) to reduce Monte Carlo error and allow more precise comparisons between the pooling methods. We present results for the effects due to the four covariates with missing values, as they are likely to be most impacted by the imputations and choice of pooling scheme.\\
The Q--Q diagnostic plot comparing Approximate Bayesian pooling with Rubin's rules shows no clear difference in distribution, although slight departures may be observed in the tails (Supp.\ Fig.\ \ref{fig:SUPPORT_QQ} \& \ref{fig:SUPPORT_QQ_large}). Despite this close agreement, normal Q--Q plots show that the distribution of the completed-data estimates for bili and crea substantially differs from a Gaussian (Supp.\ Fig.\ \ref{fig:SUPPORT_QQ} \& \ref{fig:SUPPORT_QQ_MLEs}). Estimating moments from the full 100,000 imputations, we see the estimates for the effects due to bili and crea have skewness of $-0.90$ and $-1.07$, and excess kurtosis of $2.02$ and $2.90$ respectively. This is likely due to the covariates being non-Gaussian themselves, with skewness of $4.49$ and $2.82$, and excess kurtosis of $25.44$ and $8.97$ respectively. Despite the notable skewness and excess kurtosis in the estimates, the skewness and excess kurtosis of the ABpool posterior is much smaller, due to the low proportion of variance due to missingness $\lambda$ (0.28 and 0.09 for bili and crea respectively). The ABpool posteriors for bili and crea exhibit negligible excess kurtosis ($0.11$ and $0.04$, respectively). Posterior skewness is also negligible for crea ($-0.02$), but slightly more pronounced for bili ($-0.13$). \\
The marginal posteriors for the alb, crea and pafi effects all show a clear difference between the results given by single imputation and multiple imputation, but the differences between the ABpool methods and Rubin's rules are very small (Fig.\ \ref{fig:SUPPORT_post}). For the bili effect however, there is a slight negative skew in the approximate ABpool posterior, caused by the skewness in the estimates, which Rubin's rules is unable to account for (Fig.\ \ref{fig:SUPPORT_post}). Posterior means, medians and 95\% uncertainty intervals for these 4 variables under each method are given in Table \ref{tab:SUPPORT}. Differences between ABpool and Rubin's rules are very small, as suggested by the diagnostic. However, the slight skewness we observe in the bili effect (Fig.\ \ref{fig:SUPPORT_post}) leads to the 95\% uncertainty interval using Approximate Bayesian pooling being shifted slightly towards smaller values than the uncertainty interval given by Rubin's rules (Table \ref{tab:SUPPORT}). Differences for the alb, crea and pafi effects are negligible.\\
The observed differences between the density plots and uncertainty intervals for Rubin's rules and ABpool are extremely small. This example highlights how even in the presence of highly skewed completed-data estimates, Rubin's rules and ABpool may still give similar results if the proportion of variance due to missingness $\lambda$ is small.

\begin{supptable}
	\captionof{supptable}{\textbf{Posterior summaries for SUPPORT}}
	\centering
	\begin{tabular}{|cc|cccc|}
		\hline
		& Method & Mean & Median & 2.5\% & 97.5\% \\
		\hline
		alb & Single\_imp & -0.1778 & -0.1778 & -0.3077 & -0.0479 \\
		& Rubin\_t & -0.2339 & -0.2339 & -0.3856 & -0.0821 \\
		& Rubin\_norm & -0.2339 & -0.2339 & -0.3852 & -0.0826 \\
		& ABpool\_t & -0.2338 & -0.2337 & -0.3849 & -0.0829 \\
		& ABpool\_norm & -0.2342 & -0.2338 & -0.3867 & -0.0831 \\
		\hline
		bili & Single\_imp & 0.0496 & 0.0496 & 0.0325 & 0.0668 \\
		& Rubin\_t & 0.0522 & 0.0522 & 0.0337 & 0.0706 \\
		& Rubin\_norm & 0.0522 & 0.0522 & 0.0338 & 0.0706 \\
		& ABpool\_t & 0.0522 & 0.0524 & 0.0332 & 0.0701 \\
		& ABpool\_norm & 0.0522 & 0.0523 & 0.0331 & 0.0701 \\
		\hline
		pafi & Single\_imp & -0.0015 & -0.0015 & -0.0023 & -0.0006 \\
		& Rubin\_t & -0.0013 & -0.0013 & -0.0022 & -0.0004 \\
		& Rubin\_norm & -0.0013 & -0.0013 & -0.0022 & -0.0004 \\
		& ABpool\_t & -0.0013 & -0.0013 & -0.0022 & -0.0004 \\
		& ABpool\_norm & -0.0013 & -0.0013 & -0.0022 & -0.0004 \\
		\hline
		crea & Single\_imp & 0.1024 & 0.1024 & 0.0594 & 0.1453 \\
		& Rubin\_t & 0.1044 & 0.1044 & 0.0592 & 0.1495 \\
		& Rubin\_norm & 0.1044 & 0.1044 & 0.0593 & 0.1494 \\
		& ABpool\_t & 0.1044 & 0.1044 & 0.0589 & 0.1494 \\
		& ABpool\_norm & 0.1044 & 0.1045 & 0.0593 & 0.1493 \\
		\hline
	\end{tabular}\flushleft
	Posterior mean, median and 95\% uncertainty interval for four of the parameters in the Cox model on the SUPPORT dataset. We compare the single imputation model recommended by the authors (Single\_imp) with multiple imputation pooled by Rubin's rules and Approximate Bayesian pooling (ABpool), each with a Gaussian (norm) and $t$ assumption.
	\label{tab:SUPPORT}
\end{supptable}

\begin{landscape}
	\begin{suppfigure}
		\centering
		\includegraphics[width=0.8\linewidth]{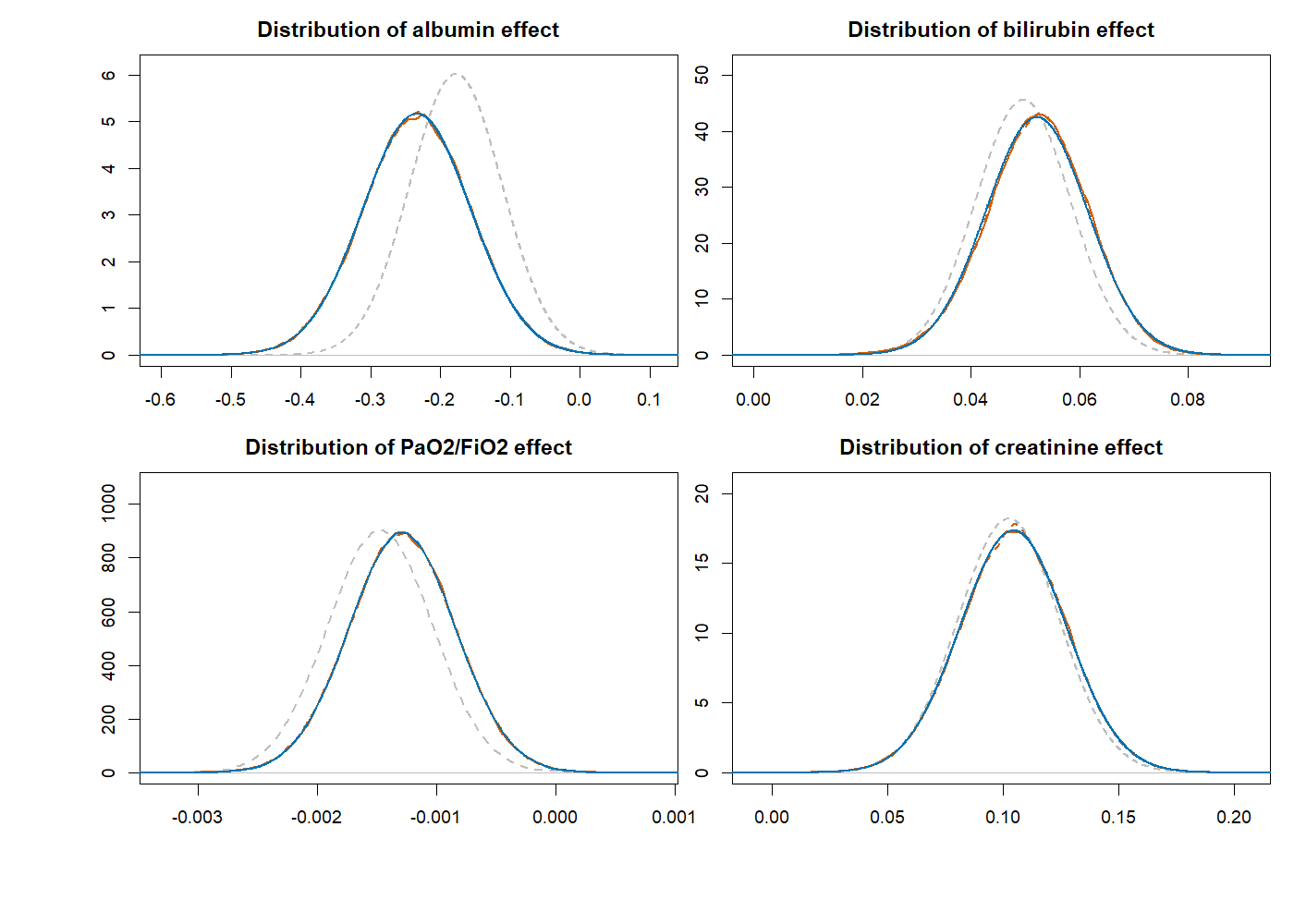}
		\captionof{suppfigure}{\textbf{The posterior distribution of the SUPPORT parameters.\\} The posterior distribution for the alb, bili, pafi and crea parameters. The grey, orange and blue lines denote the posterior distribution estimated by single imputation, approximate Bayesian pooling and Rubin's rules respectively. Solid lines denote methods assuming a $t$-distribution given complete data, and dashed lines denote methods assuming a Gaussian distribution given complete data.}\label{fig:SUPPORT_post}
	\end{suppfigure}\noindent
\end{landscape}
\begin{landscape}
	\begin{suppfigure}
		\centering
		\includegraphics[width=0.8\linewidth]{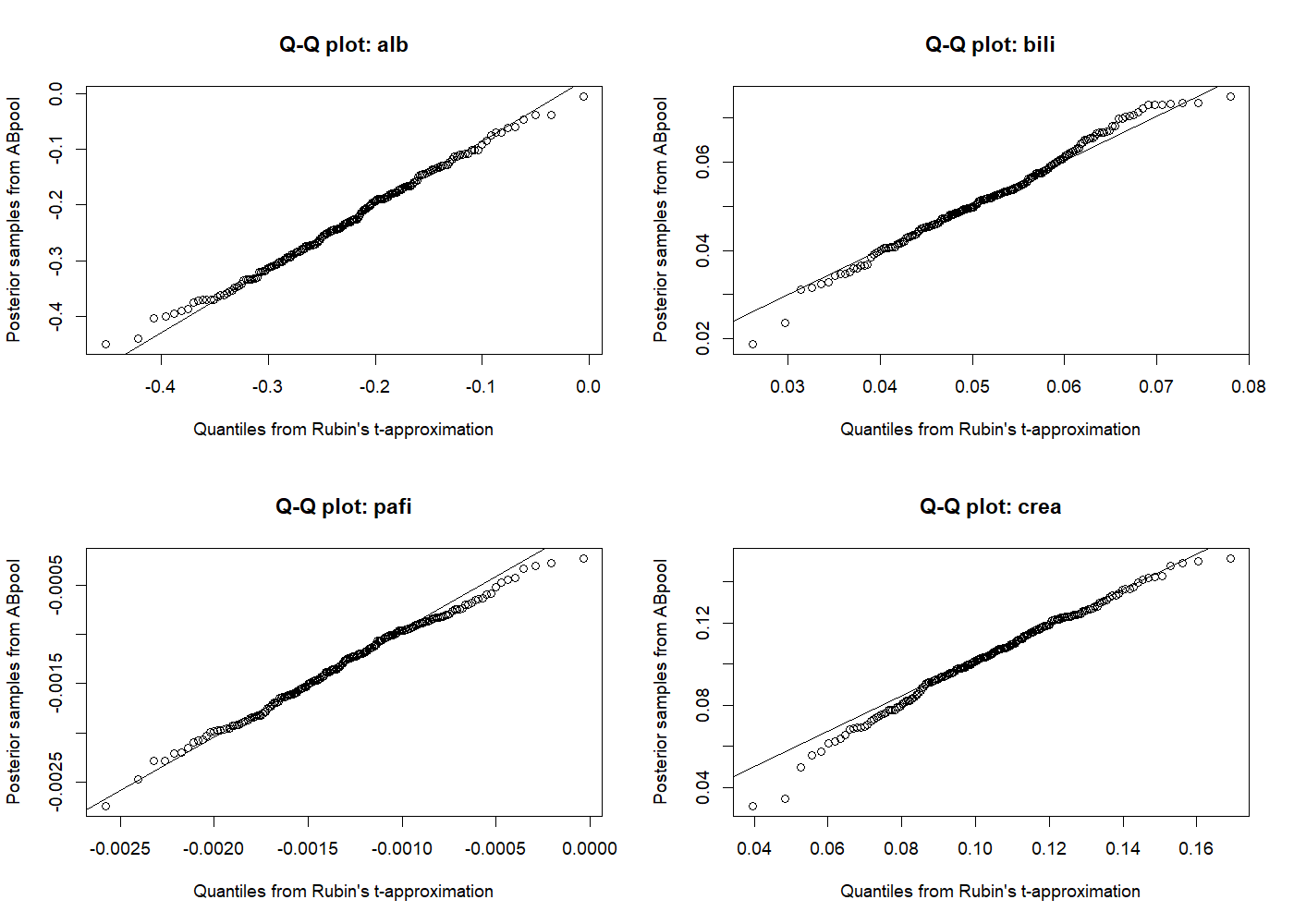}
		\captionof{suppfigure}{\textbf{Diagnostic Q--Q plot for Rubin's rules fit to the SUPPORT example with 200 imputations\\} Diagnostic Q--Q plot comparing ABpool samples to quantiles from Rubin's $t$-approximation for the four variables in the SUPPORT analysis which contain missing values. Only the first 200 imputations are used, to demonstrate the diagnostic workflow. The plot is generated assuming the completed-data degrees of freedom $\nu_{\mathrm{com}}$ is infinite.}\label{fig:SUPPORT_QQ}
	\end{suppfigure}\noindent
	
	\begin{suppfigure}
		\centering
		\includegraphics[width=0.8\linewidth]{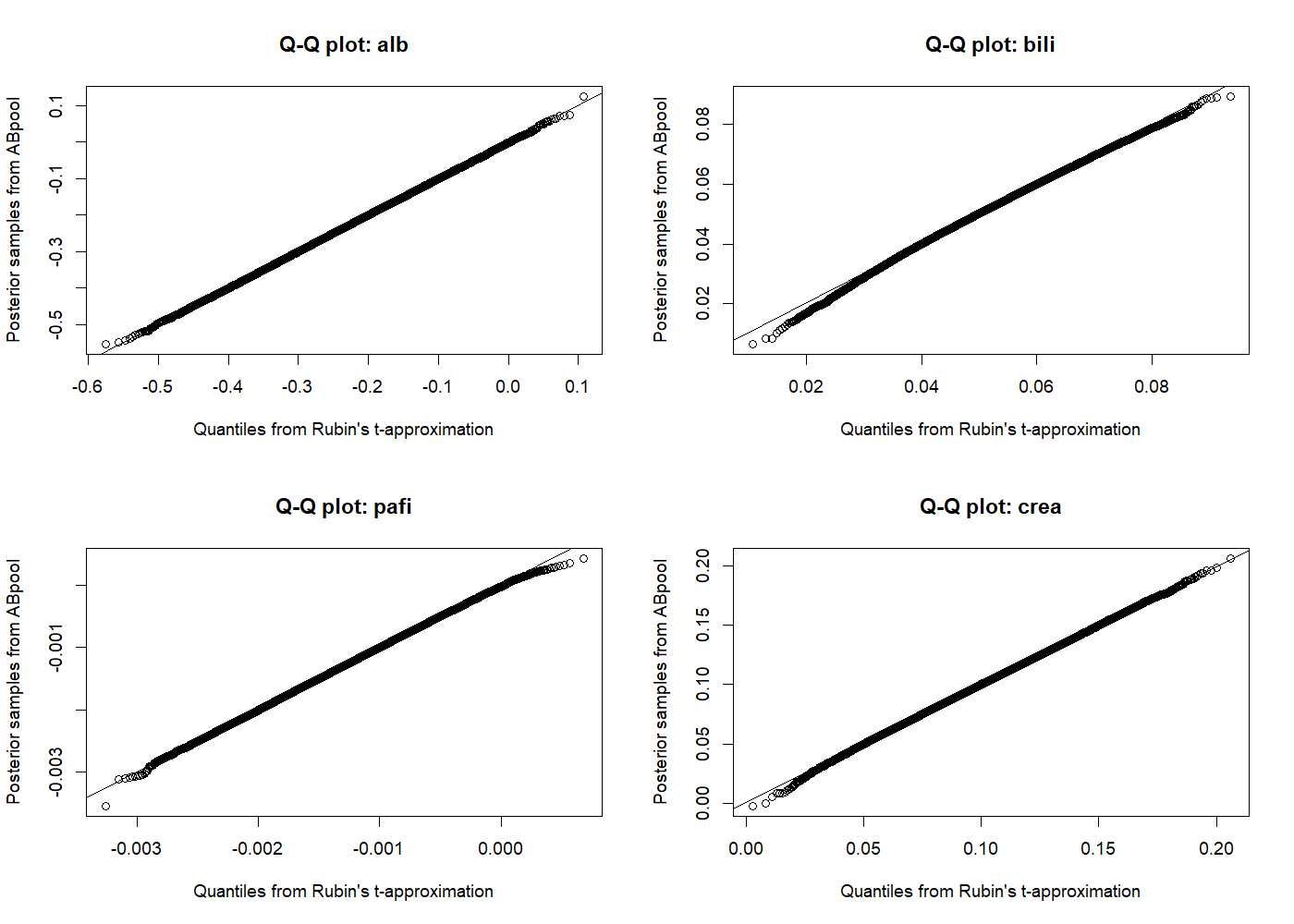}
		\captionof{suppfigure}{\textbf{Diagnostic Q--Q plot for Rubin's rules fit to the SUPPORT example with 100,000 imputations\\} Diagnostic Q--Q plot comparing ABpool samples to quantiles from Rubin's $t$-approximation for the four variables in the SUPPORT analysis which contain missing values, using 100,000 imputations. The plot is generated assuming the completed-data degrees of freedom $\nu_{\mathrm{com}}$ is infinite. }\label{fig:SUPPORT_QQ_large}
	\end{suppfigure}\noindent
	
	\begin{suppfigure}
		\centering
		\includegraphics[width=0.8\linewidth]{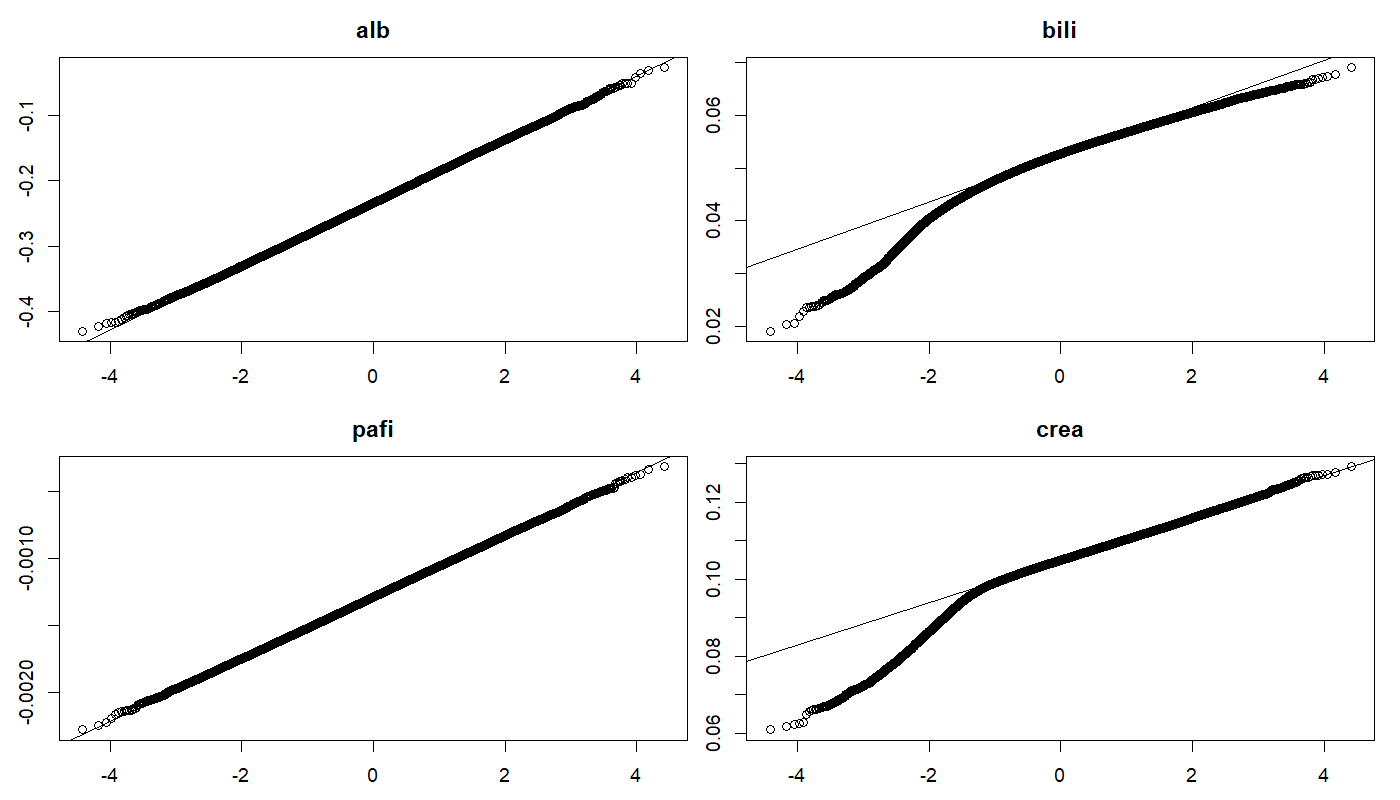}
		\captionof{suppfigure}{\textbf{Normal Q--Q plot for the completed-data estimates from the SUPPORT analysis\\} Normal quantile-quantile plots for the maximum likelihood estimates for all parameters in the SUPPORT analysis. Results are shown from 100,000 multiple imputation draws, assuming the completed-data degrees of freedom $\nu_{\mathrm{com}}$ is infinite.}\label{fig:SUPPORT_QQ_MLEs}
	\end{suppfigure}\noindent
	
\end{landscape}

\pagebreak

\bibliography{bibliography}